\documentclass[aps,prd,reprint,superscriptaddress,nofootinbib,longbibliography,floatfix]{revtex4-2}
\usepackage[T1]{fontenc}
\usepackage{lmodern}
\usepackage{amsmath,amssymb,bm}
\usepackage{microtype}
\usepackage{graphicx}
\usepackage{tikz}
\usetikzlibrary{arrows.meta,positioning}
\usepackage{xcolor}
\usepackage[colorlinks=true,linkcolor=blue!50!black,citecolor=blue!50!black,urlcolor=blue!50!black]{hyperref}
\usepackage{orcidlink}
\newcommand{\dd}{\mathrm{d}}
\newcommand{\ii}{\mathrm{i}}
\newcommand{\cG}{\mathcal G}
\newcommand{\cJ}{\mathcal J}
\newcommand{\cL}{\mathcal L}
\newcommand{\cR}{\mathcal R}
\newcommand{\cT}{\mathcal T}
\renewcommand{\Re}{\operatorname{Re}}
\renewcommand{\Im}{\operatorname{Im}}
\hypersetup{pdftitle={Recursive Integration-By-Parts Reduction and Differential Equations for Schwarzschild Perturbations at Arbitrary Order},pdfauthor={Jiaqi Chen and Yu-Cun Xie}}
\begin{document}
\title{Recursive Integration-By-Parts Reduction and Differential Equations\texorpdfstring{\\}{ }for Schwarzschild Perturbations at Arbitrary Order}
\author{Jiaqi Chen\,\orcidlink{0000-0003-3537-3846}}
\email{jiaqichen@cup.edu.cn}
\affiliation{Beijing Key Laboratory of Optical Detection Technology for Oil and Gas, China University of Petroleum--Beijing, Beijing 102249, China}
\affiliation{Basic Research Center for Energy Interdisciplinary, College of Science, China University of Petroleum--Beijing, Beijing 102249, China}
\author{Yu-Cun Xie\,\orcidlink{0000-0002-7603-7411}}
\email{yzx5296@psu.edu}
\affiliation{Institute for Gravitation and the Cosmos, The Pennsylvania State University, University Park, Pennsylvania 16802, USA}
\affiliation{Department of Physics, The Pennsylvania State University, University Park, Pennsylvania 16802, USA}
\date{\today}
\begin{abstract}
We extend integration-by-parts reduction and the differential equations method of quantum field theory to the calculation of nonlinear gravitational-wave amplitudes on a Schwarzschild background. At arbitrary perturbative order, the same recursive formulas reduce the nested radial integrals for scattering and quasinormal-mode coupling to a finite set of master integrals. After introducing an exponential cutoff, we differentiate the master integrals with respect to its parameter $k$. The same reduction then gives a block-triangular system of ordinary differential equations in this single auxiliary variable. Each diagonal block is the sum of a constant matrix and terms with simple poles. The near-horizon expansion fixes the boundary data at large $k$. We derive a first-order recurrence for the Taylor coefficients and use it to transport the master integrals to a neighborhood of $k=0$. The monodromy around the origin isolates the logarithmic terms, allowing us to extract the physical limit. For a fourth-order quasinormal-mode coupling, we find relative convergence at the $10^{-45}$ level with an evaluation time of about 141~s on a single workstation.
\end{abstract}
\maketitle
\tableofcontents
\section{Introduction}
\label{sec:introduction}

Black hole spectroscopy tests general relativity by asking whether the frequencies and damping times measured in a ringdown are consistent with a single remnant mass and spin~\cite{Dreyer:2003bv,Berti:2005ys,Berti:2009kk,Berti:2025hly}. Since GW150914~\cite{LIGOScientific:2016aoc,LIGOScientific:2016lio}, observations have begun to resolve the quasinormal-mode (QNM) spectrum of merger remnants~\cite{Isi:2019aib,Capano:2021etf,LIGOScientific:2021sio,LIGOScientific:2025rsn}. In GW250114, the fundamental $(2,2)$ mode and its first overtone provided a multimode test of general relativity~\cite{LIGOScientific:2025wao}. The same event has prompted searches for radiation generated by the self-coupling of the fundamental mode~\cite{Yang:2025ror} and for quadratic modes involving its overtones~\cite{Wang:2026voice}.

Early studies of nonlinear ringdown sought to determine how soon the radiation from a collision could be described by linear perturbations of a single black hole. In the close-limit approximation, Price and Pullin~\cite{PricePullin:1994close} treated two black holes within a common horizon as a perturbation of a single Schwarzschild black hole and evolved the exterior data with the Zerilli equation. Gleiser \emph{et al.}~\cite{Gleiser:1996second,Gleiser:1998rw} extended this approach to second order. They used the quadratic source in the second-order wave equation to calculate the leading correction to the waveform and assess the accuracy of the linear approximation.

Ioka and Nakano~\cite{Ioka:2007ak,Nakano:2007cj} predicted that the self-coupling of a Schwarzschild QNM generates a quadratic QNM at twice the parent frequency and proposed searching for this signal in binary black hole mergers. More generally, two linear QNMs drive a quadratic QNM at the sum of their complex frequencies. The second-order response can contain both this sum frequency and the linear QNM frequencies of the driven multipole~\cite{Lagos:2023generation}. For given parent amplitudes and polarizations, the second-order field equations predict the amplitude and phase of the radiation at the sum frequency.

London \emph{et al.}~\cite{London:2014cma} found evidence for second-order modes in waveforms from numerical simulations of binary black hole mergers. Later studies identified nonlinear modes in the waveforms of both quasicircular mergers and head-on collisions~\cite{Cheung:2022rbm,Mitman:2022qdl,Dyer:2026content}. The $(\ell,m)=(4,4)$ strain multipole can contain both linear and quadratic QNMs. Mitman \emph{et al.}~\cite{Mitman:2022qdl} tracked the quadratic QNM driven by the fundamental $(2,2)$ mode across a range of binary mass ratios. Its amplitude scaled as the square of the parent amplitude and in some mergers exceeded that of the linear $(4,4)$ QNM. Quadratic oscillations have also been identified in the shear of the common horizon formed in head-on collisions~\cite{Khera:2023horizon}.

These results suggest a test of general relativity using the amplitudes and phases of the radiation. For a given remnant and two parent QNMs of specified parity, perturbation theory predicts the complex coupling coefficient relating the strain amplitude of a quadratic QNM to the product of the parent amplitudes~\cite{Bucciotti:2024jrv,Bourg:2024jme}. Its argument gives the phase of the quadratic QNM relative to the sum of the parent phases. Yang, Shi, and Hu~\cite{Yang:2026coupling} used GW250114 to constrain the magnitude of the amplitude ratio when both parents are the fundamental $(2,2)$ mode. The sensitivity of LISA~\cite{LISA:2017pwj}, the Einstein Telescope~\cite{Branchesi:2023mws}, and Cosmic Explorer~\cite{Evans:2021gyd} could allow such tests across a range of merger masses and redshifts~\cite{Yi:2024elj,Lagos:2024ekd,Khera:2025qnm}.

Schwarzschild ringdown illustrates how nonlinear couplings distinguish perturbations that are degenerate in the linear spectrum. At fixed $\ell$ and overtone, even- and odd-parity gravitational perturbations have identical QNM frequencies~\cite{Chandrasekhar:1975nkd,Kokkotas:1999bd}. Their relative excitation nevertheless affects the amplitude and polarization of the quadratic radiation~\cite{Bourg:2024jme,Bucciotti:2024jrv,Bourg:2025lpd}. Resolving the parent waves into parity eigenstates separates this dependence on the initial data from the coupling coefficients for the individual parity combinations~\cite{Bucciotti:2024jrv}.

Much of the recent work on Schwarzschild ringdown has focused on calculating quadratic QNM amplitudes, from analytical estimates~\cite{Perrone:2024analytic} to frequency- and time-domain computations of the radiation at null infinity~\cite{Bucciotti:2024zyp,Bucciotti:2024jrv,Bourg:2025lpd}. At third order, the source contains products of first- and second-order perturbations. Sberna \emph{et al.}~\cite{Sberna:2021eui} showed how the change in the black hole mass due to horizon absorption can excite additional modes. Khera and Yang~\cite{Khera:2026lna} computed cubic QNM amplitudes for Kerr black holes from the third-order Teukolsky equation. For a dynamically excited Schwarzschild black hole, Su \emph{et al.}~\cite{Su:2026ringdown} calculated the waveform through third order, including couplings between QNMs and the prompt response.

Scattering experiments allow the driving frequencies and polarizations to be varied independently. The damped oscillations of a Schwarzschild black hole were already apparent in early calculations of gravitational-wave scattering~\cite{Vishveshwara:1970zz}. Nonlinear simulations subsequently showed how energy is transferred among angular harmonics and how the generated amplitudes scale with the incident wave amplitude~\cite{Zlochower:2003yh}. More recent work has compared quadratic couplings extracted from simulations with second-order perturbation theory~\cite{Zhu:2024rej} and mapped the frequency dependence of the Schwarzschild scattering response~\cite{Cardoso:2026llh,Bucciotti:2026jhr}. In these calculations the quadratic response typically peaks when the sum of the incident frequencies approaches the oscillation frequency of the fundamental QNM of the driven multipole.

At real frequencies, the homogeneous radial solution that is purely ingoing at the horizon describes an incident wave and its reflection. At a QNM frequency, its incident amplitude vanishes. In both scattering and ringdown, frequency addition and angular momentum selection rules constrain which modes can appear. At order $N$, each coupling contributes to the outgoing strain in proportion to the product of the $N$ parent amplitudes. We seek the complex coupling coefficients for arbitrary combinations of incident waves and QNMs.

We use the Regge--Wheeler--Zerilli (RWZ) formalism for metric perturbations of Schwarzschild spacetime. The equations of Regge and Wheeler~\cite{Regge:1957td} and Zerilli~\cite{Zerilli:1970se} govern the odd- and even-parity radiative multipoles, respectively. Moncrief~\cite{Moncrief:1974am} and Cunningham, Price, and Moncrief~\cite{Cunningham:1978zfa} introduced gauge-invariant master variables, subsequently given a covariant formulation by Martel and Poisson~\cite{Martel:2005ir}. At order $n$, the same linearized Einstein operator acts on the metric perturbation $h^{(n)}$, with a source constructed from lower-order fields. Recursive gauge transformations and harmonic decompositions have been developed at general order~\cite{Bruni:1996im,Brizuela:2006ne,Brizuela:2007zza}, and explicit second-order formulations are available for arbitrary Schwarzschild perturbations~\cite{Brizuela:2009qd,Spiers:2023mor}.

Spherical symmetry allows us to carry out the angular reduction once for all driving frequencies. At each interaction, the angular momentum addition rules restrict a given set of parent multipoles to a finite set of daughter multipoles. The radial equations are independent of the azimuthal numbers $m$, so a single set of reduced radial amplitudes gives the coupling coefficients for all allowed combinations of $m_i$ at fixed frequencies, $\ell$ values, and parities.

A further simplification comes from the choice of master variables. Chandrasekhar related the two RWZ potentials by a differential transformation~\cite{Chandrasekhar:1975nkd,Glampedakis:2017rar,Lenzi:2021wpc,Lenzi:2021njy}. Mukkamala and Pere\~niguez~\cite{Mukkamala:2024dxf} constructed an even-parity master function that obeys the Regge--Wheeler (RW) equation itself. Poisson derived its sourced equation and its relation to the gravitational radiation~\cite{Poisson:2025oic}. Pitre, Schneider, and Poisson~\cite{Pitre:2026shells} showed how to reconstruct the vacuum metric perturbation algebraically in the frequency domain. Pere\~niguez obtained the reconstruction formulas by inverting a Darboux transformation~\cite{Pereniguez:2026avs}. We use the Mukkamala--Pere\~niguez and Cunningham--Price--Moncrief master functions for even and odd parity, respectively~\cite{Cunningham:1978zfa,Martel:2005ir}. Both parities then have the same radial potential at fixed $\ell$. At each order we reconstruct the metric locally from the master functions, their first radial derivatives, and the source. The reconstruction coefficients are rational functions of $r$ with poles only at $r=0$ and at the horizon.

At second order, individual terms in the Regge--Wheeler gauge source can grow as powers of $r$ even for real frequencies. A local subtraction from the master function removes this growth while preserving horizon regularity and the rational dependence of the source coefficients on $r$. The subtraction shifts the asymptotic master amplitudes. Lower-order fields also contribute to the strain through the nonlinear transformation to Bondi gauge~\cite{Bondi:1962px,Sachs:1962wk,Bruni:1996im,Madler:2016xju}. In scattering, vanishing incoming news at past null infinity beyond first order can require a nonzero incident amplitude of the regularized master function. The reflected part of the homogeneous solution contributes to the outgoing strain.

Quasinormal modes grow exponentially toward spatial infinity on constant-$t$ slices, so the Green-function integrals can diverge along the real radial axis even after subtraction. When QNMs with opposite signs of $\Re\omega$ or incoming and outgoing scattering branches mix, a contour rotation in the complex $r$ plane can damp one contribution and amplify another. At the horizon, individual terms can be singular even for a source regular in ingoing coordinates. Large cancellations among source terms can compromise numerical accuracy.

The quadratic response involves a single radial integration. The cubic response includes both direct interactions and cascades. In a cascade, two linear waves generate a second-order field, which can couple to a third wave anywhere in the exterior. Even when we seek only the outgoing amplitude of the final wave, evaluating the cascade by radial integration requires the intermediate field at every radius. Substituting its Green-function representation introduces a second radial integration. At fourth order, a product of two second-order fields gives a triple integral.

The radial equation that determines each intermediate wave also provides a way to reduce these nested integrals. Integrating by parts relates integrals of the wave to integrals of its source. At any perturbative order, the classical nonlinear response of a black hole is a sum of tree-level amplitudes with radial Green functions as propagators. Replacing an intermediate wave by its source contracts the corresponding propagator.

To derive the integral identities, we adapt integration-by-parts (IBP) reduction~\cite{Tkachov:1981wb,Chetyrkin:1981qh,Laporta:2000dsw} and the differential equations method~\cite{Kotikov:1990kg,Remiddi:1997ny,Henn:2013pwa}, both developed for multiloop Feynman integrals. The auxiliary mass flow method (AMFlow) also uses these techniques to determine boundary data~\cite{Liu:2017jxz,Liu:2021wks}. In de Sitter spacetime, Chen and Feng~\cite{Chen:2023iix} applied these methods to tree-level correlators. Recursive reduction of integrals over products of Hankel functions leads to differential equations in $\mathrm d\log$ form. Chen, Feng, and Tao~\cite{Chen:2024glu} subsequently determined the boundary data for these equations. The method has also been applied to loop integrals in de Sitter spacetime~\cite{Chen:2026dqp}.\footnote{Related developments in de Sitter spacetime include automated IBP reduction and numerical evaluation of correlators~\cite{Chen:2026iwf,Chen:2026vll}, the extension to strongly mixed modes~\cite{Chattopadhyay:2026jlq}, and canonical differential equations for massless bubble integrals~\cite{Chen:2026qmx}.}

The radial integrals for Schwarzschild black holes admit a similar recursive IBP reduction to a finite set of master integrals at each order. We combine the coefficients multiplying each master integral symbolically, resolving cancellations among source terms before numerical evaluation.

In units $2M=1$, we regulate the integrals with a factor $(r-1)^\delta$ at the horizon and an exponential cutoff $e^{-k(r-1)}$ at infinity. Differentiation with respect to $k$ inserts a factor of $-(r-1)$ into the integrand, so the IBP identities reduce the derivatives to the same master integrals. This leads to a finite system of differential equations in one auxiliary variable. At large positive $k$, the cutoff localizes the integrals near the horizon, where a series expansion fixes the initial data. We evolve the system toward the regular singular point $k=0$, where the cutoff is removed. Comparing the source integrals at the same points on two successive turns around the origin isolates their logarithmic terms. Averaging the analytic remainder over the circle gives the physical limit.

In the companion Letter~\cite{Chen:2026wlo}, we used this method to compute scattering amplitudes and QNM coupling coefficients through fourth order. Here we derive the reduction at arbitrary order and show how the master integrals determine both the observable strain at null infinity and the horizon data needed at the next order.

Section~\ref{sec:setup} defines the coupling coefficients and fixes the parent normalization. Section~\ref{sec:matching} relates the driven master amplitudes to the Bondi shear and shows why the local subtraction cancels from the strain. In Sec.~\ref{sec:ibp} we show how a rescaling of the radial fields preserves the rational form of the source coefficients under repeated contractions. Section~\ref{sec:evaluation} derives the block-triangular system in the auxiliary variable $k$, determines its singularities, and uses its monodromy to recover the physical integrals.

\section{Schwarzschild perturbations and nonlinear couplings}
\label{sec:setup}

Consider $N$ linear perturbations of a Schwarzschild black hole. We seek the contribution to the outgoing strain proportional to the product of their amplitudes. It first appears at order $N$ in the perturbative expansion of the Einstein equations.

\subsection{Perturbative Einstein equations}
\label{sec:background}

We use geometric units $G=c=2M=1$, where $M$ is the mass of the black hole. The background Schwarzschild metric is
\begin{equation}
 \begin{gathered}
 g_0=-f\,\dd t^2+f^{-1}\,\dd r^2+r^2\gamma_{AB}\,\dd x^A\,\dd x^B,\\
 f=1-\frac1r ,
 \end{gathered}
 \label{eq:background}
\end{equation}
where $\gamma_{AB}$ is the metric of the unit two-sphere in angular coordinates $x^A=(\theta,\varphi)$. The event horizon is at $r=1$. We define the tortoise coordinate $r_*$, the derivative operator $D_*$, and the retarded and advanced times $u$ and $v$ by
\begin{equation}
 \begin{gathered}
 r_*=r+\ln(r-1),\qquad D_*=\frac{\dd}{\dd r_*}=f\frac{\dd}{\dd r},\\
 u=t-r_*,\qquad v=t+r_* .
 \end{gathered}
 \label{eq:tortoise}
\end{equation}
A prime denotes $\dd/\dd r$. We use the time dependence $e^{-\ii\omega t}$. The parent frequencies satisfy
\begin{equation}
 \text{Scattering: }\Im\omega=0,\; \omega\ne0;\quad
 \text{QNM: }\Im\omega<0.
 \label{eq:physicalfrequencies}
\end{equation}

\emph{Perturbative Einstein hierarchy.} We expand the spacetime metric around $g_0$ in a formal parameter $\epsilon$:
\begin{equation}
 g=g_0+\epsilon h^{(1)}+\epsilon^2 h^{(2)}+\cdots=g_0+\sum_{n\ge1}\epsilon^n h^{(n)} .
 \label{eq:metricexpansion}
\end{equation}
The Einstein tensor $G[g]$ has the expansion
\begin{equation}
 G[g_0+\delta g]=\sum_{j\ge1}G^{(j)}[\delta g,\dots,\delta g].
 \label{eq:einsteinexpansion}
\end{equation}
Here $G^{(j)}$ is symmetric and $j$-linear in the metric perturbation (so $G^{(1)}$ is the linearized Einstein operator)~\cite{Brizuela:2006ne,Brizuela:2007zza,Brizuela:2009qd,Spiers:2023mor}.
Collecting powers of $\epsilon$ in $G[g]=0$ gives $G^{(1)}[h^{(1)}]=0$ at first order and, at each order $n\ge2$,
\begin{equation}
 \begin{gathered}
 G^{(1)}\bigl[h^{(n)}\bigr]=\cT^{(n)},\\
 \cT^{(n)}=-\sum_{j=2}^n\sum_{\substack{n_1+\dots+n_j=n\\n_1,\dots,n_j\ge1}}G^{(j)}\bigl[h^{(n_1)},\dots,h^{(n_j)}\bigr] ,
 \end{gathered}
 \label{eq:hierarchy}
\end{equation}
where the inner sum runs over ordered compositions $n_1+\dots+n_j=n$ of $n$. Because $\cT^{(n)}$ involves only lower orders, we solve Eq.~\eqref{eq:hierarchy} recursively. We call any field of order $n\ge2$ \emph{driven}. At
second order, $\cT^{(2)}=-G^{(2)}[h^{(1)},h^{(1)}]$. At third order,
\begin{equation}
 \cT^{(3)}=-G^{(3)}\bigl[h^{(1)},h^{(1)},h^{(1)}\bigr]-2\,G^{(2)}\bigl[h^{(2)},h^{(1)}\bigr] .
 \label{eq:thirdorder}
\end{equation}
\begin{figure}[!b]
 \centering
 \includegraphics[width=.96\columnwidth]{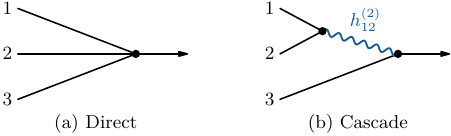}
 \caption{The two terms in the cubic source [Eq.~\eqref{eq:thirdorder}]. The blue line denotes the intermediate field $h^{(2)}_{12}$ of Eq.~\eqref{eq:mixedpairfields}.}
 \label{fig:source-trees}
\end{figure}

The first term is the direct $1+1+1$ vertex [Fig.~\ref{fig:source-trees}(a)]. The second is the $2+1$ \emph{cascade} [Fig.~\ref{fig:source-trees}(b)]. Its factor of two follows from the symmetry of $G^{(2)}$ under exchange of its two arguments.
Write $h^{(1)}=\sum_{i=1}^N h_i^{(1)}$ for a superposition of $N\ge2$ formally independent linear vacuum perturbations, which we call \emph{parent modes}.
For three first-order parent waves $h_1^{(1)},h_2^{(1)},h_3^{(1)}$, only pairs with distinct labels $i\ne j$ contribute to the part of the cascade linear in each parent amplitude. The modes themselves may be identical. Retaining these pairs gives
\begin{equation}
 \begin{aligned}
 h^{(2)} &\supset h_{12}^{(2)}+h_{23}^{(2)}+h_{31}^{(2)},\\
 G^{(1)}[h_{ij}^{(2)}] &= -2G^{(2)}[h_i^{(1)},h_j^{(1)}].
 \end{aligned}
 \label{eq:mixedpairfields}
\end{equation}
In Fig.~\ref{fig:source-trees}(b), parents 1 and 2 generate $h_{12}^{(2)}$, which couples to parent 3 at the second vertex. Cyclic permutations give the other two cascades.

\subsection{Harmonic decomposition and mode coupling}
\label{sec:angular}

By spherical symmetry, the radial equations are independent of the azimuthal numbers $m_i$. The Wigner--Eckart theorem~\cite{Varshalovich:1988ifq} separates the dependence on $m_i$ from the reduced amplitudes in Eq.~\eqref{eq:reducedreadout}. We use orthonormal scalar harmonics $Y_{\ell m}$ with $D^2Y_{\ell m}=-\ell(\ell+1)Y_{\ell m}$~\cite{Martel:2005ir}. Here $D^2=D_AD^A$, where $D_A$ is the covariant derivative of the unit-sphere metric $\gamma_{AB}$. We raise and lower angular indices with $\gamma_{AB}$ and use $\dd\Omega=\sin\theta\,\dd\theta\,\dd\varphi$, where the indices $A,B$ run over $\{\theta,\varphi\}$.

The two-dimensional orbit metric is $g_{ab}$ ($a,b\in\{t,r\}$ or $\{u,r\}$), with covariant derivative $\nabla_a$, radial
gradient $r_a=\nabla_ar$, and Levi-Civita tensor $\varepsilon_{ab}$ ($\varepsilon_{tr}=\varepsilon_{ur}=1$).

For each $(\ell,m)$, the even- and odd-parity components of the metric perturbation and source are~\cite{Martel:2005ir}
\begin{equation}
 \begin{aligned}
 (h_{\mu\nu})_E&=
 \begin{pmatrix}
 p_{ab}Y_{\ell m}&j_aY_B\\[2pt]
 j_bY_A&r^2(K\gamma_{AB}Y_{\ell m}+G\,Y_{AB})
 \end{pmatrix},\\[5pt]
 (\cT_{\mu\nu})_E&=
 \begin{pmatrix}
 T_{ab}Y_{\ell m}&T_aY_B\\[2pt]
 T_bY_A&T_0\gamma_{AB}Y_{\ell m}+T_2Y_{AB}
 \end{pmatrix},\\[5pt]
 (h_{\mu\nu})_O&=
 \begin{pmatrix}
 0&\ii h_aX_B\\[2pt]
 \ii h_bX_A&\ii h_2X_{AB}
 \end{pmatrix},\\[5pt]
 (\cT_{\mu\nu})_O&=
 \begin{pmatrix}
 0&\ii T_aX_B\\[2pt]
 \ii T_bX_A&\ii T_2X_{AB}
 \end{pmatrix}.
 \end{aligned}
 \label{eq:blockmetric}
\end{equation}

Here $a,b$ and $A,B$ label the orbit-space and spherical components, respectively. The parity labels on $T_a$ and $T_2$ are implicit. Each parity sector has its own source coefficients.

The tensor bases in these matrices are
\begin{equation}
 \begin{gathered}
 Y_A=D_AY_{\ell m},\qquad \gamma_{AB}Y_{\ell m},\qquad X_A=-\varepsilon_A{}^BD_BY_{\ell m},\\
 Y_{AB}=D_AD_BY_{\ell m}+\tfrac12\ell(\ell+1)\gamma_{AB}Y_{\ell m},\\
 X_{AB}=-\tfrac12(\varepsilon_A{}^CD_B+\varepsilon_B{}^CD_A)D_CY_{\ell m}.
 \end{gathered}
 \label{eq:oddangularharmonic}
\end{equation}
Here $\varepsilon_A{}^B=\varepsilon_{AC}\gamma^{CB}$ and $\varepsilon_{\theta\varphi}=\sin\theta$. We expand odd fields in $\ii X_A$ and $\ii X_{AB}$
so that no factor of $\ii$ enters the angular coupling coefficients; all odd master functions and amplitudes refer to this basis.
We write $\lambda=(\ell-1)(\ell+2)/2$. The divergences of the tensor harmonics are given in Appendix~\ref{app:harmonics}.

The combinations $h_+-\ii h_\times$ and $h_++\ii h_\times$ have spin weights $-2$ and $+2$, respectively. We expand them using spin-weighted harmonics ${}_sY_{\ell m}$ and a complex null dyad $(m^A,\bar m^A)$ (Appendix~\ref{app:harmonics}). The tensor-to-spin projection is
\begin{equation}
 \begin{gathered}
 \bar m^A\bar m^BY_{AB}=\bar m^A\bar m^B(\ii X_{AB})=\kappa_\ell\,{}_{-2}Y_{\ell m},\\[2pt]
 m^A\partial_A=(\partial_\theta+\ii\csc\theta\,\partial_\varphi)/\sqrt2,\\[2pt]
 \kappa_\ell=\tfrac12\sqrt{(\ell-1)\ell(\ell+1)(\ell+2)}=\sqrt{\lambda(\lambda+1)}.
 \end{gathered}
 \label{eq:dyadstrainfactor}
\end{equation}
Here $\bar m^A$ is the complex conjugate, with $m^A\bar m_A=1$ and $m^Am_A=\bar m^A\bar m_A=0$. The left subscript $s$ in ${}_sY_{\ell m}$ denotes spin weight under rotations of the dyad, and these harmonics are unit normalized~\cite{Goldberg:1966uu}. The factor $\kappa_\ell$ comes from projecting the tensor harmonics onto ${}_{-2}Y_{\ell m}$. We abbreviate $\kappa_i\equiv\kappa_{\ell_i}$ and $\kappa_{\mathrm{d}}\equiv\kappa_{\ell_{\mathrm{d}}}$. We project products of harmonics by successive applications of the Gaunt integral [Eq.~\eqref{eq:gaunt}], which enforces addition of the spin weights and azimuthal numbers.
For fixed parent multipoles and daughter multipole $\ell_{\mathrm d}$, all allowed intermediate angular momenta in a chosen coupling order form a complete coupling basis~\cite{Varshalovich:1988ifq}. We choose sequential coupling, for which the dependence on $m_i$ is given by
\begin{equation}
 C_{\bm\ell}=\prod_{j=2}^{N}\langle\ell_{1\cdots j-1}m_{1\cdots j-1}\,\ell_jm_j|\ell_{1\cdots j}m_{1\cdots j}\rangle .
 \label{eq:angularcouplingfactor}
\end{equation}
Here $\bm\ell=(\ell_{12},\ell_{123},\dots,\ell_{1\cdots N-1})$ is the tuple of intermediate angular-momentum quantum numbers in this coupling order: $\ell_{1\cdots j}$ is the angular momentum obtained by coupling the first $j$ parents, with $\ell_{1\cdots1}=\ell_1$, $\ell_{1\cdots N}=\ell_{\mathrm d}$, and $m_{1\cdots j}=\sum_{i=1}^{j}m_i$. Clebsch--Gordan products in other coupling orders are expanded in this basis using Wigner $6j$ recoupling coefficients, independent of the azimuthal numbers.

\emph{Parity and contributing multipoles.} Under the antipodal map, a harmonic $(\ell,P)$ acquires the sign
$(-1)^\ell\eta_P$. Hence a channel driven by $n$ parents $i_1,\dots,i_n$ at multipole $\ell$ and parity $P$ vanishes unless
\begin{equation}
 \begin{gathered}
 \prod_{q=1}^n(-1)^{\ell_{i_q}}\eta_{i_q}=(-1)^\ell\eta_P ,\\
 \eta_E=+1,\qquad \eta_O=-1,\qquad \eta_i\equiv\eta_{P_i}.
 \end{gathered}
 \label{eq:parityselection}
\end{equation}
For a given set of parents, the multipole $\ell$ uniquely determines the parity $P$ at every vertex, including the final one. By the repeated triangle inequalities of Eq.~\eqref{eq:gaunt}, an intermediate multipole $\ell$ is allowed if it can be formed from its constituent parents and coupled with the remaining parents to reach
$\ell_{\mathrm{d}}$. Intermediate fields therefore populate the radiative blocks $\ell\ge2$ of both parities
as well as the constrained blocks $(0,E)$, $(1,E)$, and $(1,O)$ (the odd monopole $(0,O)$ vanishes identically).

\emph{Parent modes and daughter channels.} Parent $i$ carries labels $(\omega_i,\ell_i,m_i,P_i)$. Frequencies and azimuthal numbers add at each vertex. Each multipole of the response multilinear in all $N$ parents defines a \emph{daughter channel} with
\begin{equation}
 \omega_{\mathrm{d}}=\sum_{i=1}^N\omega_i,\qquad m_{\mathrm{d}}=\sum_{i=1}^N m_i .
 \label{eq:daughterlabels}
\end{equation}
We label a driven field, intermediate or final, by its parent combination and angular projection. For example, with parity labels suppressed, $220\times220\to(4,4)$ denotes the $(4,4)$ response at $2\omega_{220}$, where $220$ labels the fundamental $(2,2)$ QNM and the last digit is the overtone index.

\subsection{Bondi shear and gravitational-wave strain}
\label{sec:observable}

Outgoing Bondi--Sachs coordinates $(u,r,x^A)$ use retarded time $u=t-r_*$ and areal radius $r$~\cite{Bondi:1962px,Sachs:1962wk,Madler:2016xju}. The Bondi gauge sets $\hat{g}_{rr}=\hat{g}_{rA}=0$ and normalizes the angular determinant. In these coordinates the background metric is
\begin{equation}
 g_0=-f\,\dd u^2-2\,\dd u\,\dd r+r^2\gamma_{AB}\,\dd x^A\,\dd x^B .
 \label{eq:bondibackground}
\end{equation}
At $\mathcal I^+$, the full angular metric and its perturbative coefficients satisfy
\begin{equation}
 \begin{aligned}
 \hat{g}_{AB}&=r^2\gamma_{AB}+\sum_{n\ge1}\epsilon^n \hat{h}^{(n)}_{AB},\\
 \sigma_{AB}&=\sum_{n\ge1}\epsilon^n\sigma^{(n)+}_{AB},\\
 \hat{g}_{AB}&=r^2\gamma_{AB}+r\sigma_{AB}+O(1),\qquad \gamma^{AB}\sigma_{AB}=0 .
 \end{aligned}
 \label{eq:bondiangularmetric}
\end{equation}

For a channel at order $n$, let $\sigma^{(n)\pm}_{\ell P}$ denote the shear coefficient of the $(\ell,m,P)$ mode at $\mathcal I^\pm$. For a single frequency $\omega$ we suppress the factors $e^{-\ii\omega u}$ at $\mathcal I^+$ and $e^{-\ii\omega v}$ at $\mathcal I^-$. At $\mathcal I^+$ these coefficients are fixed by
\begin{equation}
 \begin{gathered}
 \sigma^{(n)+}_{AB}\equiv\sigma^{(n)+}_{\ell E}Y_{AB}+\ii\sigma^{(n)+}_{\ell O}X_{AB},\\
 \hat{h}^{(n)}_{AB}=r\sigma^{(n)+}_{AB}+O(1),
 \end{gathered}
 \label{eq:bondisheardefinition}
\end{equation}
with $\gamma^{AB}\sigma^{(n)+}_{AB}=0$. When the order is clear, we abbreviate $\sigma^\pm_{\ell P}\equiv\sigma^{(n)\pm}_{\ell P}$.

The physical observable is the gravitational-wave strain at future null infinity $\mathcal I^+$. The projections onto the angular dyad are
\begin{equation}
 \begin{gathered}
 h_+-\ii h_\times=r^{-2}\bar m^A\bar m^B \hat{g}_{AB},\\
 h_++\ii h_\times=r^{-2}m^Am^B \hat{g}_{AB}.
 \end{gathered}
 \label{eq:polarizations}
\end{equation}
We use the spin-weight $-2$ component throughout. By Eqs.~\eqref{eq:bondisheardefinition} and~\eqref{eq:dyadstrainfactor}, the daughter strain satisfies
\begin{equation}
 \frac{r}{M}\bigl(h^{(N)}_+-\ii h^{(N)}_\times\bigr)\to
 2e^{-\ii\omega_{\mathrm d}u}\sum_{\ell,P}\kappa_\ell\,\sigma^+_{\ell P}\,{}_{-2}Y_{\ell m_{\mathrm d}},
 \label{eq:strain}
\end{equation}
where $2M=1$. At $\mathcal I^-$ we use the same angular dyad and advanced time $v=t+r_*$.

\subsection{Master variables and sourced Regge--Wheeler equations}
\label{sec:rwz}

At each order $n$, the equation $G^{(1)}[h^{(n)}]=\cT^{(n)}$ separates into modes labeled by $(\omega,\ell,m,P)$. Each radiative mode is described by a master function and its radial derivative $(\Psi_P,D_*\Psi_P)$~\cite{Regge:1957td,Zerilli:1970se,Moncrief:1974am,Cunningham:1978zfa,Martel:2005ir}. The monopole and dipole obey constraint equations~\cite{Brizuela:2009qd,Spiers:2023mor}.

\emph{RW gauge.} For $\ell\ge2$ we impose $G=j_a=0$ in even parity and $h_2=0$ in odd parity. With the lower-order gauge fixed, we use $\delta h=-\pounds_\xi g_0$ at order $n$ and adopt the harmonic conventions of Eq.~\eqref{eq:blockmetric}. With $(\xi_a,\xi_A)=(q_aY_{\ell m},qY_A)$ in even parity and $(0,\ii\xi X_A)$ in odd parity, the gauge transformation to RW gauge is fixed by~\cite[Secs.~IV~A and V~A]{Martel:2005ir}
\begin{equation}
 \xi=\frac{h_2}{2},\quad q=\frac{r^2G}{2},\quad q_a=j_a-\frac12r^2\partial_aG .
 \label{eq:rwgaugeparameters}
\end{equation}
The linear gauge invariants reduce to the metric coefficients in RW gauge,
\begin{equation}
 \begin{aligned}
 \widetilde h_a&=h_a-\frac12r^2\partial_a(h_2/r^2),\\
 \widetilde p_{ab}&=p_{ab}-\nabla_aq_b-\nabla_bq_a,\\
 \widetilde K&=K+(\lambda+1)G-\frac2r r^aq_a .
 \end{aligned}
 \label{eq:eveninvariants}
\end{equation}

\emph{Master functions.} For odd parity we use the Cunningham--Price--Moncrief (CPM) variable~\cite{Cunningham:1978zfa,Martel:2005ir}. For even parity we use the Mukkamala--Pere\~niguez (MP) variable~\cite{Mukkamala:2024dxf,Poisson:2025oic}. In our normalization,
\begin{equation}
 \begin{aligned}
 \Psi_O[h]&=\frac r\lambda\,\varepsilon^{ab}\Big(\nabla_ah_b-\frac2r r_ah_b\Big),\\
 \Psi_E[h]&=\frac r{\lambda(\lambda+1)}\Big(\lambda\widetilde K+r^ar^b\widetilde p_{ab}-r\,r^a\nabla_a\widetilde K\Big).
 \end{aligned}
 \label{eq:masterfunctionals}
\end{equation}
Our $\Psi_E$ equals $\psi_{\rm MP}/[2\lambda(\lambda+1)]$ in the notation of Poisson~\cite{Poisson:2025oic}. The self-dual curvature construction of Mukkamala and Pere\~niguez~\cite{Mukkamala:2024dxf} gives the same vacuum equation $\cL_\ell\Psi_P=0$ for both parities, with
\begin{equation}
 \cL_\ell=D_*^2+\omega^2-V_\ell,\qquad
 V_\ell=f\left[\frac{\ell(\ell+1)}{r^2}-\frac3{r^3}\right].
 \label{eq:rwz}
\end{equation}

\emph{Sources.} The linear differential map $S_P$ from the linearized Einstein tensor to the radial source satisfies~\cite{Martel:2005ir,Poisson:2025oic,Pereniguez:2026avs}
\begin{equation}
 \cL_\ell\Psi_P[h]=S_P[G^{(1)}[h]] .
 \label{eq:scalarizationmap}
\end{equation}
For the source components of Eq.~\eqref{eq:blockmetric} and time dependence $e^{-\ii\omega t}$, we obtain
\begin{gather}
 S_O[\cT]=\frac{2rf}\lambda\bigl(-\ii\omega\,T_r-\partial_rT_t\bigr),\label{eq:oddsource}\\
 S_E[\cT]=\frac{1}{\lambda(\lambda+1)}\Big\{r^2f(\partial_rT_{tt}+\ii\omega T_{tr})
 -\tfrac{2\lambda(\lambda+1)f}r T_2\nonumber\\
 \hspace{3em}{}- [(\lambda-1)r+\tfrac12]T_{tt}+[(\lambda+1)r-\tfrac32]f^2T_{rr}\label{eq:evensource}\\
 \hspace{3em}{}+2(\lambda+1-\tfrac3r)f^2T_r+3rf\partial_r(\tfrac f{r^2}T_2)\Big\}.\nonumber
\end{gather}

Applying Eq.~\eqref{eq:scalarizationmap} at order $n$ gives
\begin{equation}
 \cL_\ell\,\Psi_P[h^{(n)}]=S_P[\cT^{(n)}].
 \label{eq:ordermaster}
\end{equation}
\subsection{Metric reconstruction}
\label{sec:reconstruction}
The next-order tensor source $\cT^{(n+1)}$ depends on the metrics $h^{(1)},\ldots,h^{(n)}$. Therefore, after solving Eq.~\eqref{eq:ordermaster}, we reconstruct $h^{(n)}$ locally from $(\Psi_P,D_*\Psi_P,\cT^{(n)})$.

\emph{Odd parity.} Substituting the master function into the vector component equations gives both metric coefficients directly:
\begin{equation}
 \begin{aligned}
 h_t&=\frac f2\,\partial_r\big(r\Psi_O[h]\big)+\frac{r^2}\lambda T_t,\\
 h_r&=-\frac{\ii\omega r}{2f}\Psi_O[h]+\frac{r^2}\lambda T_r,\qquad h_2=0 .
 \end{aligned}
 \label{eq:oddmetric}
\end{equation}

\emph{Even parity.} The trace-free angular equation and the MP definition first express $p_{tt}$ and $p_{rr}$ in terms of $K,D_*K$. Substituting these expressions into the $tr$ equation eliminates the $K'$ terms and gives $p_{tr}$. When we substitute $p_{rr}$ and its derivative into the $tt$ equation, the $K''$ terms cancel, leaving the first-order equation for $K$ derived by Poisson~\cite[Eq.~(6.1)]{Poisson:2025oic},
\begin{equation}
 \begin{gathered}
 (D_*-\Omega_\ell)K=-\Omega_\ell\Big(D_*+\frac{\lambda+1}{r}\Big)\Psi_E+\frac{2r^2}3T_{tt},\\
 \Omega_\ell=\frac{2\lambda(\lambda+1)}3 .
 \end{gathered}
 \label{eq:metricKconstraint}
\end{equation}
Eliminating $D_*K$ from the remaining field equations determines $K$ algebraically for $\ell\ge2$ and $\Omega_\ell^2+\omega^2\ne0$. Equation~\eqref{eq:metricKconstraint} then gives $D_*K$ without differentiating the source. Appendix~\ref{app:radiative} gives the component formulas and specifies which equations to retain at the algebraically special frequencies.

\emph{Constrained multipoles.} The monopole and dipole sectors include perturbations associated with changes in mass, linear momentum, and angular momentum. These sectors carry no independent radiative degrees of freedom but can enter higher-order radiative sources. For a conserved source at nonzero frequency, the constraint equations determine these fields locally in the gauges of Appendix~\ref{sec:constrained}, without further radial integration.

\subsection{Homogeneous solutions and parent normalization}
\label{sec:endpoints}

\begin{figure}[!htb]
 \centering
 \includegraphics[width=.69\columnwidth]{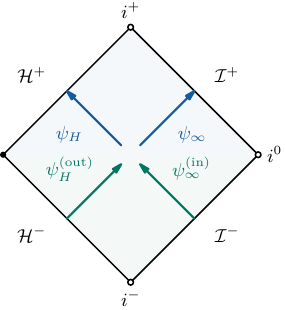}
 \caption{Homogeneous solutions in the Schwarzschild exterior. Blue arrows show the waves entering $\mathcal H^+$ and leaving through $\mathcal I^+$. Green arrows show the complementary solutions emerging from $\mathcal H^-$ and arriving from $\mathcal I^-$.}
 \label{fig:penrose}
\end{figure}

To define the parent modes and their induced response, we choose unit-amplitude ingoing and outgoing bases at the horizon and at infinity.
For nonzero $\omega$, the RW equation $(D_*^2+\omega^2-V_\ell)\psi=0$ has regular singular points
at $r=1$ (with exponents $\mp\ii\omega$) and $r=0$, and an irregular singular point of Poincar\'e rank one at $r=\infty$.
We normalize $\psi_H$ to unit ingoing amplitude at the horizon and $\psi_\infty$ to unit outgoing amplitude at infinity:
\begin{equation}
 \begin{gathered}
 \psi_H(r;\omega)=e^{-\ii\omega r_*}\sum_{p\ge0}a_p(\omega)(r-1)^p,\\
 \psi_\infty(r;\omega)\sim e^{\ii\omega r_*}\sum_{p\ge0}b_p(\omega)r^{-p},\\
 a_0(\omega)=b_0(\omega)=1.
 \end{gathered}
 \label{eq:endpointbases}
\end{equation}
Since the radial equation depends on $\omega^2$, reversing the frequency gives the outgoing solution at the horizon and the incoming solution at infinity (Fig.~\ref{fig:penrose}),
\begin{equation}
 \begin{aligned}
 \psi_H^{(\mathrm{out})}(r;\omega)&=\psi_H(r;-\omega),\\
 \psi_\infty^{(\mathrm{in})}(r;\omega)&=\psi_\infty(r;-\omega).
 \end{aligned}
\end{equation}
We suppress $\ell$ and $\omega$ and write only the radial argument when needed.

Appendix~\ref{app:series} gives the endpoint recurrences.
For $\Im\omega<0$, we select $\psi_\infty$ by imposing Eq.~\eqref{eq:endpointbases} on a complex $r$ ray where the outgoing wave decays, then continuing to the positive real axis~\cite[Sec.~2.7(ii)]{NIST:2026dlm}. As $\omega$ approaches the negative imaginary axis from the right or left, we use limiting rays with $\arg r=3\pi/4$ or $-3\pi/4$, respectively.

\emph{Connection relations.} The Wronskian of two solutions at the same frequency is constant by the radial equation.
With the unit normalization of Eq.~\eqref{eq:endpointbases},
\begin{equation}
 \begin{gathered}
 W[f_1,f_2]\equiv f_1D_*f_2-f_2D_*f_1,\\
 D_*W[f_1,f_2]=0,\\
 W[\psi_\infty^{(\mathrm{in})},\psi_\infty]
 =W[\psi_H,\psi_H^{(\mathrm{out})}]=2\ii\omega.
 \end{gathered}
 \label{eq:wronskiannormalizations}
\end{equation}
Let $B^{(\mathrm{in})}(\omega)$ and $B^{(\mathrm{out})}(\omega)$ be the incoming and outgoing amplitudes of $\psi_H$ at infinity.
We suppress the argument of $B^{(\mathrm{in})}$ and $B^{(\mathrm{out})}$ at the channel frequency $\omega$. The basis transformation and the Wronskian of $\psi_H$ with $\psi_\infty$ give
\begin{equation}
 \begin{gathered}
 \begin{pmatrix}\psi_H\\\psi_H^{(\mathrm{out})}\end{pmatrix}
 =\begin{pmatrix}
 B^{(\mathrm{in})}&B^{(\mathrm{out})}\\
 B^{(\mathrm{out})}(-\omega)&B^{(\mathrm{in})}(-\omega)
 \end{pmatrix}
 \begin{pmatrix}\psi_\infty^{(\mathrm{in})}\\\psi_\infty\end{pmatrix},\\
 W(\omega)\equiv W[\psi_H,\psi_\infty]=2\ii\omega\,B^{(\mathrm{in})} .
 \end{gathered}
 \label{eq:connection}
\end{equation}
Both bases have the same Wronskian [Eq.~\eqref{eq:wronskiannormalizations}], so the connection matrix has unit determinant. Its inverse gives
\begin{equation}
 \begin{pmatrix}\psi_\infty^{(\mathrm{in})}\\\psi_\infty\end{pmatrix}
 =\begin{pmatrix}
 B^{(\mathrm{in})}(-\omega)&-B^{(\mathrm{out})}\\
 -B^{(\mathrm{out})}(-\omega)&B^{(\mathrm{in})}
 \end{pmatrix}
 \begin{pmatrix}\psi_H\\\psi_H^{(\mathrm{out})}\end{pmatrix}.
 \label{eq:infinityathorizon}
\end{equation}
For $\omega\in\mathbb R\setminus\{0\}$, the conjugation relation follows from the reality of the potential and the flux identity from the unit determinant.

\begin{equation}
 \begin{gathered}
 B^{(a)}(-\omega)=B^{(a)}(\omega)^*,\quad a=\mathrm{in},\mathrm{out},\\
 |B^{(\mathrm{in})}(\omega)|^2-|B^{(\mathrm{out})}(\omega)|^2=1.
 \end{gathered}
 \label{eq:realfluxidentity}
\end{equation}

\emph{Parent normalizations.} For a master function of frequency $\omega$, $A^+$ and $A^-$ denote its outgoing and incoming
branch amplitudes at infinity, and $A^H$ its ingoing branch amplitude at the horizon, using the bases of Eq.~\eqref{eq:endpointbases}.
Both scattering and QNM parents are purely ingoing at $\mathcal H^+$ and hence proportional to $\psi_H$. For parent $i$ with labels $(\omega_i,\ell_i,m_i,P_i)$, let $\psi_i$ denote the homogeneous master function. Equation~\eqref{eq:connection} gives
\begin{equation}
 \psi_i=A_i^H\psi_H,\qquad
 \begin{pmatrix}A_i^-\\A_i^+\end{pmatrix}
 =A_i^H\begin{pmatrix}B^{(\mathrm{in})}(\omega_i)\\B^{(\mathrm{out})}(\omega_i)\end{pmatrix}.
 \label{eq:parentamplitudes}
\end{equation}

At a nonzero real frequency, the two components at infinity describe the incident and reflected waves of an \emph{in} mode. At a QNM frequency, $B^{(\mathrm{in})}=0$ and only the outgoing wave remains. We fix $A_i^H$ using the incident strain for an \emph{in} mode and the outgoing strain for a QNM.
In our parity and Fourier conventions, the linear radiation formulas~\cite{Martel:2005ir,Poisson:2025oic} follow from the vacuum limit of Sec.~\ref{sec:shearmatching},
\begin{equation}
 \begin{gathered}
 A^+=\zeta_{\ell P}(\omega)\,\sigma^+_{\ell P},\qquad
 A^-=\eta_P\zeta_{\ell P}(-\omega)\,\sigma^-_{\ell P},\\
 \zeta_{\ell E}(\omega)=1-\frac{\ii\omega}{\Omega_\ell},\qquad \zeta_{\ell O}(\omega)=1 .
 \end{gathered}
 \label{eq:gammaparity}
\end{equation}
Here $\Omega_\ell=2\lambda(\lambda+1)/3$, and $\eta_P$ is the parity sign of Eq.~\eqref{eq:parityselection}.
We normalize each parent to unit strain amplitude as defined in Eq.~\eqref{eq:strain}. Writing $\sigma_i^\pm=\sigma^{(1)\pm}_{\ell_iP_i}$, we obtain the following master functions from Eqs.~\eqref{eq:parentamplitudes} and~\eqref{eq:gammaparity}.
\begin{enumerate}
 \item \emph{QNM parent.} At a QNM frequency~\cite{Leaver:1985ax}, $B^{(\mathrm{in})}(\omega_i)=0$ and $\Im\omega_i<0$. Setting the outgoing strain amplitude $2\kappa_i\sigma_i^+=1$ gives
 \begin{equation}
  \psi_i=\frac{\zeta_{\ell_i P_i}(\omega_i)}{2\kappa_i B^{(\mathrm{out})}(\omega_i)}\,\psi_H .
  \label{eq:qnmparent}
 \end{equation}
 For each $\ell_i$, we include the fundamental QNM and its overtones with $\Re\omega_i>0$, together with their mirror partners at $-\omega_i^*$. These frequencies are independent of $m_i$ and $P_i$.
 \item \emph{Scattering parent.} For an \emph{in} mode at nonzero real $\omega_i$, setting the incident strain amplitude $2\kappa_i\sigma_i^-=1$ gives
 \begin{equation}
  \psi_i=\frac{\eta_i\zeta_{\ell_i P_i}(-\omega_i)}{2\kappa_i B^{(\mathrm{in})}(\omega_i)}\,\psi_H .
  \label{eq:scatteringparent}
 \end{equation}
 The denominator is nonzero by Eq.~\eqref{eq:realfluxidentity}. The reflected strain amplitude is
 \begin{equation}
  2\kappa_i\sigma_i^+=\eta_i\frac{\zeta_{\ell_i P_i}(-\omega_i)}{\zeta_{\ell_i P_i}(\omega_i)}
  \frac{B^{(\mathrm{out})}(\omega_i)}{B^{(\mathrm{in})}(\omega_i)} .
  \label{eq:scatteringparentshear}
 \end{equation}
\end{enumerate}
The parity sign $\eta_i$ enters the conversion from incident strain to the master function in Eq.~\eqref{eq:gammaparity}. For real frequencies, the even-parity ratio $\zeta_{\ell E}(-\omega)/\zeta_{\ell E}(\omega)$ has unit modulus and gives the Chandrasekhar phase in the reflection amplitude.

\subsection{Boundary conditions and coupling coefficients}
\label{sec:conditions}
\emph{Boundary conditions for the driven solution.} A fixed source still allows the addition of homogeneous waves.
At each order $n\ge2$, we impose two boundary conditions (Fig.~\ref{fig:penrose}):
\begin{enumerate}
 \item The field is purely ingoing at the future horizon $\mathcal H^+$.
 \item No incoming news is present at $\mathcal I^-$, so no radiation is injected from infinity beyond the specified scattering parents.
\end{enumerate}
Section~\ref{sec:incoming} determines the coefficient of $\psi_H$ from the second condition.

\emph{Coupling coefficient.} We assign a separate amplitude to each parent and denote the coefficient of their product in the outgoing Bondi shear by $\sigma_{\mathrm d}^+$. For the unit-strain normalization of Eqs.~\eqref{eq:qnmparent} and~\eqref{eq:scatteringparent}, the coupling coefficient is
\begin{equation}
 \cR=\frac{2\kappa_{\mathrm d}\sigma_{\mathrm d}^+}{\prod_g\mu_g!}.
 \label{eq:readout}
\end{equation}
Here $\mu_g$ counts parents with the same boundary condition, frequency, $(\ell,m)$, and parity. Permuting these labels gives $\mu_g!$ copies of the same contribution. The contribution to the daughter strain amplitude is $\cR$ times the product of the outgoing QNM and incident scattering strain amplitudes.
For a daughter with a QNM parent, interpreting this coefficient as the amplitude of a term in the late-time retarded waveform requires the assumptions in Appendix~\ref{app:late}.

\emph{Reduced amplitudes.} With the angular factors of Eq.~\eqref{eq:angularcouplingfactor}, we obtain
\begin{equation}
 \cR=\frac{1}{\prod_g\mu_g!}\sum_{\bm\ell}C_{\bm\ell}\cR_{\bm\ell}.
 \label{eq:reducedreadout}
\end{equation}
The reduced coefficients $\cR_{\bm\ell}$ are computed for labeled parents and are independent of the azimuthal numbers $m_i$. The multiplicities are determined once the $m_i$ are specified.

\emph{Frequency domain.} We consider radiative parents and daughters with $\ell_i,\ell_{\mathrm d}\ge2$. We retain all allowed intermediate multipoles, including $\ell=0,1$. For subsets $I$ of the parent labels, the main construction assumes
\begin{align}
 &\text{H1.}\quad\Re\!\left(\sum_{i\in I}\omega_i\right)\neq0,
 \quad\varnothing\neq I\subseteq\{1,\ldots,N\},
 \label{eq:frequencyH1}\\
 &\text{H2.}\quad W_\ell\!\left(\sum_{i\in I}\omega_i\right)\neq0,
 \quad 2\le |I|\le N.
 \label{eq:frequencyH2}
\end{align}
Here $\ell$ runs over the allowed radiative multipoles of subset $I$.
In the complex-frequency plane, H1 keeps every frequency sum off the imaginary axis, avoiding both the static point $\omega=0$
and the negative-imaginary-axis branch cut~\cite{Leaver:1986response}.
H2 keeps each driven frequency away from the QNM poles of its channel, so the Green-function denominator is nonzero.
If a source excites a QNM at a simple pole, the response contains a term proportional to $t e^{-\ii\omega t}$.
For all-scattering channels, H1 gives nonzero real frequencies, and H2 follows from Eq.~\eqref{eq:realfluxidentity}.

A QNM and its mirror provide a simple exception to H1. Their summed frequency $2\ii\,\Im\omega_i$ lies on the negative imaginary axis, along the branch cut of the retarded Green function.
The two limits of $\psi_\infty$ generally differ~\cite{Casals:2012ng}. To preserve conjugation symmetry, we average the two limits for the driven field, as in Khera and Yang~\cite{Khera:2026lna}. For real offsets $\Delta_{\rm cut}>0$,
\begin{equation}
 \Psi(\omega)=\lim_{\Delta_{\rm cut}\to0^+}
 \frac{\Psi(\omega+\Delta_{\rm cut})+\Psi(\omega-\Delta_{\rm cut})}{2} .
 \label{eq:cutmean}
\end{equation}
Appendix~\ref{app:cut} gives the continuation paths for the two limits. We exclude static channels and partial sums $\omega'$ with $2\ii\omega'\in\mathbb Z_{>0}$, where the horizon recurrence~\eqref{eq:horizonrecurrence} becomes singular.
Appendices~\ref{app:resonance} and~\ref{app:nearresonance} treat exact and near resonances with a parent QNM or its mirror.

\section{Bondi matching and the driven solution}
\label{sec:matching}

At linear order the incoming strain is proportional to the incoming master amplitude. At higher orders the Bondi shear also receives contributions from lower-order perturbations. In scattering, vanishing incoming Bondi news can therefore require a nonzero incoming amplitude of the regularized master function. Part of this wave is reflected by the black hole and contributes to the outgoing strain.

Lower-order gauge transformations already enter second-order waveform extraction~\cite{Brizuela:2009qd,Bucciotti:2024jrv}. Spiers, Pound, and Moxon~\cite{Spiers:2026Bondi} formulated an iterative transformation to Bondi--Sachs gauge in black hole perturbation theory. Leather \emph{et al.}~\cite{Leather:2026Teukolsky} applied this approach in second-order self-force calculations.

We derive the matching relations for both parities at arbitrary order. Keeping the lower-order gauge contributions separate from the local source subtraction allows us to trace how the subtraction cancels from the outgoing strain.

\subsection{Nonlinear transformation to Bondi gauge}
\label{sec:bondiframe}
\label{sec:bondi}

To extract the outgoing shear, we transform the outgoing expansion $g=g_0+\sum_{n\ge1}\epsilon^n h^{(n)}$ of the physical metric at infinity from the reconstruction gauge to Bondi gauge.

In Secs.~\ref{sec:bondi} and~\ref{sec:shearmatching}, we consider only the outgoing branch and omit the superscript $+$ on all outgoing quantities.

At order $n$, Eq.~\eqref{eq:bondiangularmetric} gives the shear as the coefficient of $r$ in the trace-free part of the angular metric,
\begin{equation}
 \sigma^{(n)}_{AB}=\left.(\hat{h}^{(n)}_{AB})^{\mathrm{TF}}\right|_{r^1}.
 \label{eq:bondicoefficientreadout}
\end{equation}
Here $\mathrm{TF}$ denotes the trace-free part with respect to $\gamma_{AB}$ and $\left.\cdots\right|_{r^p}$ denotes a Laurent coefficient.
Bondi coordinates require $\hat g_{rr}=\hat g_{rA}=0$ and fix the area element on each constant-$(u,r)$ cross-section to that of a round sphere of radius $r$. The corresponding conditions are
\begin{equation}
 \begin{gathered}
 \hat{h}^{(n)}_{rr}=0,\qquad \hat{h}^{(n)}_{rA}=0,\\
 \frac{\det(\hat{g}_{AB})}{\det(r^2\gamma_{AB})}
 =\sum_{i=0}^{\infty}\epsilon^i d_i=1.
 \end{gathered}
 \label{eq:bondigauge}
\end{equation}
In the determinant condition, comparing powers of $\epsilon$ and using Eq.~\eqref{eq:bondiangularmetric} for the $r^{-1}$ coefficient of the determinant ratio gives
\begin{equation}
 d_0=1,\quad d_{i\ge1}=0,\quad \gamma^{AB}\sigma^{(n)}_{AB}=0\quad(n\ge1).
 \label{eq:bondiareacoefficients}
\end{equation}

\emph{Bondi gauge fixing.} We use the order-by-order gauge transformations of Refs.~\cite{Bruni:1996im,Brizuela:2007zza} and the Bondi extraction outlined in the companion Letter~\cite{Chen:2026wlo}. We transform to Bondi gauge starting from RW gauge for $\ell\ge2$ and from the gauges specified in Appendix~\ref{sec:constrained} for $\ell=0,1$. At order $n$ the lower-order endpoint metrics, shears, and gauge vectors are known.

Lower-order gauge transformations induce the following metric contribution at order $n$:
\begin{equation}
 h^{(n)}_{\mathrm{ind}}=\left.\left[\overleftarrow{\prod}_{j=1}^{n-1}\exp\!\left(-\epsilon^j\pounds_{\xi^{(j)}}\right)\right]g\right|_{\epsilon^n}-h^{(n)}.
 \label{eq:inducedmetric}
\end{equation}
Here $\pounds_\xi$ denotes the Lie derivative, and the arrow indicates that the rightmost factor ($j=1$) acts first. For example, at $n=2$,
\begin{equation}
 h^{(2)}_{\mathrm{ind}}=-\pounds_{\xi^{(1)}}h^{(1)}+\tfrac12\,\pounds_{\xi^{(1)}}^2 g_0.
 \label{eq:secondorderinduced}
\end{equation}
The order-$n$ Bondi metric perturbation is then
\begin{equation}
 \hat{h}^{(n)}=h^{(n)}+h^{(n)}_{\mathrm{ind}}
 -\pounds_{\xi^{(n)}}g_0.
 \label{eq:bondiordertransform}
\end{equation}
Here $-\pounds_{\xi^{(n)}}g_0$ is the linear gauge term at order $n$, while $h^{(n)}_{\mathrm{ind}}-\pounds_{\xi^{(n)}}g_0$ is the full change at that order.
To impose the Bondi gauge conditions, we write $h=h^{(n)}+h^{(n)}_{\mathrm{ind}}$ and $\xi=\xi^{(n)}$. The required gauge transformation uses the following components of the Lie derivative of the background metric:
\begin{equation}
 \begin{aligned}
 (\pounds_\xi g_0)_{rr}&=-2\partial_r\xi^u,\\
 (\pounds_\xi g_0)_{rA}&=r^2\gamma_{AB}\partial_r\xi^B-D_A\xi^u,\\
 (\pounds_\xi g_0)_{AB}&=2r\xi^r\gamma_{AB}+2r^2D_{(A}\xi_{B)},
 \end{aligned}
 \label{eq:bondiliegauge}
\end{equation}
where $\xi_A=\gamma_{AB}\xi^B$. The $rr$ and $rA$ conditions determine radial derivatives of $\xi^u$ and $\xi^A$. The area condition fixes the trace of $\hat h^{(n)}_{AB}$ in terms of lower-order fields [Eq.~\eqref{eq:lowerbondideterminant}]. The angular trace of the last line is $4r\xi^r+2r^2D_A\xi^A$. The coordinate conditions and the angular trace of the transformation give
\begin{subequations}\label{eq:bonditriangulargauge}
\begin{gather}
 \partial_r\xi^u=-\tfrac12h_{rr},\qquad
 \partial_r\xi^A=r^{-2}\gamma^{AB}(h_{rB}+D_B\xi^u),\label{eq:bondigaugederivatives}\\
 \xi^r=\frac{\gamma^{AB}(h_{AB}-\hat{h}^{(n)}_{AB})}{4r}
       -\frac r2D_A\xi^A.\label{eq:bondigaugeradial}
\end{gather}
\end{subequations}

At fixed $u,x^A$, integrating Eq.~\eqref{eq:bondigaugederivatives} with radial variable $\rho$ gives
\begin{equation}
 \begin{gathered}
 \xi^u=-\frac12\int^r h_{rr}(u,\rho,x^A)\,\dd\rho+C^u(u,x^A),\\
 \xi^A=\int^r\frac{\gamma^{AB}}{\rho^2}
 \bigl(h_{rB}+D_B\xi^u\bigr)(u,\rho,x^A)\,\dd\rho
 +C^A(u,x^A).
 \end{gathered}
 \label{eq:bondigaugeintegrals}
\end{equation}
In the log-free expansion of Appendix~\ref{app:bondivector}, neither integrand contains a $1/\rho$ term. We take Laurent antiderivatives with zero constant term. The radial integration constants $C^u,C^A$ are fixed by the asymptotic frame conditions in Appendix~\ref{app:bondivector}, Eqs.~\eqref{eq:angulargaugeidentity}--\eqref{eq:timeshift}. Relative to the solution $\bar\xi$ with these functions set to zero, the general solution is Eq.~\eqref{eq:homogeneousgauge}; in particular, $D_BC^u$ integrates to the angular shift $-D^AC^u/r$.

At order $n$, the area condition~\eqref{eq:bondigauge} gives
\begin{equation}
 \begin{aligned}
 0={}&d_n=\frac{\gamma^{AB}\hat{h}^{(n)}_{AB}}{r^2}\\
 &{+}\frac{\gamma^{AB}\gamma^{CD}-\gamma^{AC}\gamma^{BD}}{2r^4}
 \sum_{j=1}^{n-1}\hat{h}^{(j)}_{AB}\hat{h}^{(n-j)}_{CD}.
 \end{aligned}
 \label{eq:lowerbondideterminant}
\end{equation}
By Eqs.~\eqref{eq:bondiangularmetric} and~\eqref{eq:bondiareacoefficients}, the angular trace at each order is $O(1)$. In the sum in Eq.~\eqref{eq:lowerbondideterminant}, the product of traces is therefore $O(1)$; only the direct contraction of the two perturbations contributes at $r^2$. Hence
\begin{equation}
 \gamma^{AB}\hat{h}^{(n)}_{AB}
 =\tfrac12\sum_{j=1}^{n-1}\sigma^{(j)}_{AB}\sigma^{(n-j)AB}+O(r^{-1}).
 \label{eq:bonditracecount}
\end{equation}
Substituting this trace and $\xi^A$ from Eq.~\eqref{eq:bondigaugeintegrals} into Eq.~\eqref{eq:bondigaugeradial} gives $\xi^r$, with the constant trace term contributing at order $r^{-1}$.

The radial shift $\xi^r$ in Eq.~\eqref{eq:bondiliegauge} contributes only to the angular trace. Taking the trace-free part of Eq.~\eqref{eq:bondiordertransform} gives
\begin{equation}
 \sigma^{(n)}_{AB}=
 \left.\left[h_{AB}^{\mathrm{TF}}
 -2r^2(D_{(A}\xi_{B)})^{\mathrm{TF}}\right]\right|_{r^1}.
 \label{eq:bondidirectshear}
\end{equation}
Contracting the shear in Eq.~\eqref{eq:bondidirectshear} with the dyads in Eq.~\eqref{eq:polarizations} gives the two polarization combinations at order $n$.

The radial Bondi--Sachs equations determine the remaining metric falloffs from the shear (Appendix~\ref{app:bondiradial}). In the asymptotically inertial frame we obtain
\begin{equation}
 \begin{gathered}
 \hat{h}^{(n)}_{ur}=O(r^{-2}),\qquad \hat{h}^{(n)}_{uu}=O(r^{-1}),\\
 \hat{h}^{(n)}_{uA}=O(1),\qquad
 (\hat{h}^{(n)}_{AB})^{\mathrm{TF}}=O(r).
 \end{gathered}
 \label{eq:bondimetricfalloffs}
\end{equation}
\subsection{Master amplitudes and Bondi shear}
\label{sec:shearmatching}

We can relate the master amplitude directly to the trace-free coefficient of $r$ in Eq.~\eqref{eq:bondicoefficientreadout}. Applying the linear master functional $\Psi_P$ to Eq.~\eqref{eq:bondiordertransform} separates the gauge transformation at order $n$ from the metric induced by lower-order transformations,
\begin{equation}
 \begin{aligned}
 \Psi_P[\hat h^{(n)}]
 &=\Psi_P[h^{(n)}]+\Psi_P[h^{(n)}_{\mathrm{ind}}]
 -\Psi_P[\pounds_{\xi^{(n)}}g_0]\\
 &=\Psi_P[h^{(n)}]+\Psi_P[h^{(n)}_{\mathrm{ind}}].
 \end{aligned}
 \label{eq:bondimastergauge}
\end{equation}
The linear gauge invariance of Eq.~\eqref{eq:masterfunctionals} removes the third term. Extracting the outgoing $r^0$ coefficient of Eq.~\eqref{eq:bondimastergauge}, with $A$ and $A_{\mathrm{ind}}$ defined by the same extraction from the two remaining master functions, gives
\begin{equation}
 \hat A^{(n)}=\left[e^{-\ii\omega r_*}\Psi_P[\hat h^{(n)}]\right]_{r^0}
 =A^{(n)}+A^{(n)}_{\mathrm{ind}}.
 \label{eq:bondimasteramplitude}
\end{equation}
We suppress the order superscript and the common outgoing phase below.

\emph{Odd parity.} In Bondi gauge, $\hat h_r^{(u,r)}=0$ and $\hat h_2=r\sigma_O+O(1)$. At fixed $u$, Eq.~\eqref{eq:eveninvariants} gives
\begin{equation}
 \widetilde h_r^{(u,r)}[\hat h]
 =-\frac{r^2}{2}\partial_r\left(\frac{\hat h_2}{r^2}\right)_u
 =\frac{\sigma_O}{2}+O(r^{-1}).
\end{equation}
We evaluate the same invariant in the RW gauge representative of $\hat h$. Only the order-$n$ gauge is changed, so the source is computed from the lower-order Bondi metric. Writing $\Phi_O=e^{-\ii\omega r_*}\Psi_O[\hat h]$, Eq.~\eqref{eq:oddmetric} gives
\begin{equation}
 \widetilde h_r^{(u,r)}[\hat h]
 =\frac12\partial_r(r\Phi_O)
 +\frac{r^2}{\lambda}\left(T_r+\frac{T_t}{f}\right).
 \label{eq:oddOutgoingRadial}
\end{equation}
Since $T_r+T_t/f=O(r^{-3})$ (Appendix~\ref{app:bondiodd}) and $\Phi_O=\hat A+O(r^{-1})$, comparison gives
\begin{equation}
 \sigma_O=\hat A=A+A_{\mathrm{ind}}.
 \label{eq:oddBondireconstruction}
\end{equation}

\emph{Even parity.} We evaluate the outgoing constant term of the gauge invariant $\widetilde K[\hat h]$ both from the Bondi shear and from the sourced reconstruction. Equations~\eqref{eq:blockmetric} and~\eqref{eq:bondicoefficientreadout} give
\begin{equation}
 (\hat h_{AB})^{\mathrm{TF}}=r^2G\,Y_{AB}=r\sigma_EY_{AB}+O(1).
 \label{eq:bondiharmoniccoefficients}
\end{equation}
Substituting $G=\sigma_E/r+O(r^{-2})$ from Eq.~\eqref{eq:bondiharmoniccoefficients} into Eq.~\eqref{eq:rwgaugeparameters} with $j_u=O(1)$, $j_r=0$, and $\partial_u=-\ii\omega$ gives
\begin{equation}
 q_u=\frac12\ii\omega r\sigma_E+O(1),\qquad
 q_r=\frac12\sigma_E+O(r^{-1}).
 \label{eq:evencompensatingfields}
\end{equation}
Since $K=O(r^{-2})$ and $r^aq_a=-q_u+fq_r$, substituting Eq.~\eqref{eq:evencompensatingfields} into Eq.~\eqref{eq:eveninvariants} leaves only $2q_u/r$ at order $r^0$:
\begin{equation}
 \widetilde K[\hat h]=\ii\omega\sigma_E+O(r^{-1}).
 \label{eq:bondiKconstant}
\end{equation}

The source term in Eq.~\eqref{eq:metricKconstraint} is proportional to $r^2T_{tt}$, so we need only the $r^{-2}$ coefficient of $T_{tt}$. Projecting onto spherical harmonics gives
\begin{equation}
 T_{uu}=\oint Y^*_{\ell m}\hat{\cT}_{uu}\,\dd\Omega
 =\sum_{p=2}^{\infty}T_{uu,p}r^{-p}.
 \label{eq:bondisourceprojection}
\end{equation}
For each lower-order channel, summing Eq.~\eqref{eq:bondisheardefinition} over $\ell\ge2$ gives the shear $\sigma^{(j)}_{AB}$, with news $\mathcal N^{(j)}_{AB}=\partial_u\sigma^{(j)}_{AB}$. For the Bondi metric $\hat g$ truncated at order $n-1$, $G_{uu}=R_{uu}+O(r^{-3})$ (see Eq.~\eqref{eq:bondiTraceReversal}). We restore the order superscripts to distinguish the lower-order fields in each product. Substituting Eq.~\eqref{eq:RuuOrderNPower} into $\hat{\mathcal T}^{(n)}_{uu}=-G_{uu}[\hat g]|_{\epsilon^n}$ and projecting as in Eq.~\eqref{eq:bondisourceprojection} gives
\begin{equation}
 \begin{gathered}
 T^{(n)}_{uu,2}=\frac14\sum_{n_1+n_2=n}\oint Y^*_{\ell m}
 \Bigl[\mathcal N^{(n_1)\,AB}\mathcal N^{(n_2)}_{AB}\\
 -\partial_u^2\bigl(\sigma^{(n_1)\,AB}\sigma^{(n_2)}_{AB}\bigr)\Bigr]\dd\Omega .
 \end{gathered}
 \label{eq:radiationstress}
\end{equation}
For an ordered partition of the $n$ parents into groups of sizes $n_1$ and $n_2$, let $\omega_1$ and $\omega_2$ be the corresponding frequency sums, with $\omega_1+\omega_2=\omega$. Applying the time derivatives to the individual shears and to their product in Eq.~\eqref{eq:radiationstress} gives the contribution of this partition
\begin{equation}
 \begin{aligned}
 &\left.T^{(n)}_{uu,2}\right|_{(n_1,n_2)}=\frac14(\omega^2-\omega_1\omega_2)\\
 &\qquad\qquad\qquad\times\oint Y^*_{\ell m}\sigma^{(n_1)\,AB}\sigma^{(n_2)}_{AB}\,\dd\Omega .
 \end{aligned}
 \label{eq:orderedradiationstress}
\end{equation}

Since $\partial_t=\partial_u$ at fixed $r$, Eq.~\eqref{eq:bondisourceprojection} gives
\begin{equation}
 T_{tt}=T_{uu}
 =T_{uu,2}r^{-2}+O(r^{-3}).
 \label{eq:uucomponents}
\end{equation}
On the outgoing branch we apply $D_*= \partial_{r_*}$ before removing the common phase:
\begin{equation}
 \begin{gathered}
 \Psi_E=e^{\ii\omega r_*}\bigl(\hat A+O(r^{-1})\bigr),\\
 e^{-\ii\omega r_*}D_*\Psi_E=\ii\omega\hat A+O(r^{-1}).
 \end{gathered}
 \label{eq:outgoingphasecoefficient}
\end{equation}
Likewise, the outgoing constant term of $D_*\widetilde K$ is $\ii\omega \widetilde K|_0$. Substituting Eqs.~\eqref{eq:uucomponents} and~\eqref{eq:outgoingphasecoefficient} into Eq.~\eqref{eq:metricKconstraint} at order $r^0$ gives
\begin{equation}
 (\ii\omega-\Omega_\ell)\widetilde K|_0
 =-\ii\omega\Omega_\ell\hat A
 +\frac23T_{uu,2} .
 \label{eq:Kconstantconstraint}
\end{equation}
Substituting $\widetilde K|_0=\ii\omega\sigma_E$ from Eq.~\eqref{eq:bondiKconstant} into Eq.~\eqref{eq:Kconstantconstraint} and combining the result with Eq.~\eqref{eq:oddBondireconstruction}, we obtain
\begin{equation}
 \begin{aligned}
 \left(1-\frac{\ii\omega}{\Omega_\ell}\right)\sigma_E
 &=\hat A-\frac{T_{uu,2}}{\ii\omega\lambda(\lambda+1)},\\
 \sigma_O&=\hat A .
 \end{aligned}
 \label{eq:shearreadout}
\end{equation}
Finally, the outgoing amplitude correction and shear at order $n$ are
\begin{equation}
 \begin{gathered}
 \Delta A=\begin{cases}
 A_{\mathrm{ind}}-\dfrac{T_{uu,2}}{\ii\omega\lambda(\lambda+1)},&P=E,\\[6pt]
 A_{\mathrm{ind}},&P=O,
 \end{cases}\\
 \sigma=\frac{A+\Delta A}{\zeta_{\ell P}(\omega)} .
 \end{gathered}
 \label{eq:rawmatching}
\end{equation}
At linear order the correction vanishes, recovering the outgoing relation in Eq.~\eqref{eq:gammaparity} and, in even parity, the frequency-domain form of the vacuum radiation relation of Poisson~\cite{Poisson:2025oic}. Equation~\eqref{eq:radiationstress} shows that at order $n$, $T_{uu,2}$ depends only on the lower-order shears and their time derivatives.

\subsection{Local source regularization}
\label{sec:completion}

The radial source is a sum of products of lower-order master functions and their first derivatives. The rational coefficients of these products can grow as powers of $r$ even when the outgoing strain amplitude is finite. We remove the nonnegative powers by subtracting a local expression from the master function.

Let $h^{(n)}$ denote the full order-$n$ perturbation. For $n\ge2$ we insert the reconstructed metrics of Sec.~\ref{sec:reconstruction} and Appendix~\ref{app:metric} into Eq.~\eqref{eq:hierarchy} and project with Eqs.~\eqref{eq:oddsource} and~\eqref{eq:evensource}. We recursively substitute the lower-order sources and subtractions and use Eq.~\eqref{eq:ordermaster} to eliminate second and higher radial derivatives. For each lower-order channel $\alpha$ we form the combinations
\[
 \Psi_{\mathrm{reg},\pm}^\alpha
 =\frac12\left(\Psi_{\mathrm{reg}}^\alpha\pm\frac{D_*\Psi_{\mathrm{reg}}^\alpha}{\ii\omega_\alpha}\right).
\]
In this basis the source takes the form
\begin{equation}
 \begin{gathered}
 \cL_\ell\Psi_P[h^{(n)}]=S=S_P[\cT^{(n)}],\quad S=\sum_{\bm s}S_{\bm s}(r)\Psi_{\mathrm{reg},\bm s}(r),\\
 \Psi_{\mathrm{reg},\bm s}=\prod_\alpha\Psi_{\mathrm{reg},s_\alpha}^\alpha,\qquad S_{\bm s}(r)=\sum_{p=-\infty}^d S_{\bm s,p}\,r^p .
 \end{gathered}
 \label{eq:originalsubtraction}
\end{equation}
Here $d$ bounds the powers of $r$ in the source coefficients. In each product of lower-order fields in Eq.~\eqref{eq:originalsubtraction}, $\bm s$ labels the channels $\alpha$ and the component $s_\alpha=\pm$ of each factor. At finite radius the potential couples the two components. Superscripts $\pm$ denote asymptotic branches. The frequencies are $\omega=\sum_\alpha\omega_\alpha$ and $\omega_{\bm s}=\sum_\alpha s_\alpha\omega_\alpha$.
Equation~\eqref{eq:infinityprofile} shows that once the phase of each branch is factored out, both the lower-order master function $\Psi_{\mathrm{reg}}^\alpha$ and its derivative $D_*\Psi_{\mathrm{reg}}^\alpha$ are $O(1)$. The same bound holds for the phase-stripped products $\Psi_{\mathrm{reg},\bm s}$. Canceling the coefficients $S_{\bm s,p}$ for $p\ge0$ in each product leaves an $O(r^{-1})$ remainder for each phase. Local redefinitions of the master variables regularize the second-order sources for outgoing radiation~\cite{Brizuela:2009qd,Bucciotti:2024jrv} and for scattering with both incoming and outgoing waves~\cite{Bucciotti:2026jhr}. We construct the subtraction $Q$ recursively, allowing the factors in each product to be driven fields,
\begin{equation}
 \begin{gathered}
 \Psi_{\mathrm{reg}}=\Psi_P\bigl[h^{(n)}\bigr]-Q,\qquad \Delta S=\cL_\ell Q,\\
 S_{\mathrm{reg}}=S-\Delta S,\qquad \cL_\ell\Psi_{\mathrm{reg}}=S_{\mathrm{reg}}.
 \end{gathered}
 \label{eq:adaptedform}
\end{equation}
On the outgoing branch, substituting Eq.~\eqref{eq:adaptedform} into Eq.~\eqref{eq:bondimastergauge} gives
\begin{equation}
 \begin{aligned}
 \Psi_P[\hat h^{(n)+}]&=\Psi_P[h^{(n)+}]+\Psi_P[h_{\mathrm{ind}}^{(n)+}]\\
 &=\Psi_{\mathrm{reg}}^++Q^++\Psi_P[h_{\mathrm{ind}}^{(n)+}].
 \end{aligned}
 \label{eq:subtractedbondimaster}
\end{equation}
Once Eq.~\eqref{eq:bounds} is satisfied, the regularized outgoing field is bounded after removal of its phase (Appendix~\ref{app:series}\,2). The Bondi master function is also bounded, so
\begin{equation}
 \left[e^{-\ii\omega r_*}\bigl(Q^++\Psi_P[h_{\mathrm{ind}}^{(n)+}]\bigr)\right]_{r^q}=0,\qquad q>0.
 \label{eq:outgoinggrowthcancel}
\end{equation}
Evaluating $Q$ on the outgoing and incoming lower-order solutions gives $Q^+$ and $Q^-$, respectively. In the product basis of Eq.~\eqref{eq:originalsubtraction}, we match the coefficients of each nonnegative power in Eq.~\eqref{eq:adaptedform}:
\begin{equation}
 \begin{gathered}
 (\cL_\ell Q)_{\bm s,p}=S_{\bm s,p},\quad p=0,\ldots,d,\\
 Q=\sum_{\bm s}\sum_{p=0}^{d+1}Q_{\bm s,p}\,r^p\Psi_{\mathrm{reg},\bm s},\\
 e^{\mp\ii\omega r_*}Q^\pm=\sum_{p=-\infty}^{d+1}Q_p^\pm r^p .
 \end{gathered}
 \label{eq:bounds}
\end{equation}

For each lower-order channel $\alpha$, define the radial doublet
\begin{equation}
 \bm\Psi_{\mathrm{reg}}^\alpha\equiv\bigl(\Psi_{\mathrm{reg}}^\alpha,\;D_*\Psi_{\mathrm{reg}}^\alpha\bigr)^{\mathsf T}.
 \label{eq:radialdoublet}
\end{equation}
For linear parents $Q^\alpha=S^\alpha=0$. For each channel of multipole $\ell_\alpha$, Eq.~\eqref{eq:adaptedform} gives
\begin{equation}
 D_*\bm\Psi_{\mathrm{reg}}^\alpha=\begin{pmatrix}0&1\\-\omega_\alpha^2&0\end{pmatrix}\bm\Psi_{\mathrm{reg}}^\alpha
 +\begin{pmatrix}0\\V_{\ell_\alpha}\Psi_{\mathrm{reg}}^\alpha+S_{\mathrm{reg}}^\alpha\end{pmatrix}.
 \label{eq:staterule}
\end{equation}
Since $S_{\mathrm{reg}}^\alpha=O(r^{-1})$ by Eq.~\eqref{eq:bounds} and $V_{\ell_\alpha}=O(r^{-2})$, only the constant matrix preserves the explicit power of $r$. We diagonalize this matrix with $T_\alpha$:
\begin{equation}
 \begin{gathered}
 T_\alpha\equiv\frac12\begin{pmatrix}1&1/(\ii\omega_\alpha)\\1&-1/(\ii\omega_\alpha)\end{pmatrix},\\
 T_\alpha\begin{pmatrix}0&1\\-\omega_\alpha^2&0\end{pmatrix}T_\alpha^{-1}
 =\begin{pmatrix}\ii\omega_\alpha&0\\0&-\ii\omega_\alpha\end{pmatrix}.
 \end{gathered}
 \label{eq:radialdiagonalization}
\end{equation}
The components in Eq.~\eqref{eq:originalsubtraction} can thus be written in matrix form as
\begin{equation}
 \bm\Psi_{\mathrm{reg},\pm}^\alpha\equiv\bigl(\Psi_{\mathrm{reg},+}^\alpha,\;\Psi_{\mathrm{reg},-}^\alpha\bigr)^{\mathsf T}
 =T_\alpha\bm\Psi_{\mathrm{reg}}^\alpha .
 \label{eq:upm}
\end{equation}
Applying Eq.~\eqref{eq:upm} to Eq.~\eqref{eq:staterule} gives
\begin{equation}
 \begin{aligned}
 D_*\Psi_{\mathrm{reg},\pm}^\alpha
 &=\pm\ii\omega_\alpha \Psi_{\mathrm{reg},\pm}^\alpha
 \pm\frac{V_{\ell_\alpha}\Psi_{\mathrm{reg}}^\alpha+S_{\mathrm{reg}}^{\alpha}}{2\ii\omega_\alpha}\\
 &=\pm\ii\omega_\alpha \Psi_{\mathrm{reg},\pm}^\alpha
 \pm\frac{S_{\mathrm{reg},-1}^{\alpha}}{2\ii\omega_\alpha r}+O(r^{-2}).
 \end{aligned}
 \label{eq:upmderivative}
\end{equation}

\emph{Matching each product.} Starting with $Q=0$, we descend from $p=d$ to $p=0$. Let $\bar S_{\bm s,p}$ denote the coefficient of $r^p\Psi_{\mathrm{reg},\bm s}$ in the current residual $S-\cL_\ell Q$.

For equal signs, $\omega_{\bm s}=\pm\omega$. The leading power $r^{p+1}$ cancels when $\cL_\ell$ acts on $r^{p+1}\Psi_{\mathrm{reg},\bm s}$. At the next power, Eq.~\eqref{eq:upmderivative} gives
\begin{equation}
 \left[\cL_\ell(r^{p+1}\Psi_{\mathrm{reg},\bm s})\right]_{\bm s,p}
 =2\ii(p+1)\omega_{\bm s}.
 \label{eq:equalproductpivot}
\end{equation}
At this power, a source insertion in Eq.~\eqref{eq:upmderivative} involves only $S_{\mathrm{reg},-1}^{\alpha}$, the coefficient of $1/r$ in the lower-order source. Appendix~\ref{app:series}\,2 shows that only mixed-sign products contribute to this coefficient after the sum over internal angular momenta. Such an insertion cannot generate an equal-sign product. The equal-sign equations therefore decouple, giving
\begin{equation}
 Q_{\bm s,p+1}=\frac{\bar S_{\bm s,p}}{2\ii(p+1)\omega_{\bm s}},\qquad Q_{\bm s,0}=0 .
 \label{eq:equalsignpower}
\end{equation}
We then recompute the residual with the full $\cL_\ell Q$, including the terms generated at the same power in the mixed-sign sector.

For mixed signs, we have
\[
 \omega^2-\omega_{\bm s}^2=4\left(\sum_{\alpha:s_\alpha=+}\omega_\alpha\right)
  \left(\sum_{\alpha:s_\alpha=-}\omega_\alpha\right).
\]
Both sums are nonzero by H1 since each involves a nonempty subset of the parents. We set $Q_{\bm s,d+1}=0$ in this sector. Using the updated residual, we find
\begin{gather}
 \cL_\ell(r^p\Psi_{\mathrm{reg},\bm s})
 =(\omega^2-\omega_{\bm s}^2)r^p\Psi_{\mathrm{reg},\bm s}+O(r^{p-1}),
 \label{eq:completionpivots}\\
 Q_{\bm s,p}=\frac{\bar S_{\bm s,p}}{\omega^2-\omega_{\bm s}^2}.
 \label{eq:mixedpower}
\end{gather}

The subtraction leaves an $O(r^{-1})$ source for each product. For the two radiative phases $e^{\pm\ii\omega r_*}$, Appendix~\ref{app:series}\,2 shows that the source starts at $O(r^{-2})$. This gives the falloff used in Eq.~\eqref{eq:upmderivative} at the next order.

Equations~\eqref{eq:bondimasteramplitude}, \eqref{eq:rawmatching}, and~\eqref{eq:adaptedform} and their incoming counterparts give
\begin{gather}
 A^{\pm}=A_{\mathrm{reg}}^{\pm}+Q_0^{\pm},
 \label{eq:regamplitudes}\\
 \sigma^\pm=\frac{A_{\mathrm{reg}}^\pm+Q_0^\pm+\Delta A^\pm}{\zeta_{\ell P}(\pm\omega)}
 \begin{cases}
 1,&\mathcal I^+,\\
 \eta_P,&\mathcal I^-,
 \end{cases}
 \label{eq:matchingtheorem}
\end{gather}
where $Q_0^\pm$ are the constant terms in Eq.~\eqref{eq:bounds} and $\Delta A^-$ is the incoming Bondi correction given in Eq.~\eqref{eq:advconstant}.

\subsection{Green function and outgoing strain}
\label{sec:driven}
\label{sec:incoming}
\begin{figure}[!htb]
 \centering
 \includegraphics[width=.96\columnwidth]{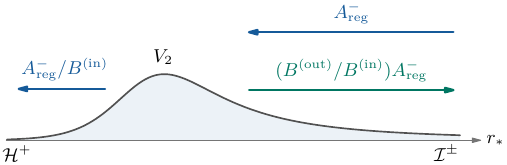}
 \caption{Scattering of the homogeneous solution in Eq.~\eqref{eq:greenfielddecomposition} by the Regge--Wheeler potential, shown for $\ell=2$. Vanishing incoming Bondi news fixes the incident master amplitude $A_{\rm reg}^-$. The reflected wave (green) contributes to the outgoing strain.}
 \label{fig:matching}
\end{figure}

We require the incoming news at $\mathcal I^-$ to vanish at each order $n\ge2$, for any combination of scattering and QNM parents. Once the lower-order fields are known, only $A_{\mathrm{reg}}^+$ is needed to determine $\sigma^+$ from Eq.~\eqref{eq:matchingtheorem}. The outgoing and incoming branches at infinity satisfy
\begin{equation}
 \Psi_{\mathrm{reg}}^\pm=e^{\pm\ii\omega r_*}[A_{\mathrm{reg}}^\pm+O(r^{-1})],\qquad r\to\infty .
 \label{eq:physicalendpointdata}
\end{equation}
With the horizon condition of Sec.~\ref{sec:conditions}, the regularized master function at order $n$ is
\begin{equation}
 \Psi_{\mathrm{reg}}=\Psi_{\rm hom}^{(n)}+\cG[S_{\mathrm{reg}}],\qquad
 \Psi_{\rm hom}^{(n)}=\frac{A_{\mathrm{reg}}^-}{B^{(\mathrm{in})}}\psi_H .
 \label{eq:greenfielddecomposition}
\end{equation}
At order $n$, $\Psi_{\mathrm{reg}}$ and $S_{\mathrm{reg}}$ correspond to $\Psi^{(n)}$ and $S^{(n)}$ in the Letter~\cite{Chen:2026wlo}. The source integral is ingoing at the horizon and outgoing at infinity. In tortoise coordinates $x=r_*$ and $y=r_*'$, it reads
\begin{equation}
 \begin{aligned}
 \cG[S](x)&=\int_{-\infty}^\infty\!\dd y\,\cG(x,y)S(y),\\
 \cG(x,y)&=\frac1W\begin{cases}
 \psi_\infty(x)\psi_H(y),&y<x,\\
 \psi_H(x)\psi_\infty(y),&y>x.
 \end{cases}
 \end{aligned}
 \label{eq:drivenfield}
\end{equation}
For real frequencies, the contribution from $y>x$ in Eq.~\eqref{eq:drivenfield} vanishes as $x\to\infty$. Extending the other integral to $y=\infty$ changes it by $O(r^{-1})$. Terms with zero net phase decay as $r^{-2}$ or faster [Eq.~\eqref{eq:radiativefalloff}], while the $r^{-1}$ terms oscillate by H1. The remaining term gives the outgoing wave,
\begin{equation}
 \cG[S_{\mathrm{reg}}](x)
 =\frac{\psi_\infty(x)}{W}
 \underbrace{\int_{-\infty}^{\infty}\!\dd y\,\psi_H(y)S_{\mathrm{reg}}(y)}_{\displaystyle\cJ_+}
 +O(r^{-1}).
 \label{eq:outamplitude}
\end{equation}
Here $\cJ_+$ is the source integral denoted by $\cJ$ in the Letter. To determine the horizon amplitude of an intermediate field we also need the integral with the outgoing horizon solution,
\begin{equation}
 \cJ_-=\int_{-\infty}^{\infty}\!\dd y\,\psi_H^{(\mathrm{out})}(y)S_{\mathrm{reg}}(y).
 \label{eq:complementaryintegral}
\end{equation}
At infinity, the homogeneous term in Eq.~\eqref{eq:greenfielddecomposition} takes the form
\begin{equation}
 \Psi_{\rm hom}^{(n)}
 = A_{\mathrm{reg}}^-\left(\psi_\infty^{(\mathrm{in})}+\frac{B^{(\mathrm{out})}}{B^{(\mathrm{in})}}\psi_\infty\right).
 \label{eq:inoutamps}
\end{equation}
Adding the two outgoing contributions gives
\begin{equation}
 A_{\mathrm{reg}}^+=\frac{\cJ_+}{W}+\frac{B^{(\mathrm{out})}}{B^{(\mathrm{in})}}A_{\mathrm{reg}}^- .
 \label{eq:drivenreflection}
\end{equation}
The second term is the reflected part of the homogeneous solution (Fig.~\ref{fig:matching}).

\emph{Incoming boundary condition.} For $n\ge2$, the condition at $\mathcal I^-$ in Sec.~\ref{sec:conditions} implies $\sigma^-=0$ since $\omega\ne0$. The incoming branches of Eqs.~\eqref{eq:regamplitudes} and~\eqref{eq:matchingtheorem} then give
\begin{equation}
 A^-=-\Delta A^-,\qquad A_{\mathrm{reg}}^-=-Q_0^--\Delta A^- .
 \label{eq:incomingcondition}
\end{equation}
Let $T_{vv,2}^-$ denote the coefficient of $r^{-2}$ in the incoming source projected at fixed advanced time $v$. The incoming counterpart of Eq.~\eqref{eq:rawmatching} is
\begin{equation}
 \Delta A^-=\begin{cases}
 A_{\mathrm{ind}}^-+\dfrac{T_{vv,2}^-}{\ii\omega\lambda(\lambda+1)},&P=E,\\[6pt]
 A_{\mathrm{ind}}^-,&P=O.
 \end{cases}
 \label{eq:advconstant}
\end{equation}
Substituting Eq.~\eqref{eq:incomingcondition} into Eq.~\eqref{eq:drivenreflection} and using Eq.~\eqref{eq:matchingtheorem}, we obtain
\begin{equation}
 \begin{aligned}
 \zeta_{\ell P}(\omega)\sigma^+&=\frac{\cJ_+}{W}+A_{\rm match},\\
 A_{\rm match}&=Q_0^++\Delta A^+\\
 &\quad-\frac{B^{(\mathrm{out})}}{B^{(\mathrm{in})}}(Q_0^-+\Delta A^-).
 \end{aligned}
 \label{eq:physicalamplitudes}
\end{equation}
The last term in $A_{\rm match}$ is the reflected part of the homogeneous solution fixed by vanishing incoming news. At second order, an analogous reflected contribution appears when Bucciotti \emph{et al.}~\cite[Eq.~(36)]{Bucciotti:2026jhr} convert between two regularized master variables. Their choice of master variable preserves the linear relation to strain for incoming and outgoing waves [their Eq.~(25)]. We retain $Q_0^\pm+\Delta A^\pm$ explicitly at each order and show below that the strain is independent of the choice of subtraction.

For the daughter channel, Eq.~\eqref{eq:readout} gives the coupling coefficient
\begin{equation}
 \cR=\frac{2\kappa_{\mathrm d}}{\zeta_{\ell_{\mathrm d}P_{\mathrm d}}(\omega_{\mathrm d})\prod_g\mu_g!}
 \left(\frac{\cJ_+}{W}+A_{\rm match}\right).
 \label{eq:finalcoupling}
\end{equation}

\emph{QNM parents.} A QNM parent has no incoming component at infinity [Eq.~\eqref{eq:qnmparent}]. Any product of incoming branches that includes this parent therefore vanishes. Under H1, no mixed-sign product can have the incoming phase $e^{-\ii\omega r_*}$. Hence $Q_0^-=\Delta A^-=0$, and Eq.~\eqref{eq:incomingcondition} gives $A_{\mathrm{reg}}^-=0$. Equation~\eqref{eq:physicalamplitudes} then reduces to
\begin{equation}
 \zeta_{\ell P}(\omega)\sigma^+=\frac{\cJ_+}{W}+Q_0^++\Delta A^+ .
 \label{eq:qnmparentresponse}
\end{equation}

\emph{Independence of the local subtraction.} By the definition of $\Psi_{\mathrm{reg}}$ in Eq.~\eqref{eq:adaptedform}, we recover the original master field by adding $Q$ to Eq.~\eqref{eq:greenfielddecomposition}. Substituting Eq.~\eqref{eq:incomingcondition} gives
\begin{equation}
 \Psi_P\bigl[h^{(n)}\bigr]=\cG[S_{\mathrm{reg}}]-\frac{Q_0^{-}+\Delta A^{-}}{B^{(\mathrm{in})}(\omega)}\,\psi_H+Q .
 \label{eq:physicalfield}
\end{equation}
Let $\delta Q$ be a local term that preserves the falloff of $S_{\mathrm{reg}}$ at both endpoints and introduces no outgoing wave at the horizon. For fixed lower-order physical metrics, $\Delta A^\pm$ is unchanged under the shift
\begin{equation}
 \begin{gathered}
 Q\to Q+\delta Q,\qquad Q_0^\pm\to Q_0^\pm+\delta Q_0^\pm,\\
 S_{\mathrm{reg}}\to S_{\mathrm{reg}}-\cL_\ell\delta Q .
 \end{gathered}
 \label{eq:subtractionshift}
\end{equation}
As in Eq.~\eqref{eq:greenfielddecomposition}, we take $\delta Q$ as a particular solution for the source $\cL_\ell\delta Q$ and impose the ingoing horizon condition and zero incoming amplitude at infinity:
\begin{equation}
 \cG[\cL_\ell\delta Q]=\delta Q+c\psi_H,\qquad 0=\delta Q_0^-+cB^{(\mathrm{in})} .
 \label{eq:subtractionparticular}
\end{equation}
All terms in $\delta Q$ cancel in Eq.~\eqref{eq:physicalfield}, leaving both $\Psi_P[h^{(n)}]$ and $\sigma^+$ unchanged.

\subsection{Horizon amplitude and perturbative recursion}
\label{sec:horizondata}

For the daughter channel, $\cJ_+$ suffices to determine $\sigma^+$ once the lower-order fields are fixed. An intermediate field must also supply horizon data for the next order (Sec.~\ref{sec:seeds}). Its horizon amplitude depends on both $\cJ_+$ and $\cJ_-$. We generate the horizon series from Eq.~\eqref{eq:horizonrecurrence} with $A_{\mathrm{reg}}^H$ as the leading coefficient. From Eq.~\eqref{eq:greenfielddecomposition} and the unit horizon amplitude of $\psi_H$, we obtain
\begin{equation}
 \begin{aligned}
  &A_{\mathrm{reg}}^H=\lim_{r\to1}e^{\ii\omega r_*}\Psi_{\mathrm{reg}}(r)\\
  &\quad =\frac{A_{\mathrm{reg}}^-}{B^{(\mathrm{in})}}+\lim_{r\to1}e^{\ii\omega r_*}\cG[S_{\mathrm{reg}}](r_*) .
 \end{aligned}
 \label{eq:horizonamplitudelimit}
\end{equation}
First take $\omega$ real. Near the horizon, $\psi_H$, $\psi_\infty$, and $S_{\mathrm{reg}}/f$ are bounded. Since $\dd r_*=\dd r/f$, the contribution from $y<x$ in Eq.~\eqref{eq:drivenfield} is $O(r-1)$. For $y>x$, $e^{\ii\omega r_*}\psi_H\to1$ and the lower limit $y=x$ tends to $-\infty$. Thus
\begin{equation}
 A_{\mathrm{reg}}^H=\frac{A_{\mathrm{reg}}^-}{B^{(\mathrm{in})}}+\frac{1}{W}\int_{-\infty}^\infty\psi_\infty\,S_{\mathrm{reg}}\,\dd r_* .
 \label{eq:horizonamplitude}
\end{equation}
Equations~\eqref{eq:infinityathorizon} and~\eqref{eq:outamplitude}--\eqref{eq:complementaryintegral} give
\begin{equation}
 \int_{-\infty}^\infty\psi_\infty\,S_{\mathrm{reg}}\,\dd r_*
 =B^{(\mathrm{in})}\cJ_--B^{(\mathrm{out})}(-\omega)\cJ_+ .
 \label{eq:horizonfullintegral}
\end{equation}
Substituting into Eq.~\eqref{eq:horizonamplitude} and using Eq.~\eqref{eq:incomingcondition}, we obtain
\begin{equation}
 A_{\mathrm{reg}}^H=\frac{B^{(\mathrm{in})}\cJ_--B^{(\mathrm{out})}(-\omega)\cJ_+}{W}-\frac{Q_0^-+\Delta A^-}{B^{(\mathrm{in})}} .
 \label{eq:physicalhorizonamplitude}
\end{equation}
For complex frequencies, we analytically continue both the outgoing and horizon amplitude relations using the regulated integrals of Sec.~\ref{sec:radialcontinuation}.
At the next order, the horizon amplitude fixes the series used to initialize the master integrals, while the asymptotic coefficients at infinity determine the Bondi corrections. Together with the local reconstruction formulas, these endpoint data suffice to evaluate the new integrals without reconstructing the intermediate fields throughout the exterior.
\section{Recursive integration-by-parts reduction}
\label{sec:ibp}

In the cubic cascade of Fig.~\ref{fig:source-trees}(b), parents 1 and 2 generate a second-order field that couples to parent 3. Substituting the Green-function solution for this field into the cubic source integral would introduce a second radial integration. Instead, we use the RW equation for the regularized second-order field, including its homogeneous part, inside the integral. The source term in this equation contracts the internal line in Fig.~\ref{fig:blocks}.

\subsection{Analytic regulator and auxiliary variable}
\label{sec:radialcontinuation}

Individual terms in the radial integrals of Eqs.~\eqref{eq:outamplitude} and~\eqref{eq:complementaryintegral} can diverge at the horizon. We insert $(r-1)^\delta$ and analytically continue in $\delta$, as in dimensional regularization.

In the differential equations method, one differentiates the master integrals with respect to a kinematic variable. If the resulting integrals remain within the original families, IBP identities reduce them to the same set of master integrals. One can then evolve the master integrals from known initial values by solving a closed system of ordinary differential equations in that variable. Here, however, the radial fields themselves depend on the mode frequency $\omega$. Differentiation introduces integrals containing $\partial_\omega\Psi$ that lie outside the families covered by our IBP identities.

Motivated by the large-energy expansion of de Sitter correlators~\cite{Chen:2024glu}, we keep the mode frequencies fixed and introduce the auxiliary exponential factor $e^{-k(r-1)}$. Differentiating with respect to $k$ inserts a factor of $-(r-1)$ while leaving the radial fields unchanged. The resulting integrals belong to the same family and can therefore be reduced to the master integrals by IBP. Furthermore, at large positive $k$ the cutoff localizes the integrals near the horizon. As shown in Sec.~\ref{sec:seeds}, the horizon expansions then provide the initial data for the differential equations in $k$.

The factor $(r-1)^\delta$ regulates the radial integrals at the horizon, while $e^{-k(r-1)}$ damps the integrands at infinity. We derive the IBP identities for sufficiently large $\Re\delta$ and $\Re k$, so that the boundary terms vanish at both endpoints. The weighted radial integrals are
\begin{equation}
 \begin{aligned}
 &\begin{pmatrix}\cJ_+\\\cJ_-\end{pmatrix}(k,\delta)
 =\int_{-\infty}^\infty (r-1)^\delta e^{-k(r-1)}\\
 &\qquad\times\begin{pmatrix}\psi_H\\\psi_H^{(\mathrm{out})}\end{pmatrix} S_{\mathrm{reg}}\,\dd r_* .
 \end{aligned}
 \label{eq:regintegral}
\end{equation}
At fixed $k$ we take the constant term in the Laurent expansion of each full integral about $\delta=0$. We then take the limit $k\to0^+$ to recover the physical integrals.
\begin{equation}
 \mathcal J_\pm(k)=[\mathcal J_\pm(k,\delta)]_{\delta^0},\qquad
 \mathcal J_\pm=\lim_{k\to0^+}\mathcal J_\pm(k).
 \label{eq:jk}
\end{equation}

\subsection{Radial doublets and integral families}
\label{sec:whatcomputed}

We group the integrals in Eq.~\eqref{eq:regintegral} by the radial fields they contain. Within an integral family $V$, the rational coefficients and the placement of first derivatives may vary. Let $\mathcal A_V$ be the ordered set of field labels, including the label $\alpha_H$ of the test solution. For each field of order $n_\alpha$, define the radial doublet $\bm\Phi^\alpha$ with components $a_\alpha=0,1$:
\begin{equation}
 \begin{aligned}
 \Phi^\alpha_0&=\frac{\Psi_{\mathrm{reg}}^{\alpha}}{r^{3n_\alpha}(r-1)^{-\ii\omega_\alpha}},\\
 \Phi^\alpha_1&=\partial_r\Phi^\alpha_0+\frac{3(n_\alpha-1)}r\,\Phi^\alpha_0 .
 \end{aligned}
 \label{eq:stripweight}
\end{equation}
For a first-order parent $i$, $\Psi_{\mathrm{reg}}^\alpha=\psi_i$. The homogeneous test solution labeled by $\alpha_H$ is $\psi_H$ for $\cJ_+$ and $\psi_H^{(\mathrm{out})}$ for $\cJ_-$. Both satisfy the same homogeneous equation, which depends on $\omega^2$. We therefore use $n_{\alpha_H}=1$, $\ell_{\alpha_H}=\ell$, and $\omega_{\alpha_H}=\omega$ in Eq.~\eqref{eq:stripweight} for both solutions. Their different horizon behavior enters through the boundary data.
At the horizon the doublets for $\cJ_+$ are analytic. For $\cJ_-$ the outgoing test component is analytic after factoring out $(r-1)^{2\ii\omega-a_{\alpha_H}}$.

The homogeneous RW equation has exponents $3$ and $-1$ at $r=0$. We use the larger exponent for each parent and the ingoing exponent $-\ii\omega_\alpha$ at the horizon. The shift in $\Phi^\alpha_1$ removes the dependence on $n_\alpha$ from the coefficient of $\Phi^\alpha_0$ in $\partial_r\Phi^\alpha_1$. The first-order system has only simple poles at $r=0,1$, and the matrices inverted to reduce poles at $r=0$ have negative integer eigenvalues (Appendix~\ref{app:reduction}).

The power $3n_\alpha$ is chosen so that the rescaling factors cancel in each product contributing to the source. If $j$ fields of orders $n_a$ and frequencies $\omega_a$ source a field of order $n=\sum_a n_a$ and frequency $\omega=\sum_a\omega_a$, then
\begin{equation}
 \prod_{a=1}^j \left[r^{3n_a}(r-1)^{-\ii\omega_a}\right]
 =r^{3n}(r-1)^{-\ii\omega}.
 \label{eq:prefactors}
\end{equation}
Thus the factors from the input fields cancel the rescaling of the driven field. Using $r^3$ at every order would leave a factor $r^{3(j-1)}$ in a product of $j$ fields.

For each family $V$, we collect the products of radial doublets in the vector
\begin{equation}
 \bm\Phi_V=\bigotimes_{\alpha\in\mathcal A_V}\bm\Phi^\alpha,\qquad
 (\bm\Phi_V)_{\boldsymbol a}=\prod_{\alpha\in\mathcal A_V}\Phi^\alpha_{a_\alpha},
 \label{eq:kroneckerstates}
\end{equation}
where $\boldsymbol a=(a_\alpha)_{\alpha\in\mathcal A_V}$. Including the test solution gives the common factor $r^{3n+3}(r-1)^{-2\ii\omega}$. We use $\dd r_*=r\,\dd r/(r-1)$ and absorb the rational factors into the integer powers $n_0,n_1$ by partial fractions. The integrals in $V$ then take the form
\begin{equation}
 \bm I_V[n_0,n_1]=\int_1^\infty
 \frac{(r-1)^{\delta-2\ii\omega}e^{-k(r-1)}}{r^{n_0}(r-1)^{n_1}}
 \bm\Phi_V(r)\,\dd r .
 \label{eq:family}
\end{equation}
The choice of test solution is implicit in $\bm I_V$. Collecting the source coefficients in vectors $\bm c_V[n_0,n_1]$ in the same component order gives
\begin{equation}
 \cJ_\pm(k,\delta)=\sum_{V,n_0,n_1}
 \bm c_V[n_0,n_1]^{\mathsf T}\bm I_V[n_0,n_1].
 \label{eq:familysum}
\end{equation}
The IBP identities couple these families through the sources of the driven fields~\cite{Chen:2023iix,Chen:2024glu,Chen:2026wlo}.
At third order, the four input patterns are
\begin{equation}
 \begin{aligned}
 \mathcal A_{V_{1|2|3}}&=\{1,2,3,H\},&\quad\mathcal A_{V_{12|3}}&=\{12,3,H\},\\
 \mathcal A_{V_{13|2}}&=\{13,2,H\},&\quad\mathcal A_{V_{23|1}}&=\{23,1,H\}.
 \end{aligned}
 \label{eq:thirdorderfamilies}
\end{equation}
A label $ij$ denotes the regularized second-order field generated by parents $i,j$, including its homogeneous part. We write $H$ for the test solution. For example, $\boldsymbol a=(a_{12},a_3,a_H)$ for $V_{12|3}$.
The $1|2|3$ pattern in Eq.~\eqref{eq:thirdorderfamilies} has the topology of Fig.~\ref{fig:source-trees}(a).
The other three patterns assign the parent pairs $12$, $13$, and $23$ to the cascade in Fig.~\ref{fig:source-trees}(b),
with their allowed internal radiative channels included in the sum over $V$.
Local contributions from metric reconstruction, constrained intermediate fields and source regularization are
collected into the same coefficients after their field products are expanded.

The RW equation~\eqref{eq:staterule} becomes a sourced $2\times2$ system,
\begin{equation}
 \partial_r\bm\Phi^\alpha=\mathsf M_\alpha\bm\Phi^\alpha
 +\begin{pmatrix}0\\\widetilde S_{\mathrm{reg}}^{\alpha}\end{pmatrix},\qquad
 \bm\Phi^\alpha=\begin{pmatrix}\Phi^\alpha_0\\\Phi^\alpha_1\end{pmatrix}.
 \label{eq:unifiedsystem}
\end{equation}
With $\lambda_\alpha=(\ell_\alpha-1)(\ell_\alpha+2)/2$, its coefficient matrix has the decomposition
\begin{equation}
 \mathsf M_\alpha=\mathsf M_{\alpha,\infty}
 +\frac{\mathsf M_{\alpha,0}}r+\frac{\mathsf M_{\alpha,1}}{r-1},
 \label{eq:singlefieldconnection}
\end{equation}
\begin{equation}
 \begin{aligned}
 \mathsf M_{\alpha,\infty}&=\begin{pmatrix}0&1\\-\omega_\alpha^2&0\end{pmatrix},\\
 \mathsf M_{\alpha,0}&=\begin{pmatrix}
 -3(n_\alpha-1)&0\\
 4-2\lambda_\alpha-5\ii\omega_\alpha&-3n_\alpha-2
 \end{pmatrix},\\
 \mathsf M_{\alpha,1}&=\begin{pmatrix}
 0&0\\
 -4+5\ii\omega_\alpha-2\omega_\alpha^2+2\lambda_\alpha&2\ii\omega_\alpha-1
 \end{pmatrix}.
 \end{aligned}
 \label{eq:singlefieldblocks}
\end{equation}
The source is the regularized scalar source of Eq.~\eqref{eq:adaptedform} expressed in the doublet basis:
\begin{equation}
 \widetilde S_{\mathrm{reg}}^{\alpha}=
 \frac{S_{\mathrm{reg}}^{\alpha}}{f^2r^{3n_\alpha}(r-1)^{-\ii\omega_\alpha}} .
 \label{eq:strippedsource}
\end{equation}
The factor $f^{-2}$ comes from the coefficient of $\partial_r^2\Psi_{\mathrm{reg}}^{\alpha}$ in $D_*^2\Psi_{\mathrm{reg}}^{\alpha}$; the remaining denominator
is the rescaling factor in Eq.~\eqref{eq:stripweight}.
First-order parents have $\widetilde S_{\mathrm{reg}}^i=0$, whereas a driven field has a source polynomial in lower-order doublet components.
With the boundary conditions of Sec.~\ref{sec:driven}, the field has the representation
\begin{equation}
 \bm\Phi^\alpha(r)=\bm\Phi^{\alpha,\mathrm{hom}}(r)
 +\int_1^\infty\mathsf G_\alpha(r,r')
 \begin{pmatrix}0\\\widetilde S_{\mathrm{reg}}^{\alpha}(r')\end{pmatrix}\dd r' .
 \label{eq:fieldgreenrepresentation}
\end{equation}
For a driven field the integral obeys the boundary conditions of Eq.~\eqref{eq:drivenfield}. The homogeneous term supplies the incident amplitude fixed by Eq.~\eqref{eq:incomingcondition}. The $2\times2$ Green kernel $\mathsf G_\alpha(r,r')$ carries a field index at $r$
and a source index at $r'$, and satisfies
\begin{equation}
 (\partial_r-\mathsf M_\alpha)\mathsf G_\alpha(r,r')
 =\delta_{\rm D}(r-r')\mathbf1_2 ,
 \label{eq:fieldgreen}
\end{equation}
where $\delta_{\rm D}$ is the Dirac distribution.

By Eq.~\eqref{eq:prefactors}, the coefficients of the rescaled source retain their $O(r^{-1})$ decay and have poles only at $r=0,1$. Source insertions therefore require no reduction of polynomial weights in the construction of the differential system (Sec.~\ref{sec:masterde}).

\emph{Parity and the two radial integrals $\cJ_\pm$.} Because the RW potential at fixed $\ell$ is independent of parity, the IBP identities,
masters $\{\bm I_V[1,0],\bm I_V[0,1]\}$, and differential equation~\eqref{eq:masterde} take the same form in even and odd parity.
The test solutions $\psi_H$ and $\psi_H^{(\mathrm{out})}$ satisfy the same homogeneous equation. For a given source, $\cJ_\pm$ share the reduction coefficients in Eq.~\eqref{eq:reduction} and the coefficient matrix in Eq.~\eqref{eq:masterde}, but have different boundary data.

\subsection{Integration-by-parts identities}
\label{sec:families}

Denote the integrand of $\bm I_V[n_0,n_1]$ in Eq.~\eqref{eq:family} by $\widehat{\bm I}_V[n_0,n_1]$.
Integrating the total derivative in the convergence domain selected in Sec.~\ref{sec:radialcontinuation} gives
\begin{equation}
 \int_1^\infty\partial_r\widehat{\bm I}_V[n_0,n_1] \,\dd r=\bm0 .
 \label{eq:ibptotalderivative}
\end{equation}
The Leibniz rule separates the explicit weight from the field product,
\begin{equation}
 \begin{split}
 \partial_r\widehat{\bm I}_V[n_0,n_1]
 ={}&\left(-k-\frac{n_0}{r}+\frac{\delta-2\ii\omega-n_1}{r-1}\right)
 \widehat{\bm I}_V[n_0,n_1]\\
 &+\frac{(r-1)^{\delta-2\ii\omega}e^{-k(r-1)}}{r^{n_0}(r-1)^{n_1}}
 \partial_r\bm\Phi_V .
 \end{split}
 \label{eq:ibpleibniz}
\end{equation}
The single-field equation~\eqref{eq:unifiedsystem} gives the product derivative:
\begin{equation}
 \begin{split}
 \partial_r(\bm\Phi_V)_{\boldsymbol a}
 ={}&\sum_{\boldsymbol b\in\{0,1\}^{|\mathcal A_V|}}(\mathsf M_{VV})_{\boldsymbol a\boldsymbol b}(\bm\Phi_V)_{\boldsymbol b}\\
 &+\sum_{\alpha\in\mathcal A_V}\delta_{a_\alpha,1}\widetilde S_{\mathrm{reg}}^{\alpha}
 \prod_{\beta\in\mathcal A_V\setminus\{\alpha\}}\Phi^\beta_{a_\beta}.
 \end{split}
 \label{eq:blockconnection}
\end{equation}
The first term acts within the same family. Its matrix is
\begin{equation}
 \mathsf M_{VV}=\mathsf M_\infty+\frac{\mathsf M_0}{r}+\frac{\mathsf M_1}{r-1},
 \label{eq:familyblocks}
\end{equation}
where the family label on the coefficients is suppressed. With $\mathcal A_V=(\alpha_1,\ldots,\alpha_{|\mathcal A_V|})$, the
coefficients follow from the single-field blocks:
\begin{equation}
 \begin{aligned}
 \mathsf M_\bullet
 &=\sum_{q=1}^{|\mathcal A_V|}\mathbf1_2^{\otimes(q-1)}\otimes\mathsf M_{\alpha_q,\bullet}
 \otimes\mathbf1_2^{\otimes(|\mathcal A_V|-q)},\\
 (\mathsf M_\bullet)_{\boldsymbol a\boldsymbol b}
 &=\sum_{\alpha\in\mathcal A_V}(\mathsf M_{\alpha,\bullet})_{a_\alpha b_\alpha}
 \prod_{\beta\ne\alpha}\delta_{a_\beta b_\beta} .
 \end{aligned}
 \label{eq:diagonalindices}
\end{equation}
Here $\bullet\in\{\infty,0,1\}$ and a zeroth tensor power is the scalar identity.

\begin{figure}[!htb]
 \centering
 \includegraphics[width=.96\columnwidth]{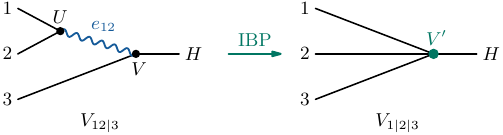}
 \caption{Contraction of the internal edge $e_{12}$. The contact term in Eq.~\eqref{eq:fieldgreen} identifies the radial coordinates of $U$ and $V$. The merged vertex $V^\prime$ contains the three parent fields and the homogeneous test solution $H$ [Eq.~\eqref{eq:mergedslots}].}
 \label{fig:blocks}
\end{figure}

The source terms in Eq.~\eqref{eq:blockconnection} couple $V$ to the families obtained by contracting an internal edge. In the cubic family $V_{12|3}$, for example, replacing field $12$ by its source leaves products of parents 1, 2, and 3 with the test solution. The resulting integrals belong to $V_{1|2|3}$ (Fig.~\ref{fig:blocks}).

We denote the interaction vertex associated with a family by the same letter $V$.
For each driven field $\alpha$, let $\mathcal N_\alpha(V)$ label the vertex contributions to its complete source.
Each source vertex $U$ specifies its input fields and channel data, with rational coefficients $c^U_{\boldsymbol b}$.
The edge $e=(V,U)$ has endpoint labels $e_1=\alpha$ at $V$ and $e_2\in\mathcal A_U$ at $U$; their component indices label
the row and column of $\mathsf G_\alpha$ in Eq.~\eqref{eq:fieldgreenrepresentation}. The source expands as
\begin{equation}
 \widetilde S_{\mathrm{reg}}^{\alpha}
 =\sum_{U\in\mathcal N_\alpha(V)}\sum_{\boldsymbol b}c^U_{\boldsymbol b}
 \prod_{\beta\in\mathcal A_U\setminus\{e_2\}}\Phi^\beta_{b_\beta}.
 \label{eq:sourceinsertion}
\end{equation}
Here $\boldsymbol b$ indexes the components of the input fields at $U$. Source substitution in Eq.~\eqref{eq:blockconnection} contracts $e$ and merges $V$ and $U$ into an effective vertex $V'$.
With distinct labels for the two endpoints, the remaining fields are indexed by
\begin{equation}
 \mathcal A_{V'}=(\mathcal A_V\cup\mathcal A_U)\setminus\{\alpha,e_2\} .
 \label{eq:mergedslots}
\end{equation}
Summing over the input fields gives the vector of source integrals:
\begin{equation}
 \begin{aligned}
 &\bm I_{\mathrm{src}}[n_0,n_1]
 =\sum_{\alpha\in\mathcal A_V\setminus\{\alpha_H\}}\bm I_{\mathrm{src}}^\alpha[n_0,n_1],\\
 &\bigl(\bm I_{\mathrm{src}}^\alpha[n_0,n_1]\bigr)_{\boldsymbol a}\\
 &\quad=\delta_{a_\alpha,1}\int_1^\infty
 \frac{(r-1)^{\delta-2\ii\omega}e^{-k(r-1)}}{r^{n_0}(r-1)^{n_1}}\\
 &\qquad\times\widetilde S_{\mathrm{reg}}^{\alpha}
 \prod_{\beta\in\mathcal A_V\setminus\{\alpha\}}\Phi^\beta_{a_\beta}\,\dd r .
 \end{aligned}
 \label{eq:sourcebyslot}
\end{equation}
Substituting Eq.~\eqref{eq:sourceinsertion} and taking partial fractions gives integrals of the contracted families $V'$;
contributions with the same field and channel data are combined.
Returning to the cubic example, take $\boldsymbol a=(1,0,0)$ in $V_{12|3}$, with the ordering of Eq.~\eqref{eq:thirdorderfamilies}. Only the derivative of $\Phi^{12}_1$ generates a source term in Eq.~\eqref{eq:blockconnection},
\begin{equation*}
 \partial_r\!\left(\Phi^{12}_1\Phi^3_0\Phi^H_0\right)
 \supset \widetilde S_{\mathrm{reg}}^{12}\Phi^3_0\Phi^H_0 .
\end{equation*}
Expanding the quadratic source in the doublets of parents 1 and 2 gives integrals in $V_{1|2|3}$, while all remaining terms in the derivative belong to $V_{12|3}$. This is the contraction of $e_{12}$ in Fig.~\ref{fig:blocks}.

Substituting Eq.~\eqref{eq:blockconnection} into Eq.~\eqref{eq:ibpleibniz} and integrating as in Eq.~\eqref{eq:ibptotalderivative} gives the IBP identity
\begin{equation}
 \begin{aligned}
 \bm0={}&(\mathsf M_0-n_0)\bm I_V[n_0+1,n_1]\\
 &+(\mathsf M_1+\delta-2\ii\omega-n_1)\bm I_V[n_0,n_1+1]\\
 &+(\mathsf M_\infty-k)\bm I_V[n_0,n_1]\\
 &+\bm I_{\mathrm{src}}[n_0,n_1].
 \end{aligned}
 \label{eq:ibpidentity}
\end{equation}
In a sum of a matrix and a scalar, the scalar multiplies the identity matrix. Equation~\eqref{eq:ibpidentity} extends analytically from the common
convergence domain.

\subsection{Recursive reduction and master integrals}
\label{sec:pivots}

Partial fractions express every integral in Eq.~\eqref{eq:family} as a finite linear combination of
$\bm I_V[n_0,0]$ with $n_0\in\mathbb Z$ and $\bm I_V[0,n_1]$ with $n_1\ge0$. The weights fall into three classes:
\begin{equation}
 \begin{array}{lll}
 r^p:&\bm I_V[-p,0],&p\ge0,\\
 r^{-p}:&\bm I_V[p,0],&p\ge1,\\
 (r-1)^{-p}:&\bm I_V[0,p],&p\ge1.
 \end{array}
 \label{eq:weightclasses}
\end{equation}
Each source insertion removes an internal line and increases the number of input fields. At order $n$ there are at most $n$ physical inputs. Repeated insertions end with integrals containing only linear parents and the test solution. We reduce these first. Proceeding in decreasing order of the number of input fields, we then know $\bm I_{\mathrm{src}}$ at each step and use Eq.~\eqref{eq:ibpidentity} to lower the radial weights within the current family.

Applying Eq.~\eqref{eq:ibpidentity} gives the following three recursions, each accompanied by the partial-fraction
expansion of its mixed-denominator term:

\begin{align}
 &\bm I_V[-p,0]=-(\mathsf M_\infty-k)^{-1}\Bigl[(\mathsf M_0+p)\bm I_V[1-p,0]\notag\\
 &\quad {}+(\mathsf M_1+\delta-2\ii\omega)\bm I_V[-p,1]+\bm I_{\mathrm{src}}[-p,0]\Bigr],\label{eq:polynomialrule}\\
 &\bm I_V[-p,1]=\bm I_V[0,1]+\sum\nolimits_{j=0}^{p-1}\bm I_V[-j,0],\qquad p\ge0.\notag
\end{align}
\begin{align}
 &\bm I_V[p,0]=-(\mathsf M_0-p+1)^{-1}\Bigl[(\mathsf M_\infty-k)\bm I_V[p-1,0]\notag\\
 &\quad {}+(\mathsf M_1+\delta-2\ii\omega)\bm I_V[p-1,1]+\bm I_{\mathrm{src}}[p-1,0]\Bigr],\label{eq:poleexample}\\
 &\bm I_V[p-1,1]=\bm I_V[0,1]-\sum\nolimits_{j=1}^{p-1}\bm I_V[j,0],\qquad p\ge2.\notag
\end{align}
\begin{equation}
 \begin{aligned}
  &\bm I_V[0,p]=-(\mathsf M_1+\delta-2\ii\omega-p+1)^{-1}\\
  &\quad \times\Bigl[(\mathsf M_\infty-k)\bm I_V[0,p-1]\\
  &\quad {}+\mathsf M_0\bm I_V[1,p-1]+\bm I_{\mathrm{src}}[0,p-1]\Bigr],\\
  &\bm I_V[1,p-1]=(-1)^{p-1}\bm I_V[1,0]\\
  &\quad {}+\sum\nolimits_{j=1}^{p-1}(-1)^{p-1-j}\bm I_V[0,j],\qquad p\ge2.
 \end{aligned}
 \label{eq:horizonpole}
\end{equation}
In each pair, substituting the partial-fraction identity into the recurrence lowers the polynomial degree or the pole order. All weights in the original family remain in the three classes of Eq.~\eqref{eq:weightclasses}.
The sum in Eq.~\eqref{eq:polynomialrule} is empty at $p=0$, so the recursions terminate at $[1,0]$ and $[0,1]$.

\emph{Master basis.} The two remaining weights, $1/r$ and $1/(r-1)$, determine the two blocks of the master vector for family $V$,
\begin{equation}
 \bm I_V(k,\delta)=
 \begin{pmatrix}
 \bm I_V[1,0]\\[2pt]
 \bm I_V[0,1]
 \end{pmatrix}.
 \label{eq:masterindices}
\end{equation}
Each family supplies $2^{|\mathcal A_V|+1}$ scalar masters before any relations among labeled inputs are imposed, regardless of how many source terms contribute to it. Source insertions reach families with more fields, and their
number is finite at fixed perturbative order. This gives a finite set closed under reduction and differentiation in
$k$~\cite{Chen:2023iix}.

For each choice of test solution, we stack the vectors $\bm I_V$ into a single vector $\bm I$. The reduction of Eq.~\eqref{eq:familysum} gives
\begin{equation}
 \cJ_\pm(k,\delta)=\sum_V
 \bm c_V(k,\delta)^{\mathsf T}\bm I_V(k,\delta).
 \label{eq:reduction}
\end{equation}
Each entry of the reduced coefficient vector $\bm c_V(k,\delta)$ is polynomial in the angular factors from projection and recoupling (Sec.~\ref{sec:angular}), rational in $k$ and $\delta$, and analytic at $\delta=0$.

Different terms in the nonlinear source can contribute to the same master integral. We collect their coefficients symbolically so that cancellations occur before numerical evaluation. For a fixed angular channel, keeping the parent frequencies symbolic allows the same reduction to be used throughout a frequency scan.

\emph{Second and third order.} At second order the two parents and the test solution give $2^3=8$ states. The two pole choices give $16$ scalar masters in the sole family $V_{1|2}$. The differential system is homogeneous because there are no driven fields to contract.
At third order, each of the three cascade patterns in Eq.~\eqref{eq:thirdorderfamilies} contains one second-order input, one parent
and the test solution, giving $16$ masters per allowed intermediate radiative multipole. Contracting the internal edge in each cascade leads to the same three-parent
family, with $32$ masters. The local source supplies the IBP insertion, and the horizon series of the second-order field supplies
the initial data (Sec.~\ref{sec:seeds}).

Table~\ref{tab:covering-counts} counts the families at order $N$ when each intermediate set of parents admits a single radiative multipole. Each family with $j$ inputs has $2^{j+2}$ scalar masters, including the two components of the test solution and the two pole choices. At fourth order, the $3+1$ and $2+2$ partitions give four and three two-input families, respectively. The $2+1+1$ partitions give six three-input families, and the direct term gives one four-input family. The total is $7\times16+6\times32+64=368$. We count labeled parents before imposing further relations among masters and exclude the lower-order systems used to generate boundary data. In general channels one must also sum over the allowed internal radiative multipoles $\ell\ge2$.
\begin{table}[t]
 \caption{Numbers of integral families and scalar master integrals for labeled parents with one allowed radiative multipole per intermediate parent subset.}
 \label{tab:covering-counts}
 \begin{ruledtabular}
  \begin{tabular}{ccc}
   Order & Families & Scalar masters \\
   \hline
   $2$ & $1$ & $16$ \\
   $3$ & $4$ & $80$ \\
   $4$ & $14$ & $368$
  \end{tabular}
 \end{ruledtabular}
\end{table}
\subsection{Inverse matrices and pole structure}
\label{sec:inverse}

The matrices inverted in Eqs.~\eqref{eq:polynomialrule}--\eqref{eq:horizonpole} all have the form $\mathsf M_\bullet-c_\bullet$ with $\bullet\in\{\infty,0,1\}$ and scalar shifts $c_\bullet$ given below. By Eq.~\eqref{eq:diagonalindices}, $\mathsf M_\bullet$ is a Kronecker sum of the single-field blocks $\mathsf M_{\alpha,\bullet}$. Each block has two eigenvalues $\mu^\pm_{\alpha,\bullet}$,
\begin{equation}
 (\mu^+_{\alpha,\bullet},\mu^-_{\alpha,\bullet})=
 \begin{cases}
 (\ii\omega_\alpha,\,-\ii\omega_\alpha),&\bullet=\infty,\\
 (-3(n_\alpha-1),\,-3n_\alpha-2),&\bullet=0,\\
 (0,\,2\ii\omega_\alpha-1),&\bullet=1,
 \end{cases}
 \label{eq:blockeigenvalues}
\end{equation}
and spectral projectors $\mathsf P^\pm_{\alpha,\bullet}=\pm(\mathsf M_{\alpha,\bullet}-\mu^\mp_{\alpha,\bullet})/(\mu^+_{\alpha,\bullet}-\mu^-_{\alpha,\bullet})$; their diagonalizing matrices are given in Appendix~\ref{app:diagonalization}. For sign strings $\bm s=(s_\alpha)_{\alpha\in\mathcal A_V}$ with $s_\alpha=\pm1$, set
\begin{equation}
 \mathsf P^\bullet_{\bm s}=\bigotimes_{\alpha\in\mathcal A_V}\mathsf P^{s_\alpha}_{\alpha,\bullet},\qquad
 \mu_{\bm s,\bullet}=\sum_{\alpha\in\mathcal A_V}\mu^{s_\alpha}_{\alpha,\bullet}.
 \label{eq:familyprojectors}
\end{equation}
Then $\sum_{\bm s}\mathsf P^\bullet_{\bm s}=\mathbf1$ and $\mathsf M_\bullet=\sum_{\bm s}\mu_{\bm s,\bullet}\mathsf P^\bullet_{\bm s}$, so
\begin{equation}
 (\mathsf M_\bullet-c_\bullet)^{-1}=\sum_{\bm s}\frac{\mathsf P^\bullet_{\bm s}}{\mu_{\bm s,\bullet}-c_\bullet}.
 \label{eq:pivotinverse}
\end{equation}
In Eq.~\eqref{eq:pivotinverse}, substituting the corresponding value of $c_\bullet$ gives the inverses in Eqs.~\eqref{eq:polynomialrule}--\eqref{eq:horizonpole}:
\begin{equation}
 c_\infty=k,\qquad c_0=p-1,\qquad c_1=p-1+2\ii\omega-\delta.
 \label{eq:pivotconstants}
\end{equation}
For $\bullet=0,1$, the inverses are analytic near $\delta=0$ when every nonempty partial sum of the parent frequencies has nonzero real part (Appendix~\ref{app:reduction}). For $\bullet=\infty$ we write $\mathsf P_{\bm s}\equiv\mathsf P^\infty_{\bm s}$ and $\mu_{\bm s,\infty}=\ii\omega_{\bm s}$ with $\omega_{\bm s}=\sum_{\alpha\in\mathcal A_V}s_\alpha\omega_\alpha$. Here the signed sum includes the test solution. The resolvent is
\begin{equation}
 (\mathsf M_\infty-k)^{-1}=\sum_{\bm s}\frac{\mathsf P_{\bm s}}{\ii\omega_{\bm s}-k},\qquad k\ne\ii\omega_{\bm s}.
 \label{eq:resolvent}
\end{equation}
For each sign assignment, let $\omega_\pm$ be the frequency sums of the physical input fields with $s_\alpha=\pm1$:
\begin{equation}
 \omega_\pm=\sum_{\substack{\alpha\in\mathcal A_V\setminus\{\alpha_H\}\\s_\alpha=\pm1}}\omega_\alpha,
 \qquad \omega_++\omega_-=\omega .
 \label{eq:partialsums}
\end{equation}
Including the test solution at frequency $\omega$ gives
\begin{equation}
 \ii\omega_{\bm s}=\begin{cases}
 2\ii\omega_+,&s_{\alpha_H}=+1,\\
 -2\ii\omega_-,&s_{\alpha_H}=-1.
 \end{cases}
 \label{eq:resolventpoles}
\end{equation}
These poles correspond to the radial exponential factors obtained by multiplying the source phases by the two asymptotic components of the test wave.

Only $(\mathsf M_\infty-k)^{-1}$ in Eq.~\eqref{eq:polynomialrule} introduces $k$-poles, placing all poles
of $\bm c_V$ at the eigenvalues $\ii\omega_{\bm s}$. The rescaling factor and $S_{\mathrm{reg}}=O(r^{-1})$ restrict
integrand polynomial weights to $r^p$ with $p\le3n+2$. Each polynomial step lowers the degree by at least one. A source insertion also lowers the degree because the rescaled source coefficients are $O(r^{-1})$. Thus $(\mathsf M_\infty-k)^{-1}$ acts at most $3n+3$ times and no pole of $\bm c_V$ exceeds order $3n+3$.
\section{Differential equations and evaluation of the master integrals}
\label{sec:evaluation}

The finite master families of Sec.~\ref{sec:ibp} obey a differential equation in the auxiliary variable $k$. The horizon expansions of the lower-order perturbations determine its initial data. The limit in Eq.~\eqref{eq:jk} gives the radial integrals $\cJ_\pm$; substitution into Eqs.~\eqref{eq:physicalamplitudes} and~\eqref{eq:physicalhorizonamplitude} then supplies the physical endpoint data for the next order.

\subsection{Differential equations in the auxiliary variable}
\label{sec:masterde}

Differentiating Eq.~\eqref{eq:family} with respect to $k$ lowers the second denominator index:
\begin{equation}
 \partial_k\bm I_V[n_0,n_1]=-\bm I_V[n_0,n_1-1].
 \label{eq:indexkderivative}
\end{equation}
For the two weights in Eq.~\eqref{eq:masterindices}, we obtain
\begin{equation}
 \begin{aligned}
 \partial_k\bm I_V[1,0]&=\bm I_V[1,0]-\bm I_V[0,0],\\
 \partial_k\bm I_V[0,1]&=-\bm I_V[0,0].
 \end{aligned}
 \label{eq:kderivative}
\end{equation}
Both derivatives introduce the same vector $\bm I_V[0,0]$. To eliminate it, we first reduce the source integrals to masters of the contracted families,
\begin{equation}
 \bm I_{\mathrm{src}}[0,0]=\sum_{V'\in\mathcal S(V)}
 \mathsf C_{VV'}(k,\delta)\bm I_{V'}.
 \label{eq:reducedsourceblocks}
\end{equation}
Here $\mathcal S(V)$ contains the distinct families reached by successive source insertions. Each matrix $\mathsf C_{VV'}$ has size $2^{|\mathcal A_V|}\times 2^{|\mathcal A_{V'}|+1}$.
The IBP identity~\eqref{eq:ibpidentity} at $n_0=n_1=0$ then eliminates $\bm I_V[0,0]$:
\begin{equation}
 \begin{aligned}
 &\bm I_V[0,0]=-(\mathsf M_\infty-k)^{-1}\Bigl[\mathsf M_0\bm I_V[1,0]\\
 &\quad +(\mathsf M_1+\delta-2\ii\omega)\bm I_V[0,1]+\bm I_{\mathrm{src}}[0,0]\Bigr].
 \end{aligned}
 \label{eq:moment}
\end{equation}
Here the factor $r^{3n_\alpha}$ in Eq.~\eqref{eq:stripweight} cancels between the inputs and output of each source term.
The rational coefficients in the integrand of $\bm I_{\mathrm{src}}[0,0]$ therefore decay as $O(r^{-1})$, so reducing the source in
Eq.~\eqref{eq:moment} requires only the two pole recursions. The matrices inverted in these recursions are independent of $k$ and each step has coefficients at most linear in $k$. Hence the
$\mathsf C_{VV'}$ are polynomial in $k$. Substituting Eq.~\eqref{eq:moment} into Eq.~\eqref{eq:kderivative} and combining the vectors of master integrals defines the differential equation matrix $\mathsf A$:
\begin{equation}
 \frac{\dd\bm I}{\dd k}=\mathsf A(k,\delta)\bm I.
 \label{eq:masterde}
\end{equation}
For each family $V$, the system reads
\begin{equation}
 \frac{\dd\bm I_V}{\dd k}=\mathsf A_{VV}\bm I_V
 +\sum_{V'\in\mathcal S(V)}\mathsf A_{VV'}\bm I_{V'} .
 \label{eq:thirdorderde}
\end{equation}
For a family containing only parent inputs, $\mathcal S(V)$ is empty and its block is homogeneous. In the ordering of Eq.~\eqref{eq:masterindices}, the diagonal block is
\begin{equation}
 \begin{aligned}
 \mathsf A_{VV}={}&\begin{pmatrix}\mathbf1&0\\0&0\end{pmatrix}
 +\begin{pmatrix}\mathbf1\\\mathbf1\end{pmatrix}(\mathsf M_\infty-k)^{-1}\\
 &\quad\times\begin{pmatrix}\mathsf M_0&\mathsf M_1+\delta-2\ii\omega\end{pmatrix}.
 \end{aligned}
 \label{eq:diagonal-kderivative}
\end{equation}
The off-diagonal blocks for $V'\in\mathcal S(V)$ are
\begin{equation}
 \mathsf A_{VV'}=\begin{pmatrix}\mathbf1\\\mathbf1\end{pmatrix}
 (\mathsf M_\infty-k)^{-1}\mathsf C_{VV'}.
 \label{eq:offdiagonal-kderivative}
\end{equation}
Here $\mathbf1$ is the identity on the $2^{|\mathcal A_V|}$ components of $\bm\Phi_V$. The two block rows receive the same contribution from $-\bm I_V[0,0]$ in Eq.~\eqref{eq:kderivative}.

\emph{Block-triangular hierarchy.} Derivatives of masters in family $V$ involve only masters of $V$ and of families $V'$ with strictly more fields. At third order, we first solve the homogeneous system for $V_{1|2|3}$. Its solution drives the three cascades $V_{12|3}$, $V_{13|2}$, and $V_{23|1}$ independently [Eq.~\eqref{eq:thirdorderde}].
\subsection{Singularities and analytic continuation}
\label{sec:singularities}

The reduction of the source introduces no additional resolvent, so all finite poles of $\mathsf A$ come from Eq.~\eqref{eq:resolvent}. They are simple and lie at the eigenvalues $k_*=\ii\omega_{\bm s}$ of $\mathsf M_\infty$. The regular part is constant in the diagonal blocks and polynomial in $k$ in the off-diagonal blocks.

\emph{Singularities of the diagonal blocks.}
Using the spectral projectors and eigenvalues in Eqs.~\eqref{eq:familyprojectors} and~\eqref{eq:resolvent}, the diagonal connection takes the explicit form
\begin{equation}
 \mathsf A_{VV}\,\dd k=\mathsf A^{\mathrm{reg}}_{VV}\,\dd k
 +\sum_{\bm s}\mathsf A^{\bm s}_{VV}\,\dd\log(k-\ii\omega_{\bm s}),
 \label{eq:diagonal-dlog}
\end{equation}
where
\begin{equation}
 \begin{aligned}
 \mathsf A^{\mathrm{reg}}_{VV}
 &=\begin{pmatrix}\mathbf1&0\\0&0\end{pmatrix},\\
 \mathsf A^{\bm s}_{VV}
 &=-\begin{pmatrix}\mathbf1\\\mathbf1\end{pmatrix}
 \mathsf P_{\bm s}\begin{pmatrix}\mathsf M_0&\mathsf M_1+\delta-2\ii\omega\end{pmatrix}.
 \end{aligned}
 \label{eq:diagonal-dlog-residues}
\end{equation}
Each pole contributes a logarithmic differential $\dd\log(k-\ii\omega_{\bm s})$. In the terminology of Feynman integrals, the factors $k-\ii\omega_{\bm s}$ are the letters of the $d\log$ connection. The constant term lies outside the $d\log$ part and makes $k=\infty$ an irregular singular point with exponential solutions.
For example, the direct cubic interaction in Fig.~\ref{fig:source-trees}(a) has the test frequency $\omega_{\alpha_H}=\omega_1+\omega_2+\omega_3=\omega_{\mathrm d}$. Equation~\eqref{eq:resolventpoles} gives the letters
\begin{equation}
 \begin{aligned}
 \mathcal L_{V_{1|2|3}}=\bigl\{&k,\ k\pm2\ii\omega_1,\ k\pm2\ii\omega_2,\ k\pm2\ii\omega_3,\\
 &k\pm2\ii(\omega_1+\omega_2),\ k\pm2\ii(\omega_1+\omega_3),\\
 &k\pm2\ii(\omega_2+\omega_3),\ k\pm2\ii\omega_{\mathrm d}\bigr\}.
 \end{aligned}
 \label{eq:direct-vertex-alphabet}
\end{equation}
The same pole locations arise from products of asymptotic waves with phase $e^{k_*r_*}$ [Eq.~\eqref{eq:resolventpoles}]. Set $x=r-1$, so that $r_*=x+1+\ln x$. For $X>0$ and $\Re(k-k_*)>0$, a single asymptotic term gives
\begin{equation}
 \int_X^\infty e^{-kx}e^{k_*x}x^\nu\,\dd x
 =\frac{\Gamma(1+\nu,(k-k_*)X)}{(k-k_*)^{1+\nu}} .
 \label{eq:singlebranch}
\end{equation}
At $k=k_*$ this gives a power branch for noninteger $\nu$, a logarithmic branch for negative integer $\nu$, and a pole for nonnegative integer $\nu$. We take the cuts along $k_*-[0,\infty)$~\cite[\S8.19]{NIST:2026dlm}. Under H1 all nonzero $k_*$ lie off the real axis, so we continue $\bm I(k,\delta)$ toward zero along the positive real axis. For nonzero $k_*$ on the real axis, see Appendix~\ref{app:cut}.

\emph{Singular points and indicial exponents.} Each finite pole of $\mathsf A$ is simple and hence a regular singular point of Eq.~\eqref{eq:masterde}. At any such point $k_*$, the residue of $\mathsf A$ has eigenvalues $0$ and $3n+3-k_*-\delta$ (Appendix~\ref{app:reduction}). These are the roots of the indicial equation $\det[\lambda\mathbf1-\operatorname{Res}_{k=k_*}\mathsf A]=0$, i.e. the indicial exponents of the local Frobenius expansion.

The phase $e^{k_*r_*}$ contributes a factor $x^{k_*}$, giving $\nu=k_*+\delta-3n-4$ for the leading master integrand in Eq.~\eqref{eq:singlebranch}. Its exponent $-1-\nu$ agrees with the second indicial root. At $\delta=0$ the roots differ by a noninteger for $k_*\ne0$ under H1. At the origin they are $0$ and $3n+3$. Appendix~\ref{app:monodromy} examines the logarithms allowed by this resonance.

At infinity the constant part of each diagonal block gives two exponential branches, with factors $1$ and $e^k$. The large-$k$ expansion of the radial integral selects the first branch. Appendix~\ref{app:thome} derives the corresponding powers of $k$.

\subsection{Taylor recurrence}
\label{sec:taylor}

Before inversion, the coefficient of $\bm I_V[0,0]$ in Eq.~\eqref{eq:ibpidentity} is linear in $k$. This allows us to advance the Taylor coefficients one order at a time. Using $\bm I_V[0,0]=-\partial_k\bm I_V[0,1]$ from Eq.~\eqref{eq:kderivative} in the IBP identity~\eqref{eq:ibpidentity} at $n_0=n_1=0$ gives, for the two master blocks,
\begin{equation}
 \begin{aligned}
 &(\mathsf M_\infty-k)\partial_k\bm I_V[0,1]=\mathsf M_0\bm I_V[1,0]\\
 &\quad +(\mathsf M_1+\delta-2\ii\omega)\bm I_V[0,1]+\bm I_{\rm src}[0,0],\\
 &\partial_k\bm I_V[1,0]=\bm I_V[1,0]+\partial_k\bm I_V[0,1].
 \end{aligned}
 \label{eq:taylor-block-de}
\end{equation}
The residues $\mathsf M_0,\mathsf M_1$ and constant term $\mathsf M_\infty$ in Eq.~\eqref{eq:familyblocks} are independent of $k$, leaving only the linear shift $-k$ in the homogeneous coefficients. At fixed $\delta$, we expand about an ordinary point $k_0$ in powers of $\Delta k=k-k_0$:
\begin{equation}
 \bm I(k_0+\Delta k)=\sum_{j=0}^\infty \bm C_{k_0}^{[j]}(\Delta k)^j,\qquad
 \bm C_{k_0}^{[0]}=\bm I(k_0).
 \label{eq:taylor-masters}
\end{equation}
We suppress $k_0$ and retain the indices of each master or source integral. Setting $k=k_0+\Delta k$ in Eq.~\eqref{eq:taylor-block-de} and equating coefficients of $(\Delta k)^j$ gives
\begin{equation}
 \begin{aligned}
 &(j+1)(\mathsf M_\infty-k_0)\bm C_V^{[j+1]}[0,1]=\mathsf M_0\bm C_V^{[j]}[1,0]\\
 &\quad +(\mathsf M_1+\delta-2\ii\omega+j)\bm C_V^{[j]}[0,1]+\bm C_{\rm src}^{[j]}[0,0],\\
 &\bm C_V^{[j+1]}[1,0]=\frac{\bm C_V^{[j]}[1,0]}{j+1}+\bm C_V^{[j+1]}[0,1].
 \end{aligned}
 \label{eq:taylor-step}
\end{equation}
Moving $-\Delta k\,\partial_k\bm I_V[0,1]$ to the right yields $+j$. After dividing the first equation by $j+1$, we solve for $\bm C_V^{[j+1]}[0,1]$ with the same matrix $\mathsf M_\infty-k_0$ at each step and substitute the result into the second equation.

\emph{One-step recurrence for the source.} The pole recursions make the reduction matrices in Eq.~\eqref{eq:reducedsourceblocks} polynomial in $k$, so the source is a finite sum of weighted masters:
\begin{equation}
 \begin{gathered}
 \mathsf C_{VV'}(k,\delta)=\sum_{p\ge0} k^p\mathsf C_{VV',p}(\delta),\\
 \bm I_{\mathrm{src}}[0,0]=\sum_{V'\in\mathcal S(V)}\sum_{p\ge0}
 \mathsf C_{VV',p}(\delta)\,(k^p\bm I_{V'}).
 \end{gathered}
 \label{eq:taylor-source}
\end{equation}
A superscript $[j]$ outside parentheses denotes the coefficient of $(\Delta k)^j$ in the entire product. For $p\ge1$, multiplying the Taylor series for $k^{p-1}\bm I_{V'}$ by $k_0+\Delta k$ and using Eq.~\eqref{eq:taylor-source} gives
\begin{equation}
 \begin{aligned}
 &(k^p\bm I_{V'})^{[j]}=k_0(k^{p-1}\bm I_{V'})^{[j]}+(k^{p-1}\bm I_{V'})^{[j-1]},\\
 &\bm C_{\mathrm{src}}^{[j]}[0,0]=\sum_{V'\in\mathcal S(V)}\sum_{p\ge0}\mathsf C_{VV',p}(k^p\bm I_{V'})^{[j]}.
 \end{aligned}
 \label{eq:taylor-power-step}
\end{equation}
At each $j$, we start with $(\bm I_{V'})^{[j]}=\bm C_{V'}^{[j]}$ and increase $p$ successively, omitting the $j-1$ term at $j=0$. The resulting source coefficient advances the masters to order $j+1$ in Eq.~\eqref{eq:taylor-step}. Only two consecutive Taylor orders are needed.
For a fixed system, the number of arithmetic operations per segment grows linearly with the truncation order. Evaluating Eq.~\eqref{eq:taylor-masters} at the endpoint initializes the next segment.

\subsection{Initial data from the horizon expansion}
\label{sec:seeds}

As $k\to+\infty$, the factor $e^{-k(r-1)}$ localizes the integral to the region $r-1=O(k^{-1})$ near the horizon. For the two blocks of Eq.~\eqref{eq:masterindices}, let $a_r=0$ select the weight $1/r$ and $a_r=1$ the weight $1/(r-1)$. For each component $\boldsymbol a$, set $x=r-1$. We extract the explicit power $x^z$ from the integrand in Eq.~\eqref{eq:family} and expand the remaining analytic factor $F(x)$ at the horizon:
\begin{equation}
 \begin{gathered}
 \bigl(\bm I_V(k,\delta)\bigr)_{a_r,\boldsymbol a}=\int_0^\infty e^{-kx}x^z F(x)\,\dd x,\\
 F(x)=\sum_{p=0}^\infty F_p x^p \quad (x\to0).
 \end{gathered}
 \label{eq:horizonmasterseries}
\end{equation}
The regulator, horizon phase, and denominator in Eq.~\eqref{eq:masterindices} together give $x^{\delta-2\ii\omega-a_r}$. For $\cJ_-$, Eq.~\eqref{eq:stripweight} gives an additional factor $x^{2\ii\omega-a_{\alpha_H}}$ in component $a_{\alpha_H}$ of the doublet for the outgoing test solution $\psi_H^{(\mathrm{out})}$. Thus
\begin{equation}
 z=\begin{cases}
 \delta-2\ii\omega-a_r, & \cJ_+,\\
 \delta-a_r-a_{\alpha_H}, & \cJ_- .
 \end{cases}
 \label{eq:masterhorizonpower}
\end{equation}
We obtain $F_p$ by substituting the horizon series from the recurrence~\eqref{eq:horizonrecurrence} into Eq.~\eqref{eq:stripweight} and multiplying the series of the analytic factors. By Watson's lemma~\cite[\S2.3(ii)]{NIST:2026dlm}, termwise integration gives
\begin{equation}
 \begin{aligned}
 \bigl(\bm I_V(k,\delta)\bigr)_{a_r,\boldsymbol a}
 &\sim\sum_{p=0}^\infty F_p\int_0^\infty e^{-kx}x^{z+p}\,\dd x\\
 &=\sum_{p=0}^\infty F_p\frac{\Gamma(z+p+1)}{k^{z+p+1}} .
 \end{aligned}
 \label{eq:watson}
\end{equation}
Truncating this asymptotic series at sufficiently large positive $k=k_{\rm in}$ gives the initial values for Eq.~\eqref{eq:masterde}.

\begin{figure}[!htb]
 \centering
 \includegraphics[width=.96\columnwidth]{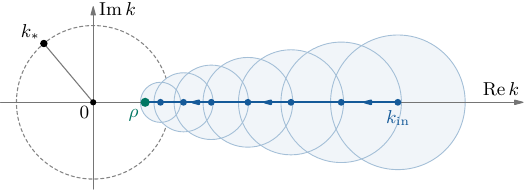}
 \caption{Successive Taylor expansions carry the master integrals from $k_{\rm in}$ to $\rho$ along the positive real axis. Each blue disk contains the next expansion point. The dashed circle has radius $|k_*|$, the distance from the origin to the nearest nonzero pole. We choose $0<\rho<|k_*|$.}
 \label{fig:kplane}
\end{figure}

\emph{Finite part.} For $\cJ_+$, we can set $\delta=0$ directly in Eq.~\eqref{eq:watson} because $\Re\omega\ne0$ keeps the gamma functions away from their poles. For $\cJ_-$, only terms with $z+p=\delta-1,\delta-2$ produce poles:
\begin{equation}
 \begin{aligned}
 \frac{\Gamma(\delta)}{k^\delta}&=\frac1\delta-\ln k-\gamma_{\mathrm E}+O(\delta),\\
 \frac{\Gamma(\delta-1)}{k^{\delta-1}}&=-\frac k\delta+k(\ln k+\gamma_{\mathrm E}-1)+O(\delta),
 \end{aligned}
 \label{eq:affineresidue}
\end{equation}
where $\gamma_{\mathrm E}$ is Euler's constant. At fixed $k$, we write the Laurent expansion for either set of masters as
\begin{equation}
 \bm I(k,\delta)=\delta^{-1}\bm I^{(-1)}(k)+\bm I^{(0)}(k)+O(\delta).
 \label{eq:masterdeltaseries}
\end{equation}
For $\cJ_+$, $\bm I^{(-1)}(k)=0$. For $\cJ_-$, the residues $1$ and $-k$ in Eq.~\eqref{eq:affineresidue} make $\bm I^{(-1)}(k)$ affine in $k$. Substituting Eq.~\eqref{eq:masterdeltaseries} into Eq.~\eqref{eq:masterde} and taking the $\delta^0$ term gives
\begin{equation}
 \frac{\dd\bm I^{(0)}}{\dd k}=\mathsf A(k,0)\bm I^{(0)}
 +\partial_\delta\mathsf A(k,0)\,\bm I^{(-1)} .
 \label{eq:finitepartde}
\end{equation}
For $\cJ_+$ the second term vanishes, so we set $\delta=0$ in Eqs.~\eqref{eq:masterde} and~\eqref{eq:reduction}. For $\cJ_-$, taking the finite part of Eq.~\eqref{eq:reduction} gives
\begin{equation}
 \begin{aligned}
 \cJ_-(k)=\sum_V\Bigl[&
 \bm c_V(k,0)^{\mathsf T}\bm I_V^{(0)}(k)\\
 &+\bigl[\partial_\delta\bm c_V(k,0)\bigr]^{\mathsf T}
 \bm I_V^{(-1)}(k)\Bigr].
 \end{aligned}
 \label{eq:oppositeoverlap}
\end{equation}
We use the recurrence of Sec.~\ref{sec:taylor} to continue the masters along the positive real axis to $k=\rho$ (Fig.~\ref{fig:kplane}).

\subsection{Monodromy and extraction at the origin}
\label{sec:monodromy}

The limit in Eq.~\eqref{eq:jk} is finite, but individual terms in the reduction can be large near $k=0$. We instead extract $\cJ(0)$ from $\cJ=\cJ_\pm$ on a circle of finite radius.

The logarithm at the origin comes from the nonoscillatory part of the large-radius integrand. The source branches whose phases cancel the test wave fall off as $r^{-2}$ or faster after removal of the phase [Eq.~\eqref{eq:radiativefalloff}]. With $x=r-1$ and fixed $X>0$, the first possible tail term gives
\begin{equation}
 \int_X^\infty \frac{e^{-kx}}{x^2}\,\dd x
 =\frac1X+k\ln k+O(k),\qquad k\to0^+ .
 \label{eq:firstlog}
\end{equation}
Higher inverse powers give higher powers of $k$ multiplying $\ln k$. In particular, there is no term proportional to $\ln k$ alone. Appendix~\ref{app:monodromy} combines this expansion with the regular-singular system to obtain
\begin{equation}
 \cJ(k)=\cJ_0(k)+\cJ_{\log}(k)\ln k,\qquad \cJ_{\log}(0)=0 ,
 \label{eq:localform}
\end{equation}
where $\cJ_0$ and $\cJ_{\log}$ are analytic for $|k|$ less than the distance to the nearest nonzero pole, and $\cJ(0)=\cJ_0(0)$. By Cauchy's integral formula, integrating either coefficient against $\dd k/(2\pi\ii k)$ on any closed contour winding once counterclockwise around zero in this disk gives its value at zero. On a circle $k=\rho e^{\ii\vartheta}$ this is a uniform angular average, independent of $\rho$. We keep $\rho>0$ fixed and continue from $k=\rho$ with $\ln k=\ln\rho+\ii\vartheta$. Equation~\eqref{eq:localform} gives the first-turn average
\begin{equation}
 \begin{aligned}
 &\langle\cJ\rangle_{\mathrm I}\equiv\frac{1}{2\pi}\int_0^{2\pi}\cJ(\rho e^{\ii\vartheta})\,\dd\vartheta\\
 &=\underbrace{\frac{1}{2\pi}\int_0^{2\pi}\cJ_0(k)\,\dd\vartheta}_{\cJ_0(0)=\cJ(0)}
 +\ln\rho\,\underbrace{\frac{1}{2\pi}\int_0^{2\pi}\cJ_{\log}(k)\,\dd\vartheta}_{\cJ_{\log}(0)=0}\\
 &\quad+\frac{\ii}{2\pi}\int_0^{2\pi}\vartheta\,\cJ_{\log}(k)\,\dd\vartheta .
 \end{aligned}
 \label{eq:monodromy}
\end{equation}
The last term need not vanish. For example, $k\ln k$ averages to $\rho$ on the first turn.

\begin{figure}[!htb]
 \centering
 \includegraphics[width=.96\columnwidth]{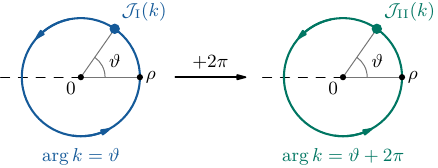}
 \caption{Two counterclockwise turns about $k=0$. At the colored points, $k=\rho e^{\ii\vartheta}$ is the same on both turns while $\ln k$ increases by $2\pi\ii$. The difference in $\cJ$ determines $\cJ_{\log}(k)$ [Eq.~\eqref{eq:monodromyturns}].}
 \label{fig:turns}
\end{figure}

Starting at $k=\rho$, we continue $\cJ$ counterclockwise around the origin twice (Fig.~\ref{fig:turns}). Let $\cJ_{\mathrm I}(k)$ and $\cJ_{\mathrm{II}}(k)$ denote its values at the same point $k$ on the first and second turns, respectively. Each turn adds $2\pi\ii$ to $\ln k$ in Eq.~\eqref{eq:localform} while leaving $\cJ_0(k)$ and $\cJ_{\log}(k)$ unchanged. Thus
\begin{equation}
 \cJ_{\mathrm{II}}(k)-\cJ_{\mathrm I}(k)=2\pi\ii\,\cJ_{\log}(k).
 \label{eq:monodromyturns}
\end{equation}
On the first turn around the circle $k=\rho e^{\ii\vartheta}$, we have $\ln k=\ln\rho+\ii\vartheta$. We use Eq.~\eqref{eq:monodromyturns} to subtract $\cJ_{\log}(k)\ln k$ from $\cJ_{\mathrm I}(k)$. The angular average of the remaining analytic function $\cJ_0(k)$ gives
\begin{equation}
 \cJ(0)=\frac{1}{2\pi}\int_0^{2\pi}
 \Bigl[\cJ_{\mathrm I}(k)-\frac{\cJ_{\mathrm{II}}(k)-\cJ_{\mathrm I}(k)}{2\pi\ii}\ln k\Bigr]\,\dd\vartheta.
 \label{eq:monodromyextraction}
\end{equation}
This avoids fitting the logarithmic coefficients order by order.

\subsection{Numerical evaluation}
\label{sec:precision}

For a given channel, the master basis and the coefficient matrix $\mathsf A(k,\delta)$ in Eq.~\eqref{eq:masterde} are independent of the target precision. We can therefore reuse the symbolic reduction while adjusting the working precision, the truncation orders of the horizon and Taylor series, and the number of points on the extraction contour.

\begin{table}[!tb]
 \caption{Cost and convergence of the $(8,8)$ response to four even-parity $220$ QNMs with up to 16 threads. We report the wall-clock time, sampled peak resident set size (RSS), and relative difference $|\cR[p]-\cR[45]|/|\cR[45]|$, where $\cR[p]$ is the coupling coefficient computed at a target precision of $p$ significant digits.}
 \label{tab:precision}
 \begin{ruledtabular}
  \begin{tabular}{cccc}
   $p$ & Time (s) & Peak RSS (GiB) & Rel. diff.\\
   \hline
   10 & 129.76 & 5.39 & $2.74\times10^{-15}$\\
   20 & 134.29 & 5.41 & $2.29\times10^{-25}$\\
   30 & 135.32 & 5.39 & $3.22\times10^{-35}$\\
   40 & 141.05 & 5.39 & $4.00\times10^{-45}$\\
   45 & 141.45 & 5.37 & Reference\\
  \end{tabular}
 \end{ruledtabular}
\end{table}

\begin{table}[!tb]
 \caption{Wall-clock time at a target of 45 significant digits for the fourth-order $(8,8)$ response. The thread count is the maximum number of threads available.}
 \label{tab:threads}
 \begin{ruledtabular}
  \begin{tabular}{lcccc}
   Max. threads & 4 & 8 & 12 & 16\\
   \hline
   Time (s) & 222.97 & 169.51 & 149.27 & 141.45\\
  \end{tabular}
 \end{ruledtabular}
\end{table}

As an example, four even-parity $220$ QNMs generate an $(8,8)$ strain multipole at the combined frequency $4\omega_{220}$. We evaluated the channels sequentially on a 3.6~GHz x86-64 workstation equipped with an AMD Ryzen Threadripper PRO 5975WX processor. Each timing includes the lower-order solutions but excludes the one-time generation of the symbolic reduction tables.

Table~\ref{tab:precision} shows that raising the target precision from 10 to 45 significant digits increased the wall-clock time by only $9\%$, while peak memory remained near $5.4$~GiB. At a target precision of 45 digits, the wall-clock time decreased from $222.97$ to $141.45$~s as the thread limit increased from 4 to 16 (Table~\ref{tab:threads}).

\section{Discussion and outlook}
\label{sec:summary}

At each perturbative order, the nested radial integrals for gravitational-wave scattering and QNM coupling in Schwarzschild spacetime reduce to a finite set of master integrals. In the cubic cascade [Fig.~\ref{fig:source-trees}(b)], we compute the contribution of the intermediate wave from its source and its amplitudes at the horizon and at infinity without reconstructing the field throughout the exterior.

We have derived the arbitrary-order reduction underlying the calculations in the companion Letter~\cite{Chen:2026wlo}. The radial matrices are Kronecker sums of $2\times2$ matrices, and their spectral projectors factorize over the fields [Eqs.~\eqref{eq:diagonalindices} and~\eqref{eq:familyprojectors}]. We can thus construct the inverses in the reduction formulas [Eqs.~\eqref{eq:polynomialrule}--\eqref{eq:horizonpole}] from the individual radial systems at any order. Combining the coefficients of each master integral symbolically resolves large cancellations among source terms before numerical evaluation.

The auxiliary exponential factor $e^{-k(r-1)}$ yields a closed system of differential equations in the single variable $k$ [Eq.~\eqref{eq:masterde}]. The near-horizon expansion fixes the initial data at large positive $k$ [Eq.~\eqref{eq:watson}]. The same inverse matrix that reduces polynomial radial weights generates all finite poles of the differential system. Each diagonal block is a sum of a constant matrix and terms with simple poles [Eq.~\eqref{eq:diagonal-dlog}]. The parent frequencies and their partial sums determine the pole locations [Eqs.~\eqref{eq:partialsums} and~\eqref{eq:resolventpoles}]. We can therefore choose the continuation path in advance.

In Eq.~\eqref{eq:taylor-block-de}, the matrix multiplying the derivative is linear in $k$. The Taylor coefficients of the master integrals therefore satisfy a first-order recurrence [Eqs.~\eqref{eq:taylor-masters}--\eqref{eq:taylor-power-step}]. For a given family the same inverse $(\mathsf M_\infty-k_0)^{-1}$ applies at every Taylor order about $k_0$. For a fixed system of differential equations, the operation count per segment grows linearly with the truncation order.

At complex frequencies we evaluate the radial integrals by analytic continuation in $k$. The difference between successive turns around $k=0$ determines the coefficient of $\ln k$. Averaging the analytic remainder on a circle of finite radius gives $\cJ_\pm(0)$ [Eq.~\eqref{eq:monodromyextraction}].

For the $(8,8)$ response to four even-parity $220$ QNMs, raising the target precision from 10 to 45 digits increased the evaluation time by $9\%$, while peak memory remained near $5.4$~GiB (Table~\ref{tab:precision}). With a four-thread limit, the calculation at the 45-digit target took less than four minutes on a single workstation (Table~\ref{tab:threads}).

The nonlinear transformation to Bondi gauge relates the master amplitudes to the observable strain. In scattering, requiring the incoming news to vanish beyond first order fixes a homogeneous solution whose reflected part contributes to the outgoing strain [Eq.~\eqref{eq:physicalamplitudes}]. The strain is independent of the local subtraction used to regularize the source [Eqs.~\eqref{eq:physicalfield}--\eqref{eq:subtractionparticular}].

We can reuse the symbolic reduction over a continuous range of incident frequencies to study the frequency and polarization dependence of nonlinear gravitational-wave scattering. At cubic order, varying $\omega_1+\omega_2$ at fixed daughter frequency $\omega_1+\omega_2+\omega_3$ could reveal how resonant excitation of an intermediate multipole affects the outgoing strain.

In Schwarzschild ringdown, the coupling coefficients fix the complex amplitudes of the nonlinear modes in terms of the complex amplitudes of the even- and odd-parity parents. Imposing these relations reduces the number of free parameters in ringdown fits. Fitting the daughter modes independently allows us to test the predicted amplitude ratios and phase shifts in numerical-relativity waveforms and gravitational-wave data.

For Kerr perturbations, the source in the Teukolsky equation again depends on lower-order fields~\cite{Teukolsky:1973ha,Spiers:2023cip}. Rotation introduces frequency-dependent spheroidal harmonics, so the angular projections depend on the same frequencies that enter the radial reduction. We will present the Kerr construction in forthcoming work~\cite{Chen:KerrResponse}.

Second-order gravitational self-force calculations also involve quadratic products of first-order fields~\cite{Upton:effective}. For a particle on a bound orbit, a radial reduction would have to account for the local singular field and the matching conditions at the orbit. Reusing the symbolic reduction as the orbital frequencies evolve could reduce the cost of computing an inspiral.

\begin{acknowledgments}
Y.-C.~X. thanks Bangalore Sathyaprakash for helpful discussions.

J.~C. acknowledges support from the National Natural Science Foundation of China (NSFC) under Grant No.~12505094 and from the Science Foundation of China University of Petroleum, Beijing under Grant No.~2462025YJRC019. Y.-C.~X. acknowledges support from the U.S. National Science Foundation (NSF) under Grant No.~PHY-2608011.

Y.-C.~X. used ACES at Texas A\&M University, supported by NSF Award No.~2112356, through ACCESS allocation PHY260122. The ACCESS program is supported by NSF Grant Nos.~2138259, 2138286, 2138307, 2137603, and 2138296~\cite{Boerner:2023acc}. Y.-C.~X. also used the Roar supercomputer (RRID:SCR\_026424), provided by the Institute for Computational and Data Sciences at The Pennsylvania State University.

The authors developed the scientific ideas and methodology. \mbox{GPT-5.5}, \mbox{GPT-5.6}~(Sol), and \mbox{GPT-6}~(Astra) assisted with part of the code implementation and refactoring. \mbox{GPT-6.3}~(Astra) assisted in drafting and revising the manuscript. The authors are responsible for the scientific content, calculations, and conclusions.
\end{acknowledgments}

\emph{Data and code availability.---}
The repository at \url{https://github.com/YucunXie/Nonlinear_Response_RWZ} contains the numerical evaluator and a bank of precomputed symbolic expressions through third order.
\appendix
\section{Tensor and spin-weighted spherical harmonics}
\label{app:harmonics}

In the dyad of Eq.~\eqref{eq:dyadstrainfactor}, a component with $s$ more indices along $m$ than along $\bar m$ has spin weight $s$. The directional derivatives along
$m^A$ and $\bar m^A$ correspond to the spin-raising operator $\eth$ and spin-lowering operator $\bar\eth$, respectively:
\begin{equation}
 \begin{gathered}
 \eth=-(\partial_\theta+\ii\csc\theta\,\partial_\varphi-s\cot\theta),\\
 \bar\eth=-(\partial_\theta-\ii\csc\theta\,\partial_\varphi+s\cot\theta).
 \end{gathered}
 \label{eq:ethdefinitions}
\end{equation}
On such a component the covariant derivatives along $m^A$ and $\bar m^A$ are $-\eth/\sqrt2$ and $-\bar\eth/\sqrt2$. With the Condon--Shortley phase~\cite{Goldberg:1966uu,Varshalovich:1988ifq},
\begin{equation}
 \begin{aligned}
 \eth\,{}_sY_{\ell m}&=\sqrt{(\ell-s)(\ell+s+1)}\,{}_{s+1}Y_{\ell m},\\
 \bar\eth\,{}_sY_{\ell m}&=-\sqrt{(\ell+s)(\ell-s+1)}\,{}_{s-1}Y_{\ell m}.
 \end{aligned}
 \label{eq:eth}
\end{equation}
Applying $\bar\eth$ twice to $Y_{\ell m}$ and including the factor $1/2$ from the two dyad derivatives gives the spin-$-2$ projection in Eq.~\eqref{eq:dyadstrainfactor}. The tensor harmonics of Eq.~\eqref{eq:oddangularharmonic} satisfy $D^BY_{AB}=-\lambda Y_A$ and $D^BX_{AB}=-\lambda X_A$~\cite{Martel:2005ir}.

For products of harmonics we use the spin-weighted Gaunt integral~\cite{Spiers:2023mor},
\begin{align}
 &\oint{}_{s}Y_{\ell m}^*\,{}_{s_1}Y_{\ell_1m_1}\,{}_{s_2}Y_{\ell_2m_2}\,\dd\Omega\nonumber\\
 &\quad=(-1)^{m+s}\sqrt{\frac{(2\ell+1)(2\ell_1+1)(2\ell_2+1)}{4\pi}}\nonumber\\
 &\qquad\times\begin{pmatrix}\ell&\ell_1&\ell_2\\s&-s_1&-s_2\end{pmatrix}
 \begin{pmatrix}\ell&\ell_1&\ell_2\\-m&m_1&m_2\end{pmatrix},
 \label{eq:gaunt}
\end{align}
which vanishes unless $m=m_1+m_2$, $s=s_1+s_2$, and the triangle and spin inequalities hold. Only the second Wigner $3j$
symbol depends on the azimuthal numbers. For more than two factors, repeated application of Eq.~\eqref{eq:gaunt} gives $s=\sum_i s_i$ and $m=\sum_i m_i$, with $s_i$ evaluated after angular differentiation and dyad projection. Summing over intermediate angular momenta gives the same result in any coupling order.

\section{Metric reconstruction}
\label{app:metric}
\subsection{Radiative multipoles}
\label{app:radiative}

We use the harmonic components of $\cT$ defined in Eq.~\eqref{eq:blockmetric}. The differential operators acting on these components are given explicitly in Eqs.~\eqref{eq:oddsource} and~\eqref{eq:evensource}.
For odd parity the reconstruction is given in Eq.~\eqref{eq:oddmetric}. For even parity we eliminate $D_*K$ using Eq.~\eqref{eq:metricKconstraint}.
Adding $2/r$ times the even-parity $rA$ equation to the $rr$ equation eliminates $p_{tt}'$ and gives the source $T_{rr}+2T_r/r$. After we substitute $D_*K$ from Eq.~\eqref{eq:metricKconstraint}, the coefficient of $K$ becomes $\Omega_\ell^2+\omega^2$, and hence
\begin{equation}
 \begin{gathered}
 K=\frac1{\Omega_\ell^2+\omega^2}\biggl\{\Omega_\ell\Big(\Omega_\ell+\frac{\lambda+1}r\Big)D_*\Psi_E[h]\\
 +\Omega_\ell\biggl[\frac{\lambda+1}r\Big(\Omega_\ell+\frac fr\Big)-\omega^2\biggr]\Psi_E[h]\\
 -\frac{2r^2}3\Big(\Omega_\ell+\frac{\lambda+1}r\Big)T_{tt}+\frac{2\ii\omega r^2f}3T_{tr}\\
 +\frac{2(\lambda+1)rf^2}3T_{rr}+\frac{4(\lambda+1)f^2}3T_r\\
 -\frac{2f}r\Big(\Omega_\ell+\frac{\lambda+1}r\Big)T_2\biggr\},
 \label{eq:evenmetric}\\
 p_{rr}=\frac1{f^2}\Big(\frac{\lambda(\lambda+1)}r\Psi_E[h]-\lambda K+rf\,\partial_rK\Big),\\
 p_{tt}=f^2p_{rr}+2fT_2,\\
 p_{tr}=\frac{\ii\omega}f\biggl[\lambda\Psi_E[h]-\Big(r-\frac3{2(\lambda+1)}\Big)K\biggr]+\frac{r^2}{\lambda+1}T_{tr} .
 \end{gathered}
\end{equation}
Equation~\eqref{eq:metricKconstraint} supplies $D_*K$ without differentiating the source. The algebraic inversion in Eq.~\eqref{eq:evenmetric} requires $\ell\ge2$ and $\Omega_\ell^2+\omega^2\ne0$. At the algebraically special frequencies we retain Eq.~\eqref{eq:metricKconstraint} and the above combination of the $rr$ and even-parity $rA$ equations in their uninverted form.
\subsection{Monopole and dipole perturbations}
\label{sec:constrained}

The low multipoles carry no independent radiative degree of freedom but still enter higher-order sources as intermediate fields.
For $\omega\neq0$ and a conserved source block in $(t,r)$ coordinates with the normalization of Eq.~\eqref{eq:blockmetric},
the fields of multipoles $0$ and $1$ are local in the source. At nonzero frequency the gauge conditions below fix each solution uniquely, and every vacuum solution is pure gauge.

\emph{Even monopole ($\ell=0$)}, in the gauge $K=0$, $p_{tt}=f^2p_{rr}$:
\begin{equation}
 \begin{aligned}
 p_{tt}&=-\frac{rf}{\ii\omega}T_{tr},\qquad p_{tr}=-\frac r{2\ii\omega}\Big(fT_{rr}+\frac{T_{tt}}f\Big),\\
 p_{rr}&=-\frac r{\ii\omega f}T_{tr},\qquad K=0 .
 \end{aligned}
 \label{eq:monopole}
\end{equation}

\emph{Odd dipole ($\ell=1$)}, in the gauge $\partial_r(rh_t)+\ii\omega rh_r=0$:
\begin{equation}
 h_t=-\frac{2rf}{3\ii\omega}\,T_r,\qquad h_r=-\frac{2r}{3\ii\omega f}\,T_t .
 \label{eq:odddipole}
\end{equation}

\emph{Even dipole ($\ell=1$)}, with $\lambda=0$, in the gauge $j_a=0$ and $K+\frac{2rf}{3}(fp_{rr}-r\partial_rK)=0$ (where the
Zerilli--Moncrief combination vanishes):
\begin{equation}
 \begin{aligned}
 K&=-\frac{2r^3}3T_{tt},\qquad p_{rr}=\frac rf\partial_rK-\frac3{2rf^2}K,\\
 p_{tr}&=r^2T_{tr}-\frac{\ii\omega r}fK,\\
 p_{tt}&=\frac{2rf}3\big(r^2fT_{rr}+2rfT_r+\ii\omega r^3T_{tr}\big)-\frac K{2r} .
 \end{aligned}
 \label{eq:evendipole}
\end{equation}

\section{Horizon and infinity recurrences}
\label{app:series}

For a fixed reduced angular channel, let $(\Psi_{\mathrm{reg}},S_{\mathrm{reg}})$ denote the regularized master function and source in the RW equation at frequency $\omega$ and multipole $\ell$.

\subsection{Horizon}

Factoring out the ingoing phase, we expand the regularized master function and source around $r=1$ as
\begin{equation}
 \begin{gathered}
 \Psi_{\mathrm{reg}}=e^{-\ii\omega r_*}\sum_{p\ge0}a_{\mathrm{reg},p}\,(r-1)^p,\\
 r^4e^{\ii\omega r_*}S_{\mathrm{reg}}=\sum_{p\ge0}s_{\mathrm{reg},p}^{H}\,(r-1)^p .
 \end{gathered}
 \label{eq:horizonprofile}
\end{equation}
Multiplying the RW equation by $r^4$ and setting $a_{\mathrm{reg},p}=0$ for $p<0$ gives the four-term recurrence
\begin{align}
 &p(p-2\ii\omega)\,a_{\mathrm{reg},p}=s_{\mathrm{reg},p}^{H}\nonumber\\
 &\quad+\bigl[\ell(\ell+1)-3-(p-1)(2p-3-6\ii\omega)\bigr]a_{\mathrm{reg},p-1}\nonumber\\
 &\quad+\bigl[\ell(\ell+1)-(p-2)(p-3-6\ii\omega)\bigr]a_{\mathrm{reg},p-2}\nonumber\\
 &\quad+2\ii\omega(p-3)\,a_{\mathrm{reg},p-3} .
 \label{eq:horizonrecurrence}
\end{align}
At $p=0$, Eq.~\eqref{eq:horizonrecurrence} requires $s_{\mathrm{reg},0}^{H}=0$. To see the cancellation, let $v=t+r_*$ and remove the ingoing phase. For a source regular in $(v,r)$, the potentially singular terms in $-\ii\omega T_r-\partial_r T_t$ cancel since $T_r=T_r^{(v,r)}+T_v/f$ and $\partial_r|_t=\partial_r|_v+f^{-1}\partial_v$. Thus Eq.~\eqref{eq:oddsource} is $O(f)$. In Eq.~\eqref{eq:evensource} the same cancellation occurs in $\partial_r T_{tt}+\ii\omega T_{tr}$. Moreover, $f^2 T_{rr}=T_{vv}+O(f)$ and $T_{tt}=T_{vv}$. The coefficients of $f^2T_{rr}$ and $T_{tt}$ in Eq.~\eqref{eq:evensource} are opposite at $r=1$. The phase-stripped even source is therefore also $O(f)$. The subtraction preserves this behavior since
\begin{equation}
 e^{\ii\omega r_*}\cL_\ell Q
 =(D_*^2-2\ii\omega D_*-V_\ell)(e^{\ii\omega r_*}Q)
\end{equation}
and $D_*=f\partial_r$ acts on $e^{\ii\omega r_*}Q$, which is regular at $r=1$. For $\Re\omega\ne0$, $p(p-2\ii\omega)\ne0$ for all $p\ge1$, so the recurrence leaves only the leading coefficient undetermined.
For a driven field, this coefficient is the horizon amplitude:
\begin{equation}
 a_{\mathrm{reg},0}=\lim_{r\to1}e^{\ii\omega r_*}\Psi_{\mathrm{reg}}(r)=A_{\mathrm{reg}}^H .
 \label{eq:horizonseed}
\end{equation}
Multiplying the series of the factors in each term and summing over terms gives the horizon series of the higher-order source. Negative powers cancel in the sum.
For the homogeneous solution $\psi_H$, the series converges for $|r-1|<1$ and is analytic in $\omega$
away from $2\ii\omega\in\mathbb Z_{>0}$. Replacing $\omega$ by $-\omega$ gives the independent outgoing horizon branch.

\subsection{Infinity}

For linear parents the source vanishes, and the phase-stripped fields have asymptotic expansions in powers of $1/r$ without logarithms. Suppose this holds through the preceding perturbative order. Products, radial derivatives, and rational prefactors then give a log-free source at the next order. For a mixed-sign phase the coefficient $\omega^2-\omega_{\bm s}^2$ in Eq.~\eqref{eq:completionpivots} is nonzero by H1, so each successive power can be matched without logarithms.

We now show that the $r^{-1}$ coefficient vanishes separately for each equal-sign product. This is a local argument at one null infinity, before the physical boundary conditions are imposed. In the log-free Bondi expansion at $\mathcal I^+$ or $\mathcal I^-$, we may prescribe the shear independently for each reduced angular component of each labeled radiative channel. By Eq.~\eqref{eq:matchingtheorem}, the map from the shear to $A_{\mathrm{reg}}^\pm$ is triangular in perturbative order, since $Q_0^\pm$ and $\Delta A^\pm$ depend only on lower orders. Its diagonal entries $\zeta_{\ell P}(\omega)$ and $\eta_P\zeta_{\ell P}(-\omega)$ are nonzero by H1. The regularized amplitudes at the chosen null infinity can therefore be varied independently.

For $s=\pm1$, Eq.~\eqref{eq:subtractedbondimaster} and its incoming counterpart give a Laurent expansion for $e^{-s\ii\omega r_*}\Psi_{\mathrm{reg}}^s$. The terms $Q$ and $\Psi_P[h_{\mathrm{ind}}^{(n)}]$ subtracted from the Bondi master function involve only lower-order fields and are log-free by induction. After the subtraction~\eqref{eq:bounds}, the source is $O(r^{-1})$ with the phase removed. A leading term $a r^j$ with $j>0$ in the field would give $2s\ii\omega j a r^{j-1}$ in the source. Thus the field is bounded, and applying $D_*^2+2s\ii\omega D_*-V_\ell$ to its Laurent series gives a source of order $r^{-2}$.

On the branch of sign $s$, after removal of the phase, the component of sign $s$ in Eq.~\eqref{eq:upm} tends to $A_{\mathrm{reg}}^s$, while the component of sign $-s$ tends to zero. The $r^{-1}$ source coefficient is therefore a polynomial in the $A_{\mathrm{reg}}^s$ of the lower-order fields, with one monomial for each product of sign $s$. This polynomial vanishes for arbitrary lower-order amplitudes. After the internal angular sums, the coefficient of each equal-sign product therefore vanishes separately.

For the outgoing branch, write
\begin{equation}
 \begin{gathered}
 e^{-\ii\omega r_*}\Psi_{\mathrm{reg}}^{+}\sim\sum_{p\ge0}b_{\mathrm{reg},p}^{+}\,r^{-p},\\
 e^{-\ii\omega r_*}S_{\mathrm{reg}}^{+}\sim\sum_{p\ge1}s_{\mathrm{reg},p}^{+}\,r^{-p} .
 \end{gathered}
 \label{eq:infinityprofile}
\end{equation}
Substituting into the RW equation and setting $b_{\mathrm{reg},p}^{+}=0$ for $p<0$ yields
\begin{align}
 &2\ii\omega p\,b_{\mathrm{reg},p}^{+}=-s_{\mathrm{reg},p+1}^{+}\nonumber\\
 &\quad+\bigl[(p-1)(p+2\ii\omega)-\ell(\ell+1)\bigr]b_{\mathrm{reg},p-1}^{+}\nonumber\\
 &\quad-\bigl[(p-2)(2p-1)-\ell(\ell+1)-3\bigr]b_{\mathrm{reg},p-2}^{+}\nonumber\\
 &\quad+p(p-4)\,b_{\mathrm{reg},p-3}^{+} .
 \label{eq:infinityrecurrence}
\end{align}
At $p=0$ the recurrence reproduces the compatibility condition $s_{\mathrm{reg},1}^+=0$. For $p\ge1$, the nonzero multiplier $2\ii\omega p$ determines all subsequent coefficients from $b_{\mathrm{reg},0}^+$ and the source. Replacing $\omega$ by $-\omega$ and using the incoming source coefficients gives the incoming recurrence. Thus
\begin{equation}
 S_{\mathrm{reg}}^{\pm}=e^{\pm\ii\omega r_*}O(r^{-2}).
 \label{eq:radiativefalloff}
\end{equation}
For a driven field the free coefficients are the outgoing and incoming amplitudes:
\begin{equation}
 b_{\mathrm{reg},0}^{\pm}=\lim_{r\to\infty}e^{\mp\ii\omega r_*}\Psi_{\mathrm{reg}}^{\pm}(r)=A_{\mathrm{reg}}^{\pm} .
 \label{eq:infinityseed}
\end{equation}
\section{Bondi gauge and asymptotic expansions}
\label{app:bondiall}
\subsection{Residual gauge freedom and the asymptotic frame}
\label{app:bondivector}

As in Secs.~\ref{sec:bondi} and~\ref{sec:shearmatching}, we omit the superscript $+$ denoting the outgoing branch.

At order $n$ and frequency $\omega$, let $\bar\xi$ be the particular solution obtained by setting $C^u=C^A=0$ in Eq.~\eqref{eq:bondigaugeintegrals} and substituting $\bar\xi^A$ into Eq.~\eqref{eq:bondigaugeradial}. We denote the coefficient of $r^p$ by $(\cdots)|_{r^p}$. Restoring the integration functions in both equations gives
\begin{equation}
 \begin{gathered}
 \xi^{(n)u}=\bar\xi^u+C^u,\qquad \xi^{(n)A}=\bar\xi^A+C^A-\frac{D^AC^u}r,\\
 \xi^{(n)r}=\bar\xi^r+\tfrac12D^2C^u-\frac r2D_AC^A ,
 \end{gathered}
 \label{eq:homogeneousgauge}
\end{equation}
with a function $C^u$ and a vector $C^A$ on the sphere, independent of $r$, and $D^2=D_AD^A$. The falloffs fix
$C^u$ and $C^A$.
\begin{enumerate}
 \item For each $(\ell,m)$ with $\ell\ge2$, let $a_E,a_O$ be the coefficients of the trace-free $r^2$ term left by the particular solution $\bar\xi$:
 \begin{equation}
 \left.[h_{AB}-(\pounds_{\bar\xi}g_0)_{AB}]^{\mathrm{TF}}\right|_{r^2}
 =a_E Y_{AB}+a_O\ii X_{AB}.
 \label{eq:angulargaugeidentity}
 \end{equation}
 By Eq.~\eqref{eq:bondiliegauge}, the angular shift $C^A$ must cancel this residual:
 \begin{equation}
 a_E Y_{AB}+a_O\ii X_{AB}-2(D_{(A}C_{B)})^{\mathrm{TF}}=0.
 \label{eq:angularshiftcancel}
 \end{equation}
 Since $(D_{(A}Y_{B)})^{\mathrm{TF}}=Y_{AB}$ and $(D_{(A}X_{B)})^{\mathrm{TF}}=X_{AB}$, matching the two harmonic coefficients gives
 \begin{equation}
 C^A=\tfrac12(a_E Y^A+a_O\ii X^A).
 \label{eq:angularshiftsolution}
 \end{equation} (Because linear RW parents have zero trace-free angular metric and no
 $\ell=1$ component, the $\ell\ge2$ angular coordinate shift vanishes at orders $n=1$ and~$2$, entering first at order
 $n\ge3$ from lower $\ell=1$ boosts and rotations.)
 \item For $\ell=1$, the trace-free tensor harmonics vanish, so the $r^2$ term of $h_{uA}$ fixes the boost and the
 rotation:
 \begin{equation}
 C_A=-(h_{uA}+fD_A\bar\xi^u+D_A\bar\xi^r)\big|_{r^2}/(\ii\omega).
 \label{eq:boostrotation}
 \end{equation}
 \item The $r^0$ term of $h_{ur}$ fixes the time shift,
 \begin{equation}
  C^u=\frac{(h_{ur}+\partial_u\bar\xi^u+f\partial_r\bar\xi^u+\partial_r\bar\xi^r)\big|_{r^0}-\tfrac12D_AC^A}{\ii\omega} .
  \label{eq:timeshift}
 \end{equation}
\end{enumerate}
For the nonzero-frequency modes considered here, these conditions fix $\xi^{(n)}$ in the chosen asymptotic frame. For the distinction between Bondi gauge and the choice of Bondi--Metzner--Sachs frame see Ref.~\cite{Spiers:2026Bondi}. We use the log-free Bondi expansion of Sec.~\ref{sec:bondi}. More general polyhomogeneous expansions are discussed in Ref.~\cite{Chrusciel:1995polyhom}. In the expansion adopted here,
the integrands in Eq.~\eqref{eq:bondigaugeintegrals} have no $r^{-1}$ term, and the integrals produce no
$\ln r$.

\subsection{Asymptotic metric coefficients}
\label{app:bondiradial}
In an asymptotically inertial frame we write the Bondi--Sachs metric as~\cite[Sec.~3]{Madler:2016xju}
\begin{equation}
 \begin{aligned}
 \dd s^2={}&-e^{2\beta}(f+\mathcal V/r)\,\dd u^2
 -2e^{2\beta}\dd u\dd r\\
 &+r^2\hat{\gamma}_{AB}(\dd x^A-U^A\dd u)
 (\dd x^B-U^B\dd u).
 \end{aligned}
 \label{eq:bondiparametrization}
\end{equation}
Here $V=rf+\mathcal V$ is the Bondi--Sachs radial potential, and $\beta$, $U^A$, and $\mathcal V$ vanish on the Schwarzschild background. The area condition fixes the trace of the $r^{-2}$ coefficient of $\hat\gamma_{AB}=r^{-2}\hat g_{AB}$,
\begin{equation}
 \hat\gamma_{AB}=\gamma_{AB}+\frac{\sigma_{AB}}r
 +\frac{b_{AB}+\tfrac14\gamma_{AB}\sigma_{CD}\sigma^{CD}}{r^2}+O(r^{-3}),
 \label{eq:bondiangularexpansion}
\end{equation}
where $\gamma^{AB}b_{AB}=0$. In the absence of leading logarithms, the trace-free angular equation implies $\partial_u b_{AB}=0$~\cite[Prop.~2.2]{Chrusciel:1995polyhom}. Thus $b_{AB}=0$ in each nonzero-frequency channel considered here.

With $\beta,U^A\to0$ at infinity, the standard hypersurface equations give~\cite{Madler:2016xju}
\begin{equation}
 \begin{aligned}
 \beta&=-\frac{\sigma_{AB}\sigma^{AB}}{32r^2}+O(r^{-3}),\\
 U^A&=-\frac{D_B\sigma^{AB}}{2r^2}+O(r^{-3}),\\
 \mathcal V&=1-2\hat m+O(r^{-1}).
 \end{aligned}
 \label{eq:bondileadingradial}
\end{equation}
Here $\hat m$ is the Bondi mass aspect, defined by $\hat g_{uu}=-1+2\hat m/r+O(r^{-2})$, with $\hat m^{(0)}=M=1/2$. These expansions imply Eq.~\eqref{eq:bondimetricfalloffs}.

For the source calculation below we also need the $rA$ component of the Ricci tensor before imposing the vacuum equations at order $n$. With $\hat D_A$ the covariant derivative of $\hat\gamma_{AB}$, the radial identity underlying the shift equation~\cite{Madler:2016xju} is
\begin{equation}
 \begin{aligned}
 2r^2 R_{rA}
 &=\partial_r\!\left[r^4e^{-2\beta}\hat{\gamma}_{AB}\partial_rU^B\right]\\
 &\quad-2r^4\partial_r\!\left(r^{-2}\hat D_A\beta\right)
 +r^2\hat D^B(\partial_r\hat{\gamma}_{AB}).
 \end{aligned}
 \label{eq:bondiUradial}
\end{equation}

\subsection{Odd-parity asymptotics}
\label{app:bondiodd}

We compute the order-$n$ source from the Bondi metric truncated at order $n-1$. For $1\le j<n$, apply Eqs.~\eqref{eq:bondigauge}, \eqref{eq:bondimetricfalloffs}, and~\eqref{eq:bonditracecount} to $\hat h^{(j)}$.
In the frame $(\partial_u,\partial_r,r^{-1}m^A\partial_A,r^{-1}\bar m^A\partial_A)$ all perturbations are $O(r^{-1})$. A time derivative preserves this bound; a radial or angular frame derivative gains a factor of $1/r$.

To use Eq.~\eqref{eq:bondiUradial}, we restore the order-$n$ angular trace fixed by Eq.~\eqref{eq:lowerbondideterminant}. Its contribution to $R_{rA}$ is $-\tfrac14 D_A\partial_r(r^{-2}\gamma^{BC}\hat h^{(n)}_{BC})$. This gradient is $O(r^{-3})$ by Eq.~\eqref{eq:bonditracecount} and has no odd-parity projection. Inserting Eqs.~\eqref{eq:bondiangularexpansion} and~\eqref{eq:bondileadingradial} into Eq.~\eqref{eq:bondiUradial} yields a cancellation of the leading terms proportional to $D^B\sigma_{AB}$,
\begin{equation}
 \begin{gathered}
 2r^2R_{rA}=[D^B\sigma_{AB}+O(r^{-1})]\\
 \qquad +O(r^{-1})-[D^B\sigma_{AB}+O(r^{-1})]=O(r^{-1}),\\
 R_{rA}=O(r^{-3}).
 \end{gathered}
 \label{eq:rAasymptoticpower}
\end{equation}
Since $g_{0,rA}=0$, the trace-reversal term in $G_{rA}$ vanishes. The odd projection gives
\begin{equation}
 \begin{gathered}
 \hat{\mathcal T}_{rA}^{(u,r)}=-R_{rA}^{(u,r)}
 =\ii\left(T_r+\frac{T_t}{f}\right)X_A,\\
 T_r+\frac{T_t}{f}=O(r^{-3}).
 \end{gathered}
 \label{eq:oddsourcepower}
\end{equation}
The source term in Eq.~\eqref{eq:oddOutgoingRadial} is therefore $O(r^{-1})$, leaving $\hat A/2$ as the constant term.

\subsection{Even-parity asymptotics}
\label{app:bondieven}

Applying the derivative estimates of Appendix~\ref{app:bondiodd} to the order-$n$ Ricci tensor gives
\begin{equation}
 \begin{gathered}
 R_{ur}=O(r^{-3}),\quad R_{rr}=O(r^{-4}),\quad \gamma^{AB}R_{AB}=O(r^{-2}),\\
 R=-2R_{ur}+fR_{rr}+r^{-2}\gamma^{AB}R_{AB}=O(r^{-3}),\\
 G_{uu}=R_{uu}+O(r^{-3}).
 \end{gathered}
 \label{eq:bondiTraceReversal}
\end{equation}
To extract the nonlinear part of the Bondi mass equation~\cite{Madler:2016xju}, truncate $\hat\gamma_{AB}$ at order $n-1$ before taking its determinant or inverse. This omits the order-$n$ trace that enforces the determinant condition on the full metric [Eq.~\eqref{eq:lowerbondideterminant}]. At order $n$ the linear term in $\ln\det \hat\gamma$ vanishes, and only the quadratic term contributes at $r^{-2}$:
\begin{equation}
 \left.\ln\frac{\det \hat\gamma}{\det\gamma}\right|_{\epsilon^n}
 =-\frac{1}{2r^2}\sum_{n_1+n_2=n}
 \sigma^{(n_1)}_{AB}\sigma^{(n_2)AB}+O(r^{-3}).
 \label{eq:bondiLowerLogDet}
\end{equation}
At this order only the angular metric terms with two time derivatives contribute to $R_{uu}$ at $r^{-2}$. Here $R_{uu}^{(n)}$ denotes the coefficient of $\epsilon^n$ in the Ricci tensor of the truncated metric. The derivative and product of the angular Christoffel symbols give
\begin{equation}
 \begin{gathered}
 R_{uu}^{(n)}=\Big[-\tfrac12\partial_u^2\ln\det \hat\gamma\\
 -\tfrac14\operatorname{tr}\big[(\hat\gamma^{-1}\partial_u \hat\gamma)^2\big]\Big]_{\epsilon^n}{}+O(r^{-3}).
 \end{gathered}
 \label{eq:RuuMassAspect}
\end{equation}
Substituting Eq.~\eqref{eq:bondiLowerLogDet} into Eq.~\eqref{eq:RuuMassAspect} and using $\mathcal N_{AB}=\partial_u\sigma_{AB}$ yields
\begin{equation}
 \begin{gathered}
 R_{uu}^{(n)}=\frac14\Big[
 \partial_u^2\sum_{n_1+n_2=n}\sigma^{(n_1)}_{AB}\sigma^{(n_2)AB}\\
 -\sum_{n_1+n_2=n}\mathcal N^{(n_1)}_{AB}\mathcal N^{(n_2)AB}
 \Big]r^{-2}+O(r^{-3}).
 \end{gathered}
 \label{eq:RuuOrderNPower}
\end{equation}
By Eq.~\eqref{eq:bondiTraceReversal}, $\hat{\mathcal T}_{uu}=-R_{uu}+O(r^{-3})$. Projecting the $r^{-2}$ coefficient onto $Y_{\ell m}$ gives Eq.~\eqref{eq:radiationstress}.
\section{Late-time response, branch cuts, and resonances}
\label{app:special}

\subsection{Late-time interpretation of the response}
\label{app:late}

For lower-order driven fields sourced entirely by scattering parents, we impose vanishing incoming news.

For a daughter with a QNM parent, Eq.~\eqref{eq:physicalfield} gives the radial coefficient of $e^{-\ii\omega_{\mathrm d}t}$ in the late-time retarded response provided the following three assumptions hold in addition to H1 and H2.
No partition of the parents reproduces $\omega_{\mathrm d}$ if an intermediate channel contributes its own QNM or branch-cut frequency. The convolution contours can be deformed past the poles without a pinch at $\omega_{\mathrm d}$. The switched-on source has uniform endpoint expansions near $\omega_{\mathrm d}$, so the residue commutes with radial integration. Under these conditions Eq.~\eqref{eq:finalcoupling} gives the corresponding strain coupling coefficient.

\subsection{Channels on the branch cut}
\label{app:cut}

The long-range tail of the RW potential gives $\psi_\infty$ and the Schwarzschild Green function a branch point at $\omega=0$~\cite{Leaver:1986response,Casals:2012ng}. We place the cut on the negative imaginary axis.

For a channel on the cut we average the two limits in Eq.~\eqref{eq:cutmean} (Fig.~\ref{fig:cutpaths}). This average selects the particular solution at the driving frequency~\cite[Appendix~F]{Khera:2026nonlinear}. If several lower-order channels lie on the cut, we apply this prescription to each separately before constructing the higher-order source.

The offsets $\omega\pm\Delta_{\rm cut}$ shift the singularity $k_*=2\ii\omega>0$ to $k_*\pm2\ii\Delta_{\rm cut}$. Thus, when continuing the master integrals at the cut frequency itself, we pass below $k_*$ for $\omega+\Delta_{\rm cut}$ and above it for $\omega-\Delta_{\rm cut}$.

Even when the total frequency $\omega$ lies off the cut, a partial sum $\omega_I=\sum_{i\in I}\omega_i$ on the cut can produce a pole $k_*=2\ii\omega_I>0$ [Eq.~\eqref{eq:resolventpoles}]. We pass below each such pole for $\Re\omega>0$ and above it for $\Re\omega<0$. Under $\omega_i\mapsto-\omega_i^*$ these detours are complex conjugates.

\begin{figure}[!htb]
 \centering
 \includegraphics[width=.96\columnwidth]{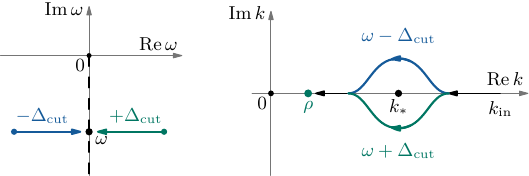}
 \caption{Continuation on the two sides of the branch cut. Approaching from $\Re\omega>0$ (green) displaces the pole into the upper half of the $k$ plane, so the limiting path passes below $k_*$. Approaching from $\Re\omega<0$ (blue) reverses the detour.}
 \label{fig:cutpaths}
\end{figure}

\subsection{Exact resonance}
\label{app:resonance}

Consider a driven channel with $\ell=\ell_i$ at a simple zero of $W$ corresponding to a parent QNM $i$ or its mirror, $\omega\in\{\omega_i,-\omega_i^*\}$. For example, coupling the QNM to a scattering wave of frequency $-2\Re\omega_i$ gives $-\omega_i^*$.

Let the leading source term be $e^{-\ii\omega t}t^q S_{\mathrm{reg},q}$ with the endpoint falloffs of Secs.~\ref{sec:driven} and~\ref{sec:completion}. Substituting $\Psi_{\mathrm{reg}}=e^{-\ii\omega t}\sum_{j=0}^{q+1}t^j\Psi_{\mathrm{reg},j}$ into the time-dependent RW equation gives, at the two highest powers of $t$,
\begin{equation}
 \begin{aligned}
 \cL_\ell\Psi_{\mathrm{reg},q+1}&=0,\\
 \cL_\ell\Psi_{\mathrm{reg},q}&=S_{\mathrm{reg},q}-2\ii\omega(q+1)\Psi_{\mathrm{reg},q+1} .
 \end{aligned}
 \label{eq:secularladder}
\end{equation}
The boundary conditions select $\Psi_{\mathrm{reg},q+1}=A_{\mathrm{reg}}^+\psi_\infty$. For the second equation to admit a solution, the integral $\cJ_+$ defined in Eq.~\eqref{eq:outamplitude} must vanish for the source $S_{\mathrm{reg},q}-2\ii\omega(q+1)\Psi_{\mathrm{reg},q+1}$.

To evaluate the normalization integral, let a dot denote $\partial_\omega$ at fixed $r_*$ and fixed multipole, with the endpoint normalizations of Eq.~\eqref{eq:endpointbases}. Differentiating the homogeneous equation gives $\cL_\ell\dot\psi=-2\omega\psi$. With the Wronskian convention of Eq.~\eqref{eq:wronskiannormalizations}, integration between finite tortoise coordinates $a<b$ gives
\begin{equation}
 \begin{aligned}
 \partial_\omega W
 &=W[\dot\psi_H,\psi_\infty](a)
  +W[\psi_H,\dot\psi_\infty](b)\\
 &\quad+2\omega\int_a^b\psi_H\psi_\infty\,\dd r_* .
 \end{aligned}
 \label{eq:finitewronskian}
\end{equation}
At resonance $\psi_H$ and $\psi_\infty$ are proportional. In the two Wronskians the terms linear in $a$ and $b$ from differentiating the phases cancel. The remaining endpoint terms carry phases $e^{-2\ii\omega a}$ and $e^{2\ii\omega b}$, respectively. Continuing each tail separately from its decaying domain gives
\begin{equation}
 \partial_\omega W=2\omega\int_{-\infty}^\infty\psi_H\psi_\infty\,\dd r_* ,
 \label{eq:resonantnorm}
\end{equation}
where the integral is defined by this endpoint continuation. The leading outgoing amplitude is therefore
\begin{equation}
 A_{\mathrm{reg}}^+=-\frac{\ii\,\cJ_+[S_{\mathrm{reg},q}]}{(q+1)\,\partial_\omega W(\omega)} .
 \label{eq:resonantamplitude}
\end{equation}
Since $\psi_H=B^{(\mathrm{out})}\psi_\infty$, the leading horizon amplitude is $A_{\mathrm{reg}}^+/B^{(\mathrm{out})}$. The leading Bondi shear is $A_{\mathrm{reg}}^+/\zeta_{\ell P}$, as $t=u+r_*$ leaves the highest coefficient unchanged. Lower powers can depend on the switch-on history.

Let $q_\alpha$ be the highest power of $t$ multiplying the oscillatory factor of field $\alpha$, with $q_i=0$ for linear parents. The highest power in each product is $\sum_\alpha q_\alpha$. Sum all terms of maximal degree $q$ over compositions and internal multipoles to form $S_{\mathrm{reg},q}$. At this degree $\partial_t$ acts as $-\ii\omega_\alpha$ on each factor, so the usual constraint and Bondi equations apply. Off resonance, the matching of Sec.~\ref{sec:matching} preserves $q$; at resonance, Eq.~\eqref{eq:resonantamplitude} gives the coefficient at $q+1$.
If the leading term in the daughter waveform is proportional to $u^{q_{\mathrm d}}e^{-\ii\omega_{\mathrm d}u}$, Eq.~\eqref{eq:readout} applied to the leading shear gives its coefficient $\cR_{q_{\mathrm d}}$. Measuring $u$ in units of $M$ multiplies this coefficient by $2^{-q_{\mathrm d}}$.

\subsection{Near resonance}
\label{app:nearresonance}

For a fixed source switch-on history, we vary a scattering parent frequency so that the detuning $\Delta\omega=\omega-\omega_*$ from a resonance $\omega_*$ of Appendix~\ref{app:resonance} approaches zero.
Each channel containing the nearly resonant driven field inherits two frequencies: its driven frequency $\omega'$ and $\omega'-\Delta\omega$. We assume that no product or nested chain contains two near-resonant fields and that all shifted frequencies lie off the cut.

Under the late-time assumptions above, the retarded strain transform has two nearby simple poles at $\omega_{\mathrm d}$ and $\omega_{\mathrm d}-\Delta\omega$. The corresponding amplitudes are $\cR$ and $\cR_*$, with $\cR_*$ determined by the source history. Factoring out $e^{-\ii(\omega_{\mathrm d}-\Delta\omega)u}$ leaves
\begin{equation}
 \cR e^{-\ii\Delta\omega u}+\cR_*
 =\cR(e^{-\ii\Delta\omega u}-1)+(\cR+\cR_*) .
 \label{eq:neardescription}
\end{equation}
The contour integral enclosing both poles is analytic in $\Delta\omega$ at zero. Evaluating Eq.~\eqref{eq:neardescription} and its $u$ derivative at $u=0$ shows that $\cR+\cR_*$ and $-\ii\Delta\omega\,\cR$ are analytic there. Thus any pole in $\cR$ is simple and cancels in the sum:
\begin{equation}
 \cR=\frac{\cR_{-1}}{\Delta\omega}+O(1),\qquad
 \cR_*=-\frac{\cR_{-1}}{\Delta\omega}+O(1) .
 \label{eq:detuningresidues}
\end{equation}
For real detuning the first term on the right of Eq.~\eqref{eq:neardescription} has envelope $2|\cR\sin(\Delta\omega u/2)|$. It grows linearly for $|\Delta\omega|u\ll1$ and exhibits beats thereafter. At fixed $u$ the complex term $\cR(e^{-\ii\Delta\omega u}-1)$ tends to $-\ii\cR_{-1}u$ as $\Delta\omega\to0$, recovering the $q_{\mathrm d}=1$ term of Appendix~\ref{app:resonance}. The bounded sum gives the free mode.

\section{Algebraic reduction and spectral properties}
\label{app:reduction}

\subsection{Residues of the radial system}

For a state $(\bm\Phi_V)_{\boldsymbol a}$, let $m_{\boldsymbol a}=\sum_{\alpha\in\mathcal A_V}a_\alpha$ count the factors with component index one.
Ordering states by increasing $m_{\boldsymbol a}$ makes the residues $\mathsf M_1$ and $\mathsf M_0$ of
Eq.~\eqref{eq:familyblocks} at order $n$ lower triangular, with diagonal entries
\begin{equation}
 \begin{aligned}
 \sum_{\alpha:a_\alpha=1}(2\ii\omega_\alpha-1)&\qquad(r=1),\\
 -3(n+1-|\mathcal A_V|)-5m_{\boldsymbol a}&\qquad(r=0).
 \end{aligned}
 \label{eq:residuediagonals}
\end{equation}
The coefficient matrix for weight $(r-1)^{-p}$ in Eq.~\eqref{eq:horizonpole} is therefore lower triangular, with diagonal entries
\begin{equation}
 \sum_{\alpha:a_\alpha=1}(2\ii\omega_\alpha-1)-2\ii\omega+\delta-(p-1).
\end{equation}
Letting $\omega'$ denote the sum of $\omega_\alpha$ over the lower fields ($\alpha\neq\alpha_H$) with $a_\alpha=1$, the frequency
part of the entry is $-2\ii(\omega-\omega')$ on states with $a_{\alpha_H}=0$ and $+2\ii\omega'$ on states with $a_{\alpha_H}=1$. In both
cases the diagonal at $\delta=0$ is either a negative integer or nonreal, since every nonempty partial sum of the parent frequencies has nonzero real part. Hence the inverse exists and is analytic for small
$|\delta|$. At $r=0$ the diagonal is
\begin{equation}
 -3(n+1-|\mathcal A_V|)-5m_{\boldsymbol a}-(p-1)\le-1.
\end{equation}
For the polynomial recurrence, Eq.~\eqref{eq:resolvent} gives the inverse of $\mathsf M_\infty-k$ away from its poles for $\omega_\alpha\ne0$.

\subsection{Diagonalization of the reduction matrices}
\label{app:diagonalization}

For each $\bullet\in\{\infty,0,1\}$, the block $\mathsf M_{\alpha,\bullet}$ of Eq.~\eqref{eq:singlefieldblocks} has eigenvalues $\mu^\pm_{\alpha,\bullet}$ listed in Eq.~\eqref{eq:blockeigenvalues}. Writing $\mathsf T_{\alpha,\bullet}=(\bm v^+_{\alpha,\bullet}\ \bm v^-_{\alpha,\bullet})$ for the matrix of eigenvectors, so that $\mathsf T_{\alpha,\bullet}^{-1}\mathsf M_{\alpha,\bullet}\mathsf T_{\alpha,\bullet}=\operatorname{diag}(\mu^+_{\alpha,\bullet},\mu^-_{\alpha,\bullet})$, the spectral projectors are
\begin{equation}
 \mathsf P^\pm_{\alpha,\bullet}=\mathsf T_{\alpha,\bullet}\,\tfrac{\mathbf1\pm\sigma_3}{2}\,\mathsf T_{\alpha,\bullet}^{-1},\qquad \sigma_3=\operatorname{diag}(1,-1).
 \label{eq:blockprojectors}
\end{equation}
At infinity we have
\begin{equation}
 \begin{aligned}
 \mathsf T_{\alpha,\infty}&=\begin{pmatrix}1&1\\\ii\omega_\alpha&-\ii\omega_\alpha\end{pmatrix},\\
 \mathsf T_{\alpha,\infty}^{-1}&=\frac12\begin{pmatrix}1&-\ii/\omega_\alpha\\1&\ii/\omega_\alpha\end{pmatrix}.
 \end{aligned}
 \label{eq:blockdiagonalization}
\end{equation}
For the residues at $r=0,1$, we obtain
\begin{equation}
 \begin{aligned}
 \mathsf T_{\alpha,b}&=\begin{pmatrix}1&0\\\gamma_{\alpha,b}&1\end{pmatrix},\qquad b=0,1,\\
 \gamma_{\alpha,0}&=\frac{4-2\lambda_\alpha-5\ii\omega_\alpha}{5},\\
 \gamma_{\alpha,1}&=\frac{4-5\ii\omega_\alpha+2\omega_\alpha^2-2\lambda_\alpha}{2\ii\omega_\alpha-1}.
 \end{aligned}
\end{equation}
The eigenvalue differences at $r=0,1$ are $5$ and $1-2\ii\omega_\alpha$, respectively. The three transformations are invertible for $\omega_\alpha\ne0$ and $2\ii\omega_\alpha\ne1$.

For a family $V$, the Kronecker-sum structure of Eq.~\eqref{eq:diagonalindices} gives
\begin{equation}
 \begin{gathered}
 \mathsf T_\bullet=\bigotimes_{\alpha\in\mathcal A_V}\mathsf T_{\alpha,\bullet},\qquad
 \mathsf P^\bullet_{\bm s}=\bigotimes_{\alpha\in\mathcal A_V}\mathsf P^{s_\alpha}_{\alpha,\bullet},\\
 \mathsf T_\bullet^{-1}\mathsf M_\bullet\mathsf T_\bullet=\operatorname{diag}_{\bm s}(\mu_{\bm s,\bullet}),
 \end{gathered}
 \label{eq:familydiagonalization}
\end{equation}
where $\mu_{\bm s,\bullet}$ is defined in Eq.~\eqref{eq:familyprojectors}. The rank-one projectors satisfy $\mathsf P^\bullet_{\bm s}\mathsf P^\bullet_{\bm s'}=\delta_{\bm s\bm s'}\mathsf P^\bullet_{\bm s}$ and sum to the identity, giving Eq.~\eqref{eq:pivotinverse}.

\subsection{Residues of the differential system}

The projectors in Eqs.~\eqref{eq:blockprojectors} and~\eqref{eq:familydiagonalization} are defined for every $\bullet\in\{\infty,0,1\}$. For the residues of the diagonal blocks in Eq.~\eqref{eq:diagonal-dlog}, we use the projectors of $\mathsf M_\infty$.

By block triangularity, the spectrum of the residue of Eq.~\eqref{eq:masterde} at $k_*$ is the union of the spectra of its diagonal blocks. For each sign assignment with $\ii\omega_{\bm s}=k_*$, Eq.~\eqref{eq:diagonal-dlog-residues} factors $\mathsf A^{\bm s}_{VV}$ through the rank-one projector $\mathsf P_{\bm s}$. Its only possible nonzero eigenvalue is therefore its trace. Because all $\omega_\alpha\neq0$, two distinct sign assignments with
the same eigenvalue differ in at least two fields. Each term in $\mathsf M_0+\mathsf M_1$ acts on only one field. Since the projectors $\mathsf P^\infty_{\bm s}$ factorize across fields, $\mathsf P^\infty_{\bm s}(\mathsf M_0+\mathsf M_1)\mathsf P^\infty_{\bm s'}=0$,
so their terms do not mix within a diagonal block. Under H1 the two assignments at $k_*=0$ are all lower-order fields outgoing with $H$ incoming, and the reverse.

For a single field $\alpha$, summing the $r=0$ and $r=1$ residues of Eq.~\eqref{eq:singlefieldblocks} gives a
lower-triangular $2\times2$ matrix with diagonal entries $-3(n_\alpha-1)$ and $-3(n_\alpha+1)+2\ii\omega_\alpha$ and
off-diagonal entry $-2\omega_\alpha^2$. Contracting with $\mathsf P^{s_\alpha}_{\alpha,\infty}$ gives the trace
$-3n_\alpha+\ii(1+s_\alpha)\omega_\alpha$. Summing over $\alpha\in\mathcal A_V$ and including $\delta-2\ii\omega$ in
Eq.~\eqref{eq:moment} gives $-3(n+1)+k_*+\delta$. With the overall minus sign in Eq.~\eqref{eq:diagonal-dlog-residues}, the residue eigenvalues are therefore $0$ and $3n+3-k_*-\delta$.
\subsection{Asymptotic solutions at large \texorpdfstring{$k$}{k}}
\label{app:thome}

For the homogeneous part of a diagonal block, the constant term makes $k=\infty$ an irregular singular point of Poincar\'e rank one. We substitute the Thom\'e ansatz
\begin{equation}
 \bm I(k,\delta)\sim e^{\lambda k}k^{\rho_\infty}\sum_{p=0}^\infty \bm a_p\,k^{-p}
 \label{eq:thome}
\end{equation}
into Eq.~\eqref{eq:masterde} and expand $\mathsf A_{VV}$ in $1/k$. The first two orders give
\begin{equation}
 \begin{aligned}
 &\bigl(\mathsf A^{\mathrm{reg}}_{VV}-\lambda\mathbf1\bigr)\bm a_0=0,\qquad \mathsf A_1=\sum_{\bm s}\mathsf A^{\bm s}_{VV},\\
 &\bigl(\mathsf A^{\mathrm{reg}}_{VV}-\lambda\mathbf1\bigr)\bm a_1=\bigl(\rho_\infty\mathbf1-\mathsf A_1\bigr)\bm a_0.
 \end{aligned}
 \label{eq:chareq}
\end{equation}
Equation~\eqref{eq:diagonal-dlog-residues} gives $\lambda=0,1$. Matching to Eq.~\eqref{eq:horizonmasterseries} selects only the $\lambda=0$ branch. For $\lambda=0$, the upper block of $\bm a_0$ vanishes. The lower block of the second equation then fixes $\rho_\infty$
\begin{equation}
 \rho_\infty=2\ii\omega-\delta-\mu_{\bm s,1},
 \label{eq:exponenteq}
\end{equation}
where $\mu_{\bm s,1}$ is given by Eqs.~\eqref{eq:blockeigenvalues} and~\eqref{eq:familyprojectors}. Matching to Eqs.~\eqref{eq:horizonmasterseries}--\eqref{eq:watson} selects $\mu_{\bm s,1}=0$ for $\cJ_+$, giving $\rho_\infty=2\ii\omega-\delta$, and $\mu_{\bm s,1}=2\ii\omega-1$ for $\cJ_-$, giving $\rho_\infty=1-\delta$.
The $a_r=1$ and $a_r=0$ blocks in Eq.~\eqref{eq:horizonmasterseries} first enter at leading and next-to-leading order in Eq.~\eqref{eq:thome}, respectively.

\section{Analytic structure of the source integrals at \texorpdfstring{$k=0$}{k=0}}
\label{app:monodromy}

For $x=r-1$, write the integrand in Eq.~\eqref{eq:regintegral} as $x^\delta e^{-kx}\widehat{\cJ}_\pm(x)$. Splitting at $X>0$ gives
\begin{equation}
 \cJ_\pm(k,\delta)=\left[\int_0^X+\int_X^\infty\right]
 x^\delta e^{-kx}\widehat{\cJ}_\pm(x)\,\dd x .
 \label{eq:radialsplit}
\end{equation}
We first take real parent frequencies satisfying H1 and H2. For any positive integer $m$, the asymptotic expansion of the second integrand gives
\begin{equation}
 \begin{aligned}
 &\int_X^\infty x^\delta e^{-kx}\widehat{\cJ}_\pm(x)\,\dd x
 =\sum_{k_*}\int_X^\infty x^\delta e^{-kx+k_*r_*}\\
 &\qquad\times\left[\sum_{p=1}^{m+1}a_{p,k_*}x^{-p}+O(x^{-m-2})\right]\dd x .
 \end{aligned}
 \label{eq:radialtail}
\end{equation}
Here $a_{p,k_*}$ is the coefficient of $e^{k_*r_*}x^{-p}$ in the asymptotic expansion of $\widehat{\cJ}_\pm(x)$, with the $\pm$ index suppressed.
Mixed phases can contribute at order $x^{-1}$ (Sec.~\ref{sec:completion}). Under H1 they cannot cancel either asymptotic phase of the test solution [Eq.~\eqref{eq:resolventpoles}]. Only the radiative branches contribute at $k_*=0$, so Eq.~\eqref{eq:radiativefalloff} gives $a_{1,0}=0$.

For real frequencies and $\delta=0$ the remainder has finite moments through order $m$, since $|e^{k_*r_*}|=1$. Its integral thus admits a Taylor expansion through order $m$ as $k\to0^+$. For $k_*\ne0$ each displayed inverse power gives a function analytic at zero by Eq.~\eqref{eq:singlebranch} with $\nu=k_*-p$. For $k_*=0$ and $p\ge2$, continuation from $\Re k>0$ gives~\cite[Eq.~(8.19.8)]{NIST:2026dlm}
\begin{equation}
 \begin{aligned}
 &\int_X^\infty e^{-kx}x^{\delta-p}\,\dd x
 =k^{p-1-\delta}\Gamma(1-p+\delta,kX)\\
 &\quad=\frac{(-1)^p}{(p-1)!}k^{p-1}\ln k+H_p(k)+O(\delta) .
 \end{aligned}
 \label{eq:neutralpower}
\end{equation}
Here $H_p(k)$ is analytic at zero. The finite part of the first integral in Eq.~\eqref{eq:radialsplit} is entire in $k$, so it differs from its value at $k=0$ by $O(k)$ at fixed $X$.
Since $m$ is arbitrary, we set $p=i+1$ in Eq.~\eqref{eq:neutralpower} and denote the coefficients of terms without logarithms by $c_{i0}$ to obtain
\begin{equation}
 \begin{aligned}
 &\cJ_\pm(k)\sim\cJ_\pm(0)+\sum_{i=1}^{\infty}c_{i0}k^i\\
 &\qquad+\sum_{i=1}^{\infty}\frac{(-1)^{i+1}}{i!}a_{i+1,0}k^i\ln k\qquad(k\to0).
 \end{aligned}
 \label{eq:radialorigin}
\end{equation}

To relate this asymptotic expansion to Eq.~\eqref{eq:localform}, consider the system for $\bm I^{(-1)}$ and $\bm I^{(0)}$ obtained by matching the two lowest powers of $\delta$ in Eq.~\eqref{eq:masterde}. Its diagonal blocks are both $\mathsf A(k,0)$ and its only other nonzero block is $\partial_\delta\mathsf A(k,0)$ [Eq.~\eqref{eq:finitepartde}]. The pole locations are independent of $\delta$, so the enlarged system still has a regular singular point at zero. Its residue has integer eigenvalues $0$ and $3n+3$ (Appendix~\ref{app:reduction}).

By the Frobenius theorem for regular singular systems, the local expansion consists of convergent power series multiplying finitely many powers of $\ln k$. The rational reduction coefficients in Eqs.~\eqref{eq:reduction} and~\eqref{eq:oppositeoverlap} can add only a finite principal part at zero. Comparing with Eq.~\eqref{eq:radialorigin} to all orders excludes negative powers of $k$, powers of $\ln k$ above the first, and a constant coefficient of $\ln k$. This gives Eq.~\eqref{eq:localform} for real parent frequencies.

We continue this result in the parent frequencies on domains connected to real frequencies where the system and boundary data are analytic. Locally we choose the circle small enough to exclude all nonzero poles. The exponents at zero are fixed, so the coefficients of the Frobenius expansion continue analytically and those that vanish for real frequencies remain zero. For a QNM we continue the horizon-ingoing solution with outgoing normalization near the QNM frequency [Eq.~\eqref{eq:qnmparent}]. On the cut we use the limits in Appendix~\ref{app:cut}.

\interlinepenalty=10000
\bibliography{refs}
\end{document}